\documentclass[aps,prf,superscriptaddress]{revtex4-2}

\usepackage{graphicx} 
\usepackage{physics}
\usepackage{xcolor}
\usepackage{multirow}
\usepackage{cleveref}
\usepackage{placeins}
\usepackage{subcaption}
\usepackage{amsmath,amsfonts,amssymb,stackengine,graphicx}
\usepackage{mathtools}
\usepackage{soul}
\usepackage{mathrsfs}

\newcommand\beq{\begin{equation}}
\newcommand\eeq{\end{equation}}

\newcommand{\bnab}{\mbox{\boldmath $\nabla$}}

\newcommand{\eps}{{\varepsilon}}

\newcommand{\del}{{\delta}}
\newcommand{\lam}{{\lambda}}
\newcommand{\gam}{{\gamma}}
\newcommand{\V}{{\mathbb V}}

\def\half {{\textstyle{1 \over 2}}}

\newcommand{\bx}{\mathbf{x}}
\newcommand{\bhx}{\mathbf{\hat{x}}}
\newcommand{\bhy}{\mathbf{\hat{y}}}
\newcommand{\bhz}{\mathbf{\hat{z}}}

\newcommand{\bu}{\mathbf{u}}
\newcommand{\bhu}{\mathbf{\tilde u}}
\newcommand{\bhf}{\mathbf{\tilde f}}

\newcommand{\bU}{\mathbf{U}}
\newcommand{\Eta}{H}
\newcommand{\hmu}{\hat{\mu}}
\newcommand{\tv}{{\tilde v}}
\newcommand{\ttv}{{\tilde{\tilde{v}}}}
\newcommand{\teta}{\tilde{\eta}}
\newcommand{\tV}{{\tilde V}}
\newcommand{\tEta}{{\tilde \Eta}}
\newcommand{\tPhi}{{\tilde \Phi}}

\newcommand{\LL}{{\mathbb L}}
\newcommand{\RR}{{\mathcal R}}
\newcommand{\aRe}{R}
\newcommand{\R}{R}
\newcommand{\Resol}{{\mathscr R}}
\newcommand{\UU}{{\mathbb U}}
\newcommand{\VV}{{\mathbb V}}
\newcommand{\sU}{{\widehat{\mathbb U}}}
\newcommand{\sV}{{\widehat{\mathbb V}}}
\newcommand{\sSigma}{\widehat{\Sigma}}

\newcommand{\Up}{U^+}

\def\lam{\lambda}

\def\a{\alpha}

\def\<{\langle}
\def\>{\rangle}
\def\k{\kappa}
\def\tv{\tilde{v}}

\newcommand{\new}[1]{{\textcolor{black}{#1}}}

\begin{document}

\title{High-Reynolds-number asymptotics of the resolvent operator for laminar and turbulent channel flows}

\author{Rich R. Kerswell}
\email{rrk26@cam.ac.uk}
\affiliation{Department of Applied Mathematics and Theoretical Physics, University of Cambridge, Cambridge, CB3 0WA, United Kingdom}

%
%
\begin{abstract}

The high-Reynolds-number asymptotics of the resolvent operator based upon either the laminar or turbulent mean profile in channel flow are constructed by examining the 12th-order eigenvalue problem built by coupling the Orr-Sommerfeld and Squires operators with their adjoints. The analysis confirms: i). the importance of critical layers familiar from solving the Orr-Sommerfeld equation; ii). the long-observed dominance of the first few singular values ($\sigma_p$, for the primary modes) over the rest ($\sigma_s$, for the secondary modes) but only for streamwise-dependent modes which have critical layers; iii). why only one primary mode exists per critical layer; and iv). the various scalings of the singular values.
For the laminar profile, the pair of spanwise-independent 2D modes for each streamwise wavenumber have $\sigma^{2D}_p \sim Re^{1/2}$ while  $\sigma^{2D}_s \sim Re^{1/3}$, and the 3D modes have $\sigma^{3D}_p \sim Re^{2/3}$ while $\sigma^{3D}_s \sim Re^{1/3}$ (with $Re$ defined using the laminar centreline speed). 
For modes with critical layers in the log-layer of turbulent channel flow, the asymptotic analysis is built upon  the limit $\eps:=\lam_x^+/y_c^{+2} \rightarrow 0$, where $\lam_x^+$ is the streamwise \new{wavelength} and $100 \lesssim y_c^+ \ll Re_\tau$ is the distance of the critical layer from the wall (in viscous units). Then the scalings depend on the parameter \new{$\gamma \sim (y_c^+/\lam_x^{+2})^{1/3}$ as well as $\eps$.
For $\gamma\gg 1$, $\sigma^+\sim \eps^{-2/3}\gamma^{-4}$ for all streamwise-dependent modes, whereas for $\gamma \ll 1$, spanwise-independent 2D modes have $\sigma^{+2D}_p \sim \eps^{-2/3}\gamma^{-5/2}$ and  $\sigma^{+2D}_s \sim \eps^{-2/3}\gamma^{-2}$  
while the 3D modes have $\sigma^{+3D}_p \sim \eps^{-2/3}\gamma^{-3}$ so $\sigma^{+2D}_p$ is $O(\gamma^{1/2})$ smaller, and $\sigma^{+3D}_s \sim \sigma^{+2D}_s$ is $O(\gamma)$ smaller.} 

\end{abstract}

\maketitle

%
%

\section{Introduction.}\label{intro}

%
%
Understanding how a flow responds to small disturbances is a fundamental problem in fluid mechanics. The situation for a steady flow and an instantaneous disturbance is now well understood after over a century of work (e.g. \cite{Rayleigh80, Kelvin87, Reynolds83, Orr07, Sommerfeld08, Taylor23, Butler92,Trefethen93, Reddy93}) and revolves around the eigenvalues of the Navier-Stokes equations linearised about the flow. The eigenvalues determine the asymptotic (long-time) stability of the flow while the unrelated phenomenon of non-orthogonality of the associated eigenvectors can lead to finite-time but ultimately transient disturbance growth regardless of the long-time behaviour \cite{Kelvin87, Orr07, Butler92, Trefethen93, Reddy93}.  In particular the high Reynolds number asymptotics of the spectrum of the linear operator (decomposed into the Orr-Sommerfeld and Squires operators) for the canonical wall-bounded shear flows of pipe, channel and plane Couette flow have now been thoroughly dissected (e.g. see the textbooks \cite{DrazinReid81, Schmid01}.

%
%
The situation for a sustained disturbance or forcing is less well understood as the key feature of the linearized operator is its singular value spectrum or rather the reciprocal of this  which is the singular value spectrum of the relevant resolvent operator \cite{Jovanovic05,Jovanovic21}. While that is just as easy to compute numerically as the eigenvalue spectrum using well-honed SVD algorithms, an asymptotic analysis looks much more involved as the linear operator coupled with its adjoint needs to be treated. Given the subtleties of the 4th order Orr-Sommerfeld operator which  took decades to resolve \cite{Orr07, Sommerfeld08, Heisenberg24, Lin45, Lin55, Graebel66, Reid74, Maslowe81} (and famously even  frustrated Heisenberg \cite{Heisenberg24}), it is perhaps not surprising that the 8th order composite of this and its adjoint has not received any attention at least (the full 3D problem is 12th order with no Squire's \cite{Squire33} theorem to help avoid it).  However, two unrelated  but recent developments independently now encourage an attempt at this asymptotic analysis.

The first is the emergence of `resolvent flow analysis' around turbulent mean profiles in 2010 \cite{McKeon10} (see also \cite{Hwang10, Moarref13, Moarref14, McKeon17}). By viewing the nonlinear feedback on each wavenumber as a featureless forcing, this approach revealed a dominant singular value of the resolvent and hence flow response at the wavenumber pairing and frequency triplets studied in pipe flow \cite{McKeon10}. Subsequent work exploited  this finding by building successful rank-1 representations of pipe flow \cite{Luhar14}. The dominant response is rank-2  in channel flow \cite{Moarref13, McMullen20} reflecting its extra symmetry  but there is no theoretical result indicating a dominant set of singular values always exists across all of wavenumber and frequency space or that its dimension is invariant for a given flow. Furthermore there is only numerical evidence for the size of the dominance, i.e. the gap in the singular value between the lowest across the dominant set and the largest non-dominant value. What has been done is to seek finite-Reynolds number approximations to the response modes (left singular vectors) \cite{Dawson19,Barthel22} and scalings for certain leading singular values using similarity-type arguments  \cite{Moarref13}. A complementary asymptotic analysis of the singular values should shed some light on the distribution of the singular values and how this changes over wavenumber-frequency space.

The second is the recent development of a weakly nonlinear theory for highly non-normal, linearly-stable systems subject to weak forcing \cite{Ducimetiere22, Ducimetiere25, McCormack26}. Here, in contrast with classical weakly nonlinear theory where the expansion is built around the distance from a bifurcation point, the expansion parameter is the reciprocal of the leading singular value with the understanding that this can be made as small as desired by taking $Re \rightarrow \infty$. Knowing the asymptotic scalings of the various singular values is then paramount to proceed rationally. In their 2D channel flow study, \cite{McCormack26} had to estimate these numerically concluding that a dominant pair of singular values scale like $Re^{1/2}$ with the rest behaving more like  $Re^{1/3}$ (e.g. see their figure 2(a)). The latter seems entirely plausible  given the presence of what look to be $O(Re^{-1/3})$-wide Orr-Sommerfeld-type critical layers in their response modes but the former scaling is harder to rationalise (in fact, we find below that  $Re^{1/2}$ emerges from the product of $Re^{1/3}$ and $\sqrt{Re^{1/3}}$).

%
%
Motivated by the above, this paper presents analysis of  the main asymptotic features of the resolvent operator linearised around both the laminar and turbulent mean flows in a channel. Choices have to be made to keep the study focussed. For the  laminar profile, these are to concentrate on frequencies and wavenumbers which are $O(Re^0)$ as $Re \rightarrow \infty$ which ensures, for example, that the critical layers stay a fixed $O(Re^0)$ distance from the walls. This seems the main situation of interest and avoids complicated interactions of the critical layers with wall layers. For the turbulent mean  profile, a natural asymptotic limit exists in which  
\beq
\eps:\,=\,\frac{\lam_x^+}{y_c^{+2}} \, \rightarrow \, 0
\label{turb_limit}
\eeq
where $\lam_x^+$ is the streamwise wavelength and $y_c^+$ is the distance of the critical layer from its nearest wall (both in the usual viscous units of $\nu/u_\tau$ with $\nu$ the kinematic viscosity and $u_\tau$ the friction speed). Furthermore,  $y_c^+$ is chosen so that the critical layer is in the log-layer, i.e. $100 \lesssim y_c^+ \ll Re_\tau$. 
While the specific limit $\lam_x^+ \rightarrow 0$ at fixed $y_c^+$ to achieve (\ref{turb_limit}) will be considered in the below, the more interesting general situation has $y_c^+ \rightarrow \infty$ which requires $Re_\tau \rightarrow \infty$ so this is implicitly a large-$Re_\tau$ asymptotic limit. 
Finally, the wavenumber ratio $\lam_x^+/\lam_z^+$ will be assumed to be fixed in the asymptotic limit (\ref{turb_limit}): to do otherwise requires some motivation such as the self-similarity analysis in \cite{Moarref13}. This derives a scaling for the leading singular value for a specific family of parameters with $\eps=O(1)$ and such that the modal critical layers sit in the log layer. This scaling is reproduced in the relevant regime of the $\eps \rightarrow 0$ asymptotic analysis present below (see \S\ref{Moarref_contact}).

The analysis proceeds by treating the 12th-order eigenvalue problem consisting of the coupled Orr-Sommerfeld and Squire operators with their adjoints. In contrast with classical 6th-order Orr-Sommerfeld and Squire analysis where the (complex) phase speed is the unknown eigenvalue, here this is just a real parameter prespecified by the frequency and streamwise wavenumber being considered. Instead, the new unknown, the  eigenvalue $\mu$, has to be real and positive as $\sigma\,=\,1/\sqrt{\mu}$ where $\sigma\,>\,0$ is a singular value of the resolvent. These two features go a long way in making the  analysis manageable despite the doubling in differential order. The last important simplifying feature which appears in some of the cases studied here is that the various fields can all be localised in space. This allows a Fourier transform of the equations to be treated which leads in many cases to a Schrodinger-type equation (e.g. see (\ref{schrod_eqn})\,) so that the singular value spectrum can be associated with a countably-infinite number of energy levels of `trapped' states in a potential. Beyond this appealing interpretation,  WKB methods were actually developed to handle the Schrodinger equation  and can therefore be readily employed  to estimate these energy levels/singular values straightforwardly.

The plan of the paper is as follows. \S\ref{Formulation} introduces the channel flow problem and formulates the eigenvalue problem to be treated. \S\ref{Asymptotics_lam} introduces the analysis for the laminar profile and treats the following cases
\begin{itemize}
\item \S\ref{1D}, the 1D case of $\alpha=\beta=0$,
\item \S\ref{spanwise2D}, the spanwise-2D case with $\alpha=0$,
\item \S\ref{streamwise2D}, the streamwise-2D case with $\beta=0$, and 
\item \S\ref{lam_3D}, the general 3D case where $\alpha \neq 0$ and $\beta \neq 0$
\end{itemize}
($\alpha$ and $\beta$ being the streamwise and spanwise wavenumbers respectively). The analysis for  the turbulent mean profile  follows in \S\ref{turb_mean} where the semi-empirical profile used for numerical work is introduced and the equations reformulated into wall (viscous) units. Then \S\ref{turb_alpha_is_0} looks at the streamwise-independent ($\alpha^+=0$) case with subsections
\begin{itemize}
\item \S\ref{omega_0}, $\omega^+=0$ and $\beta^+ \rightarrow 0$.
\item \S\ref{omega>0}, the fixed $\omega^+ \neq 0$ and $\beta^+ \rightarrow \infty$.
\item \S\ref{turb_1D_section}, the 1D case where $\alpha^+=\beta^+=0$.
\end{itemize}
($\omega^+$ is the frequency and $\alpha^+:=2\pi/\lam_x^+$ and $\beta^+:=2\pi/\lam_z^+$ the streamwise and spanwise wavenumbers in wall units).
Section \S\ref{turb_alpha} considers 2D  and 3D streamwise-dependent modes as follows
\begin{itemize}
\item \S\ref{turb_streamwise2D}, streamwise-2D case with $\beta^+=0$.
\item \S\ref{turb_3D} the 3D case where $\alpha^+ \neq 0$ and $\beta^+ \neq 0$.
\end{itemize}
A final section, \S\ref{discussion}, then summarises all the various scaling results and gives answers to the motivating questions.

%
%

%
%

\section{Formulation \label{Formulation}}

We start by stating the linearised Navier-Stokes equations with some forcing in planar geometry, $(x,y,z) \in {\mathbb R} \times [-1,1] \times {\mathbb R}$, for small perturbations $\bhu(\bx,t)$ on top of a steady 1-D flow $U(y)\bhx$,
\begin{align}
\left( \frac{\partial}{\partial t} +U \frac{\partial}{\partial x} \right) \bhu 
+ \tilde{v} \frac{dU}{dy} \bhx &+\bnab {\tilde p} -\frac{1}{Re} \Delta \bhu = \bhf, \label{NS}\\
\bnab \cdot \bhu & = 0   \label{incompress}
\end{align}
where $Re:=hU_m/\nu$ ($h$ is the half-channel height, $U_m$ is a typical speed such as the midplane speed in pressure-driven channel flow and $\nu$ is the kinematic viscosity).  
Given the linearity of these, the resolvent problem can be formulated for each Fourier component of the force, ${\bf f}(\alpha,y,\beta,\omega) e^{i(\alpha x+\beta z-\omega t)}$, where
\beq
\bhf (\bx,t)= \int^\infty_{-\infty} \int^\infty_{-\infty} \int^{\infty}_{-\infty} {
\bf f}(y; \alpha,\beta,\omega) e^{i(\alpha x+\beta z-\omega t)}\, d\alpha \,d\beta \,d\omega
\eeq
which gives the corresponding response $\bu(y; \alpha,\beta,\omega) e^{i(\alpha x+\beta z- \omega t)}$ where, by convention, the phase speed $c:=\omega/\alpha$.
The force $\bhf$ can also be taken as divergence-free since, by the Helmholtz decomposition, it can be split into a divergence-free part and a gradient part which can be absorbed into the pressure. Hence, without loss of generality,
\beq
i \alpha f_x+\frac{df_y}{dy}+ i \beta f_z =0
\label{div_f}
\eeq
where ${\bf f}=f_x \bhx+f_y \bhy+f_z \bhz$. The pressure is usually eliminated by either projecting $\bu$ onto a complete set of incompressible fields \citep{McKeon10} or by standard equation manipulations \cite{Moarref13}. Following the latter approach,
$-\bhy \cdot \bnab \times \bnab \times$(\ref{NS}) and $\bhy \cdot \bnab \times$(\ref{NS}) give the two scalar equations for the wall-normal velocity, $v:= \bhy \cdot \bu$,  and vorticity, $\eta:=\bhy \cdot \bnab \times\bu=i \beta u-i \alpha w$,
\beq
\left[ 
\begin{array}{cc}
-i \omega -\LL_{OS} &  0 \\
& \\
i \beta U^{'} & -i\omega- \LL_{SQ}
\end{array}
\right] 
\left[\begin{array}{c} 
v\\
\\
\eta
\end{array}
\right]
= \left[ 
\begin{array}{c} 
f_y\\
\\
f_\eta
\end{array}
\right]
\label{v-f}
\eeq
where $f_\eta:= \bhy \cdot \bnab \times {\bf f}= i \beta f_x-i \alpha f_z$, (\ref{div_f}) is used and the Orr-Sommerfeld and Squire operators are defined as
\begin{align}
\LL_{OS} \,&:=\, (D^2-k^2)^{-1} \left[\frac{1}{Re} (D^2-k^2)^2 - i \alpha U (D^2-k^2) + i \alpha U''\right], \\
\LL_{SQ}    \,&:=\, \frac{1}{Re} (D^2-k^2) -i \alpha U. 
\end{align}
Here  $k^2:= \alpha^2+\beta^2$,  $D:=\frac{d}{dy}$ (note $\LL_{OS}=(D^2-k^2)^{-1} {\mathcal L}_{OS}$ and $\LL_{SQ}=-{\mathcal L}_{SQ}$ where ${\mathcal L}_{OS}$ and ${\mathcal L}_{SQ}$ are the Orr-Sommerfeld and Squire operators defined in (3.29) and (3.30) of \cite{Schmid01}),  $U':=dU/dy$ and $U'':=d^2U/dy^2$.
The inverse operator $(D^2-k^2)^{-1}$ needs boundary conditions to be properly specified and the appropriate ones here are that the inverse operator maps into the space of fields which vanish at $y=\pm 1$. 

It is usual to measure the response of $\bu$ with respect to ${\bf f}$ in the energy norm
\beq
\|\bu \|^2:= \int^1_{-1} |u|^2+|v|^2+|w|^2\, dy = \int^1_{-1} |v|^2 +\frac{|Dv|^2+|\eta|^2}{k^2} \,dy
\eeq
since
\beq
u= \frac{i (\alpha Dv- \beta \eta)}{k^2}, \quad \& \quad w=  \frac{i( \beta Dv+ \alpha \eta)}{k^2}.
\eeq
Hence we define the inner product
\beq
\biggl\<
\left[
\begin{array}{c}
v_1 \\
\eta_1
\end{array}
\right]
, 
\left[
\begin{array}{c}
v_2 \\
\eta_2
\end{array}
\right]
\biggr\>_E
\quad := \quad 
\int^1_{-1}  
Dv_1^* Dv_2 +k^2 v_1^* v_2 +\eta_1^* \eta_2
\, dy
\label{inner_product}
\eeq
(dropping the division by $k^2$ for clarity) so
\beq
\biggl\| 
\left[ \begin{array}{c}
v \\
\eta
\end{array}
\right]
\biggr\|_E^2 := \int^1_{-1} |Dv|^2 + k^2 |v|^2 + |\eta|^2 \, dy
\eeq
Note (\ref{div_f}) ensures that the norm also correctly measures the `energy' of the forcing (up to the same suppressed factor of $k^2$).

We can now define the resolvent $\RR(\alpha,\beta, \omega)$ as
\beq
\left[\begin{array}{c} 
v\\
\\
\eta
\end{array}
\right]
=
\RR(\alpha,\beta,\omega) 
\left[ 
\begin{array}{c} 
f_y\\
\\
f_\eta
\end{array}
\right]
:=
\left[ 
\begin{array}{cc}
-i \omega -\LL_{OS} &  0 \\
& \\
i \beta U' & -i\omega- \LL_{SQ}
\end{array}
\right]^{-1}
\left[ 
\begin{array}{c} 
f_y\\
\\
f_\eta
\end{array}
\right]
\label{Resolvent}
\eeq
which has  the leading singular value,
\beq
\sigma_1:= \max_{(f_y\,\,f_\eta)^T} \frac{\|\RR (f_y \,\,\, f_\eta)^T\|_E}{ \| (f_y \,\,\, f_\eta)^T\|_E},
\label{sing_value}
\eeq
with other subdominant values, $\sigma_i$, defined by local rather than global maxima of decreasing magnitude as $i$ increases (so $\sigma_1 \geq \sigma_2 \geq \sigma_3\geq \ldots$). This makes it clear that the choice of norm is just as important as the operator $\RR$ in defining the singular values $\sigma_i$. Finally, it is worth noting that $\sigma$ has the dimensions of time as it is a ratio of a response velocity amplitude  to a force per unit mass or acceleration. 

\subsection{SVD and Singular Values}

Practically (i.e. after some sort of discretization), the singular values of $\RR$ can be computed efficiently by carrying out a singular value decomposition (SVD) of the matrix linking the three velocity and force components as discussed in \cite{Moarref13}, 
\beq
\left[
\begin{array}{c}
u \\ v \\ w
\end{array}
\right]
=
\Resol(\alpha,\beta, \omega)
\left[
\begin{array}{c}
f_x \\ f_y \\ f_z 
\end{array}
\right]
:=\frac{1}{k^2}\left[ \begin{array}{cc}
i\alpha D & -i \beta\\
k^2 & 0 \\
i \beta D & i \alpha
\end{array}
\right]
\RR(\alpha,\beta,\omega)
\left[ \begin{array}{ccc}
-i \alpha \Delta^{-1} D & -k^2\Delta^{-1} &  i \beta \Delta^{-1}D\\
i \beta & 0 &  -i \alpha
\end{array}
\right]
\left[
\begin{array}{c}
f_x \\ f_y \\ f_z
\end{array}
\right]
\label{resolvent_form}
\eeq
so that the Euclidean norm and energy norm coincide. An equivalent primitive variable formulation used here is
\beq
\Resol(\alpha,\beta, \omega)
:=
{\mathbb S}
\left[ 
\begin{array}{cccc}
i\omega -\LL_S & U' & 0 & i \alpha \\
0                                        & i\omega -\LL_S & 0 & D\\
0 & 0 & i\omega -\LL_S & i \beta \\
i \alpha & D & i \beta & 0
\end{array}
\right]^{-1}
{\mathbb S}^T
 \qquad {\rm with} \quad 
{\mathbb S}:= 
\left[
\begin{array}{cccc}
1 & 0 & 0 & 0\\
0 & 1 & 0 & 0\\
0 & 0 & 1 & 0
\end{array}
\right]
\label{primitive}
\eeq
(the last `pressure' row of the main matrix is the incompressibility condition) since it involves at worst only second order differential operators, is straightforward to code and offers a complementary formulation to (\ref{Resolvent}). Either way, SVD gives the decomposition
\beq
\Resol = \UU \Sigma \VV^H
\label{SVD}
\eeq
where the columns of the orthonormal matrix $\UU$ are the left singular (velocity) vectors, the diagonal matrix $\Sigma$ has positive real numbers - $\sigma_i$, the singular values - on the diagonal and the columns of the also orthonormal matrix $\VV$ are the right (force) singular vectors ($\,^H$ is Hermitian conjugate). Importantly, the non-zero singular values of $\RR$ are the same as those of $\Resol$ and the corresponding singular vectors are different representations of the same physical quantities.

\subsection{Connection to the Orr-Sommerfeld and Squire operators}

While not optimal for practical computation, the formulation (\ref{Resolvent}) is the way to make direct contact with the classical Orr-Sommerfeld \citep{Orr07, Sommerfeld08} and Squire's eigenvalue problems \citep{Squire33} (e.g. see the texts \cite{DrazinReid81,Schmid01}). Rewriting (\ref{Resolvent}) as
\beq
\LL(\alpha,\beta,\omega) 
\left[\begin{array}{c} 
v\\
\\
\eta
\end{array}
\right]
:=
\left[ 
\begin{array}{cc}
-i \omega -\LL_{OS} &  0 \\
& \\
i \beta U' & -i\omega- \LL_{SQ}
\end{array}
\right]
\left[\begin{array}{c} 
v\\
\\
\eta
\end{array}
\right]
=
\sV \sSigma \sU^H
\left[ 
\begin{array}{c} 
v\\
\\
\eta
\end{array}
\right]
=
\left[ 
\begin{array}{c} 
f_y\\
\\
f_\eta
\end{array}
\right]
\label{invResolvent}
\eeq
where $\sV$ and $\sU$ are the left and right singular vectors (respectively) of $\LL$ using the inner product (\ref{inner_product}) {\em or}, since the pseudo-inverse of $\LL$ is $\RR$, the right and left singular vectors (respectively) of $\RR$.
As a further consequence, the non-zero singular values of $\LL$ contained in $\sSigma$ are the reciprocal of the non-zero singular values of $\RR$ and $\Resol$ contained in $\Sigma$, that is
\beq
\sSigma_{ij} = \left\{ \begin{array}{cl}
                        0          & \quad i \neq j\\
                        1/\sigma_i &  \quad i = j \,\, \& \,\, \sigma_i \neq 0\\
                        0          &  \quad i = j \,\, \& \,\, \sigma_i = 0\\
                        \end{array} \right.
\qquad {\rm and } \qquad \RR=\sU \Sigma \sV.
\eeq
This opens up the possibility of computing the SVD of the resolvent $\RR$ (or equivalently $\Resol$) by finding the eigenvalues, $\mu$, and eigenvectors of either
\beq
\LL^+ \LL = \sU \sSigma^2 \sU^H \qquad {\rm or} \qquad \LL \LL^+ = \sV \sSigma^2 \sV^H
\eeq
where the adjoint $\LL^+$ of $\LL$ is defined in the usual way,
\beq
\biggl\<
\LL^+\left[
\begin{array}{c}
v_1 \\
\eta_1
\end{array}
\right]
, 
\left[
\begin{array}{c}
v_2 \\
\eta_2
\end{array}
\right]
\biggr\>_E 
=
\biggl\<
\left[
\begin{array}{c}
v_1 \\
\eta_1
\end{array}
\right]
, 
\LL\left[
\begin{array}{c}
v_2 \\
\eta_2
\end{array}
\right]
\biggr\>_E ,
\eeq
so 
\beq
\LL^+(\alpha,\beta,\omega) 
\left[\begin{array}{c} 
v\\
\\
\eta
\end{array}
\right]
=
\left[ 
\begin{array}{cc}
i \omega -\LL^+_{OS} &  i \beta (D^2-k^2)^{-1} U' \\
& \\
0  & i\omega- \LL^+_{SQ}
\end{array}
\right]
\eeq
where
\begin{align}
\LL^+_{OS} \,&:=\, (D^2-k^2)^{-1} \left[\frac{1}{Re} (D^2-k^2)^2+i \alpha U (D^2-k^2) + 2i \alpha U^{'}D \right], \\
\LL^+_{SQ} \,&:=\, \frac{1}{Re} (D^2-k^2) +i \alpha U,
\end{align}
(e.g. see p88 of \cite{Schmid01}). In fact, we approach this 12th order eigenvalue problem by splitting it into the usual Orr-Sommerfeld-Squire problem coupled to the dual problem as follows
\beq
\LL \left[
\begin{array}{c}
v_1 \\
\eta_1
\end{array}
\right]  = \left[
\begin{array}{c}
v_2 \\
\eta_2
\end{array}
\right] \qquad \& \qquad
\LL^+
\left[
\begin{array}{c}
v_2 \\
\eta_2
\end{array}
\right]
=
\mu 
\left[
\begin{array}{c}
v_1 \\
\eta_1
\end{array}
\right].
\label{OS_AdjOS}
\eeq
So that normalised eigenvectors $(v_1 \,\, \eta_1)^T$ of $\LL^+ \LL$ are `response modes' \cite{McKeon10} (or `resolvent modes' \cite{Moarref13}) and columns of $\sU$ whereas normalised eigenvectors $(v_2 \,\, \eta_2)^T$ of $\LL \LL^+$ are `forcing modes' \citep{Moarref13} and columns of $\sV$, with 
\beq
\mu_i = \frac{1}{\sigma_i^2}
\label{defn_mu}
\eeq
so the dimensions  of $\mu$ are $1/$time$^2$.
An important consequence of (\ref{OS_AdjOS}) to be exploited later is the fact that 
\beq
\biggl\| 
\left[ \begin{array}{c}
v_2 \\
\eta_2
\end{array}
\right]
\biggr\|_E^2
=
\biggl\<
\left[
\begin{array}{c}
v_1 \\
\eta_1
\end{array}
\right]
, \LL^+ \LL
\left[
\begin{array}{c}
v_1 \\
\eta_1
\end{array}
\right]
\biggr\>_E
=
\mu
\biggl\<
\left[
\begin{array}{c}
v_1 \\
\eta_1
\end{array}
\right]
, 
\left[
\begin{array}{c}
v_1 \\
\eta_1
\end{array}
\right]
\biggr\>_E
=
\mu
\biggl\| 
\left[ \begin{array}{c}
v_1 \\
\eta_1
\end{array}
\right]
\biggr\|_E^2
\label{innerproduct_ratio}
\eeq
which will be used to determine $\mu$: the smallest $\mu$ corresponds to the largest singular value.
The asymptotic analysis of the resolvent operator around the laminar profile requires uncovering the high-Re asymptotic structure of the eigenvectors and eigenvalues in (\ref{OS_AdjOS}), which written out are 

\begin{align}
i \alpha (U-c)(D^2-k^2) v_1-i \alpha U'' v_1-\frac{1}{Re}(D^2-k^2)^2 v_1 & \, =\,  (D^2-k^2) v_2, \label{eqn1}\\
i \alpha (U-c)\eta_1-\frac{1}{Re}(D^2-k^2) \eta_1 + i \beta U' v_1 & \, = \,  \eta_2, \label{eqn2}\\
& \nonumber  \\
-i \alpha (U-c)(D^2-k^2)v_2-2 i \alpha U' D v_2 -\frac{1}{Re}(D^2-k^2)^2 v_2 +i \beta U' \eta_2& \, = \, \mu (D^2-k^2) v_1, \label{eqn3}\\
-i \alpha (U-c)\eta_2-\frac{1}{Re}(D^2-k^2) \eta_2 &\, = \, \mu \, \eta_1. \label{eqn4}
\end{align}
For the main streamwise-dependent case, $\alpha \neq 0$, the further rescaling
\beq
V_2 :=v_2/\alpha, \quad
\Eta_2 :=\eta_2/\alpha \quad 
\hmu:= \mu/\alpha^2, \quad \aRe:= \alpha Re
\eeq
with the definition 
\beq
b:= \frac{\beta}{\alpha}
\eeq
simplify the equations to 
\begin{align}
i (U-c)(D^2-k^2) v_1-i U'' v_1-\frac{1}{\aRe}(D^2-k^2)^2 v_1 & \, =\,  (D^2-k^2) V_2,
\label{rescaled_eqn1}\\
i (U-c)\eta_1-\frac{1}{\aRe}(D^2-k^2) \eta_1 + i b U' v_1 & \, = \,  \Eta_2, \label{rescaled_eqn2}\\
& \nonumber  \\
-i (U-c)(D^2-k^2)V_2-2 i U' D V_2 -\frac{1}{\aRe}(D^2-k^2)^2 V_2 +i b U' \Eta_2 & \, = \, \hmu (D^2-k^2) v_1, \label{rescaled_eqn3}\\
-i (U-c)\Eta_2-\frac{1}{\aRe}(D^2-k^2) \Eta_2 &\, = \, \hmu \, \eta_1. \label{rescaled_eqn4}
\end{align}
($H$ being used as `capital' $\eta$). These emphasize that, just like in classical Orr-Sommerfeld analysis, the key large parameter is $\aRe:=\alpha Re$ rather than $Re$. \\

%
%
We make one useful last observation before leaving this section: $v_1$ can be assumed a real function in the 2D problem $(i \omega -\LL_{OS}^+)(-i \omega -\LL_{OS}) v_1 = \mu v_1$. This is because
\begin{align}
(i \omega -\LL_{OS}^+)(-i \omega -\LL_{OS}) & = \omega^2 -2 \alpha \omega (D^2-k^2)^{-1} \biggl[ U(D^2-k^2)\biggr]
                                            +(D^2-k^2)^{-1}\biggl\{ \frac{1}{Re}(D^2-k^2)^3+\alpha^2 U^2 (D^2-k^2) \nonumber \\
                                            & \hspace{4.5cm} -\alpha U U'' +2 \alpha^2 U' D (D^2-k^2)^{-1}\biggl[ U(D^2-k^2)-U'' \biggr]  \biggr\}
                                            \label{real_v1}
\end{align}
is a real self-adjoint operator. 

%
%
\section{Asymptotics: Laminar mean \label{Asymptotics_lam}}

Since the laminar profile for channel flow
\beq
U(y):= 1-y^2
\eeq
is symmetric in $y$, equations (\ref{eqn1})-(\ref{eqn4}) permit two types of solution defined by their symmetry about the midplane $y=0$. These are labelled as follows:
\begin{align}
{\rm symmetric:} \qquad \qquad (v_1,\eta_1,v_2, \eta_2)(-y) \, &= \, (\; \; \, v_1,-\eta_1,\; \; \,v_2, -\eta_2)(y) \label{even} \\
{\rm antisymmetric:} \qquad \qquad (v_1,\eta_1,v_2,\eta_2)(-y)  \, &= \, (-v_1,\; \; \,\eta_1,-v_2,\; \; \,\eta_2)(y)    \label{odd}
\end{align}
In what follows, we therefore only consider solutions in the upper half of the channel, $y \in [0,1)$ coupled with the appropriate symmetry conditions at the midplane. Numerical solutions emphasize the importance of critical layers of width $\R^{-1/3}$ centred around $y_c$ where $U(y_c)=c$ familiar from analysing the Orr-Sommerfeld eigenvalue problem equation. Given only the upper half of the channel is being considered, a critical layer variable 
\beq
\xi := (y-y_c)\R^{1/3}
\eeq
can be defined where $y_c>0$ and $U(y_c)=c$. The challenge is then to solve the `outer' inviscid equations and match them across the `inner' viscous critical layer for solutions outside the critical layer: the viscous wall layers are never important in  what follows.

The presentation below starts by treating two situations - \S \ref{1D} and \S \ref{spanwise2D} - where there is no critical layer in the flow domain. Then the singular values scale simply like $O(Re^0)$ as they are determined to leading order asymptotically by an inviscid problem. Non-trivial (and larger) singular value scalings need a critical layer in the flow domain.

%
%

\subsection{Laminar 1D ($\alpha=\beta=0$) \label{1D}}

For $\alpha=\beta=0$, $v_1(y)=v_2(y)=0$ by continuity and boundary conditions leaving the simple system 
\begin{align}
(-i \omega  -\frac{1}{Re}D^2) u_1 \, &=\, u_2, \label{1D_1} \\
(\quad i \omega -\frac{1}{Re}D^2) u_2 \, &=\, \mu u_1 \label{1D_2}
\end{align}
for either $u$ (as shown with vanishing b.c.s for both $u_1$ and $u_2$) ) and/or $w$. This is simply
\beq
(\omega^2 +\frac{1}{Re^2} D^4) u_1 \,=\, \mu u_1
\eeq
subject to $u_1(\pm 1)=(-i \omega -\tfrac{1}{Re}D^2) u_1(\pm 1) =u_2(\pm 1)=0$. The corresponding eigenvalues and eigenfunctions are
\begin{align}
u_1 = \left\{
\begin{array}{lclr}
\sin y\sqrt[4]{(\mu-\omega^2)Re^2}, & \qquad &\mu = \omega^2+n^4 \pi^4/Re^2, &\quad n=1,2,\ldots\\
& & \\
\cos y\sqrt[4]{(\mu-\omega^2)Re^2}, & & \mu = \omega^2+(n-\tfrac{1}{2})^4 \pi^4/Re^2 & \quad n=1,2.\ldots
\end{array}
\right.
\label{1D_sigma}
\end{align}
so $\sigma=1/\sqrt{\mu}=O(1)$ as $Re \rightarrow \infty$.

%
%

\subsection{Laminar Spanwise 2D ($\alpha=0$) \label{spanwise2D} }

With $\alpha=0$, $\omega$ needs to be reinstated (as $c= \omega/\alpha \rightarrow \infty$) and then the equations (\ref{eqn1})-(\ref{eqn4}) read

\begin{align}
-i \omega (D^2-\beta^2) v_1-\frac{1}{Re}(D^2-\beta^2)^2 v_1 & \, =\,  (D^2-\beta^2) v_2, \label{eqn1_beta}\\
-i \omega \eta_1-\frac{1}{Re}(D^2-\beta^2) \eta_1 + i \beta U' v_1 & \, = \,  \eta_2, \label{eqn2_beta}\\
& \nonumber  \\
i \omega (D^2-\beta^2)v_2-\frac{1}{Re}(D^2-\beta^2)^2 v_2 +i \beta U' \eta_2 & \, = \, \mu (D^2-\beta^2) v_1, \label{eqn3_beta}\\
i \omega \eta_2-\frac{1}{Re}(D^2-\beta^2) \eta_2 &\, = \, \mu \, \eta_1. \label{eqn4_beta}
\end{align}
There is no critical layer and so the viscous terms can be dropped at leading order (ignoring the non-slip boundary conditions). The remaining inviscid equations then reduce to the 2nd order eigenvalue problem
\beq
D^2 v_1 = \beta^2 \left[ 
1- \frac{\mu U'^{2}(y)}{(\mu - \omega^2)^2} \right]v_1
\qquad {\rm with}\quad v_1(\pm 1)=0
\label{2D_beta_eqn}
\eeq
which can be solved for eigenfunctions even or odd about $y=0$. Clearly in both cases at leading order, $\sigma= 1/\sqrt{\mu}=O(1)$ as $Re \rightarrow \infty$.

It is worth remarking that \cite{Jovanovic05} plots $\sup_{\omega} \sigma_1(\alpha,\beta,\omega)$ over $(\beta,\alpha)$ for $Re=2000$ and finds a global maximum at $\alpha=0$ and  $\beta=O(1)$. The above discussion and (\ref{2D_beta_eqn}) assumes $\omega=O(Re^0)$ whereas to get this maximum needs $\omega=O(Re^{-1})$ which is the well-known slow viscous timescale for rolls to generate streaks.  Assuming this frequency scaling substantially changes the leading eigenvalue problem. Specifically, rescaling as follows 
\beq
v_2= \bar{v}_2/Re, \quad \eta_1 = Re\, \bar{\eta}_1, \quad \eta_2 = \bar{\eta}_2/Re^2, \quad \omega = \bar{\omega}/Re, \qquad \mu= \bar{\mu}/Re^4
\eeq
where all the barred variables are O(1) elevates the viscous terms to the leading balance which is now 
\begin{align}
[\,-i \bar{\omega} -(D^2-\beta^2)\,] (D^2-\beta^2)v_1 & \, =\,  (D^2-\beta^2) \bar{v}_2, \\
[\,-i \bar{\omega} -(D^2-\beta^2)\,] \bar{\eta}_1 + i \beta U' v_1 & \, = \,  0, \\
& \nonumber  \\
[\,i \bar{\omega} -(D^2-\beta^2)\,](D^2-\beta^2) \bar{v}_2 +i \beta U' \bar{\eta}_2 & \, = \, 0,\\
[\,i \bar{\omega} -(D^2-\beta^2) \,] \bar{\eta}_2 &\, = \, \bar{\mu} \,\eta_1. 
\end{align}
At $\beta = 1.62$ (motivated by Table 4.2 on p131 of \cite{Schmid01}), the leading (smallest) eigenvalue, which has $v_1$ symmetric in $y$, is minimized as $\bar{\omega} \rightarrow 0$  with the result 
\beq
\sup_{\bar{\omega}} \, \bar{\mu}\,=\,\mu Re^4 \,= \, 9.0762\times 10^4 \qquad \Rightarrow \quad \sigma_1= 0.0033193Re^2= (Re/17.357)^2.
\eeq
This is the peak energy growth of $(Re/17.4)^2$ quoted in \cite{Schmid01} (Table 4.2). There is another ground state (antisymmetric $v_1$) with $\sigma=(Re/19.151)^2$ and higher singular values appear to scale similarly with $Re^2$ but with much smaller numerical coefficients: e.g. the second and third singular values for each symmetry are $\approx 0.04$ and $\approx 0.006$ smaller than the corresponding first.

\subsection{Laminar Streamwise 2D ($\beta=0$) \label{streamwise2D}}

Here now $\alpha \neq 0$ but  $\beta=0$ and, as is well known in Orr-Sommerfeld analysis, the wall-normal vorticity then decouples from the wall-normal velocity. This means these subproblems can be treated separately. We start with the wall-normal velocity problem defined by (\ref{rescaled_eqn1}) and (\ref{rescaled_eqn3}).

\subsubsection{Laminar Streamwise 2D ($\beta=0$): Primary Velocity modes}

We refer to dominant singular values as the `primary' modes and the non-dominant modes as `secondary' modes. This section is the first time this distinction is needed.
The relevant scalings for the primary modes are
%
%
\begin{align}
v_1 & = \left\{ 
\begin{array}{lr}
    v_{10}(y)+O(\R^{-1/3})+\ldots & \qquad {\rm outside \: c.l.}\\
    & \\
v_{10}(y_c)+\R^{-1/3}\tv_{11}(\xi) +\ldots & \qquad {\rm inside \: c.l.}\\
\end{array}
\right. \\
 &  \nonumber \\
\frac{v_2}{\alpha}=V_2 & = \left\{ 
\begin{array}{lr}
   \hspace*{2.5cm} \R^{-1} V_{20}(y)+O(\R^{-4/3})+\ldots & \qquad {\rm outside \: c.l.}\\
    & \\
   \R^{-2/3}\tV_{20}(\xi) +O(\R^{-1})+\ldots & \qquad {\rm inside \: c.l.}\\
\end{array}
\right.\\
& \nonumber \\
\frac{\mu}{\alpha^2}=\hmu & = \quad \R^{-1}\bar{\mu}+O(\R^{-4/3})+\ldots
\end{align}
where velocity fields dependent on $\xi$ in the critical layer (c.l.) are indicated by ${\tilde \quad}$.
The key equations are (\ref{rescaled_eqn1}) expressed to leading order outside and inside the critical layer 
\begin{align}
(D^2-\alpha^2)v_{10} & \, =\, \frac{U''}{U-c} v_{10},  \label{2D_P1}\\
(\, iU'_c \xi -D_\xi^2\, ) D_\xi^2\tv_{11} & \, = \, D_\xi^2 \tV_{20}+iU''_c v_{10}(y_c) \label{2D_P2} 
\end{align}
and the leading order version of (\ref{rescaled_eqn3}) in the critical layer
\beq
(\, D^4_{\xi}   +iU'_c \xi D_{\xi}^2 +2 i U'_c D_{\xi} \,)\tV_{20}  =
\, D_\xi^2(D_\xi^2+iU'_c \xi)\tV_{20} = \, 0  \label{2D_P3}
\eeq
where $ D_\xi:= \frac{d}{d\xi}=\R^{1/3}D$, $U'_c=U'(y_c)$ and $U''_c=U''(y_c)$.  Equation (\ref{2D_P3}) needs to be solved subject to vanishing boundary conditions as $\xi \rightarrow \pm \infty$ as $V_{20}=O(\R^{-1/3} \tV_{20})$ and conveniently can be integrated immediately twice to give the problem
\beq
(D_\xi^2+iU'_c \xi)\tV_{20} = C \qquad {\rm with} \quad  \tV_{20} \rightarrow 0 \,\,\, {\rm as} \,\,\, |\xi| \rightarrow \infty
\label{ScorerEqn}
\eeq
where $C=C_R+iC_I$ is a complex constant (a linear term on the RHS is disallowed by the b.c.s.). This inhomogeneous  Airy equation is satisfied by Scorer's functions \cite{Scorer50}. In what follows, it is more convenient to use an integral solution representation
\beq
\tV_{20}(\xi) \, = \,-\frac{C}{( U'_c)^{2/3} } \int^\infty_0 
\exp[\,i(U'_c)^{1/3} \xi t -\frac{t^3}{3}\,] dt
\label{V_20}
\eeq
which is clearly vanishes as $|\xi| \rightarrow \infty$ ($\sim 1/\xi$ via Watson's lemma) and  allows the required integrals of $\tV_{20}$ to be evaluated (see Appendix A).

The outer problem for $v_{10}$ has to be solved over $(0,y_c)$ and $(y_c,1)$ separately to identify the jump in gradient of $v_{10}$ at $y_c$ (Frobenius analysis there indicates that $v_{10}$ has to be continuous). In the  Orr-Sommerfeld problem, this  is complicated by the fact that $c$ is unknown and complex leading to a generally complex solution. Here, $c=\omega/\alpha$ is pre-specified and real leading to a {\em unique} (up to an amplitude) and {\em real} solution for each midplane symmetry. To see this, consider the symmetric case, for example,  where $v_{10}(0)=1$ (thereby setting the amplitude and phase) and $Dv_{10}(0)=0$ which is sufficient to integrate the 2nd-order ODE for $v_{10}$ across to $y=y_c$. This produces a real value for $v_{10}(y_c)$ which, through continuity is used to initiate the further computation of $v_{10}$ from $y_c$ to $1$. A unique and  real $Dv_{10}(y_c^+)$ differing from $Dv_{10}(y_c^-)$ can be found for which $v_{10}(1)=0$, the wall boundary condition. This procedure reveals the  (real) jump in $Dv_{10}$
at $y=y_c$ which has to be smoothly adjusted across in the critical layer and thereby determines the amplitude and phase of $\tV_{20}$. 

Although  the critical layer problem given by equation (\ref{2D_P2}) resembles the corresponding Orr-Sommerfeld problem when $\tV_{20}$ is dropped, it differs significantly in that it only has to be solved on the real line rather than in the complex plane. This means that different Frobenius expansions \citep[e.g.][p195]{Maslowe81} can be adopted `either side' of $y_c$ as follows
\beq
Dv_{10} \sim \left\{
\begin{array}{lr}
\frac{U''_c}{U'_c} v_{10}[\,\ln(y-y_c)+1\,]+A_+  +\ldots & \qquad y \rightarrow  y_c^+, \\
                                                 &               \\
\frac{U''_c}{U'_c} v_{10}[\,\ln(y_c-y)+1\,]+A_- +\ldots & \qquad y  \rightarrow y_c^-. 
\end{array}
\right.
\label{Frobenius}
\eeq
so 
\beq
\left[ Dv_{10} \right]^+_- := \lim_{\delta \rightarrow 0} \biggl[\, Dv_{10}(y_c+\delta)-Dv_{10}(y_c-\delta)\, \biggr] 
\, =\, \left[ D_\xi \tv_{11} \right]^+_-\, =\, A_+ - A_-
\label{jump}
\eeq
where $A_{\pm}$ are real constants reflecting the possibly different coefficients for the regular Frobenius series $v_{10}= A_{\pm} (y-y_c)+ O(y-y_c)^2$ for either side of $y_c$ and there is no complex argument issue (or phase jump across the critical layer) which is so central to solving  the Orr-Sommerfeld eigenvalue problem. 

\begin{figure}
    \captionsetup{width=\columnwidth}
    \centering
        \includegraphics[width=0.235\linewidth]{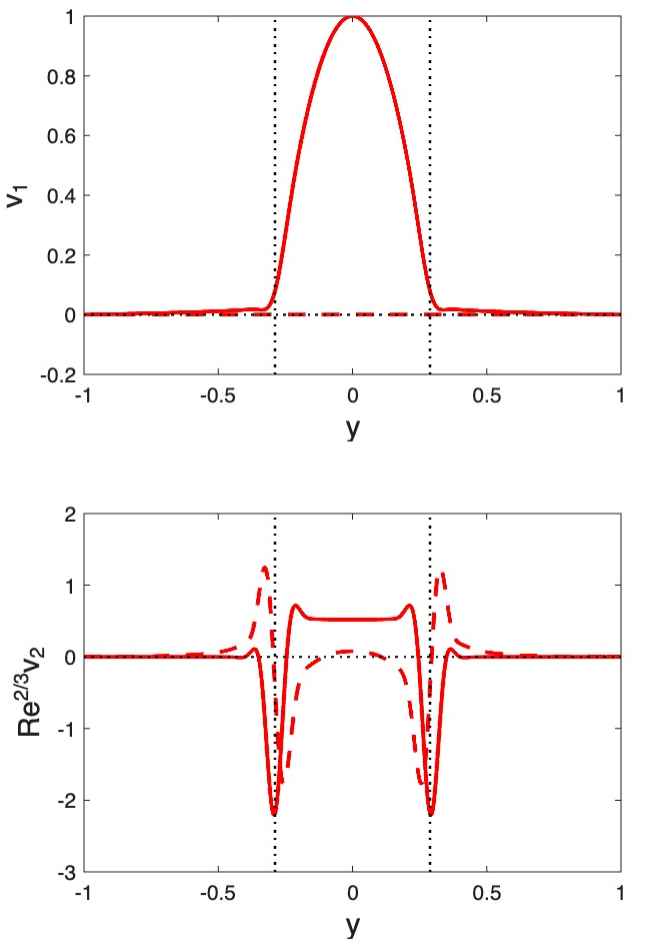}
        \includegraphics[width=0.24\linewidth]{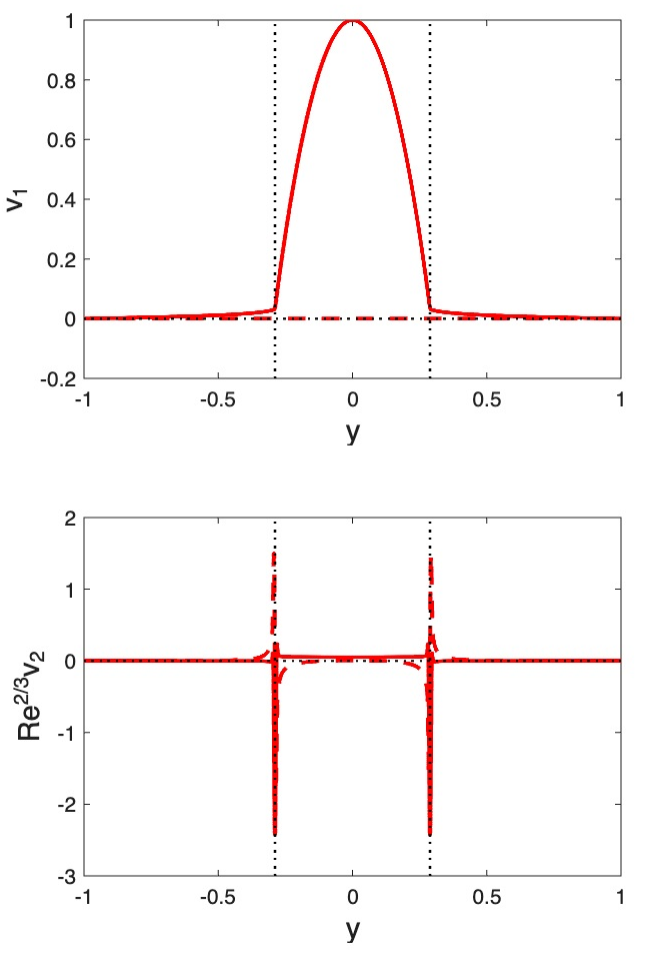}       
        \includegraphics[width=0.24\linewidth]{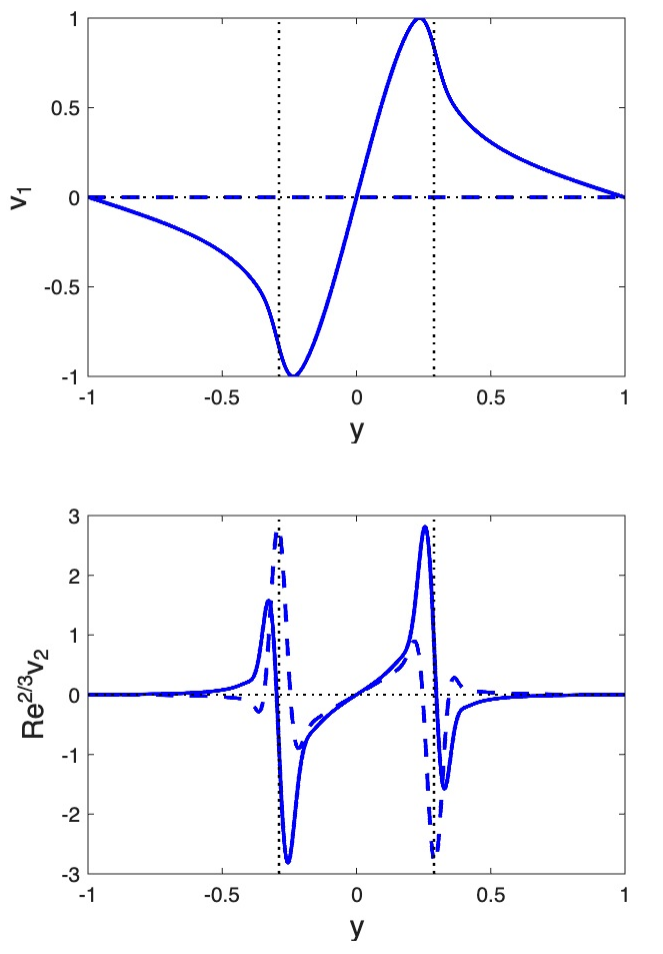}
        \includegraphics[width=0.24\linewidth]{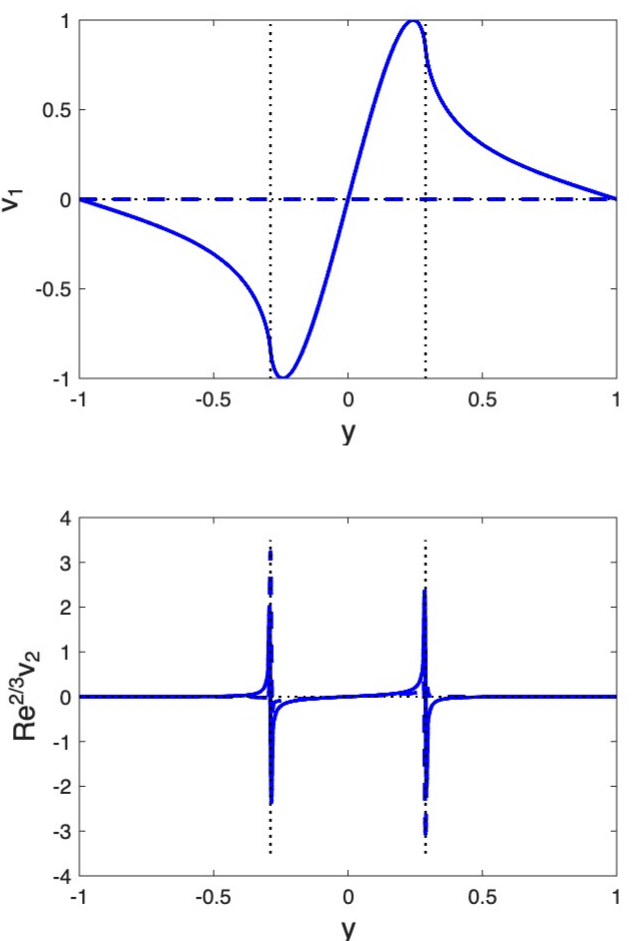}
    \caption{2D primary velocity states for the laminar resolvent: $\alpha=1.2$, $\omega=-1.1$ and $Re=10^5$ and $10^8$ (critical layers at $y=\pm 0.2887$) (note there is no linear instability for these wavenumbers). Red plots on the left are the symmetric ground state at $Re=10^6$ (first column) and $10^8$ (second column)  to demonstrate the subdominant internal structure (solid/dashed = real/imaginary parts). Blue plots are the antisymmetric ground state at $Re=10^6$ (third column) and $10^8$ (fourth column). The top line show $v_1$ normalised so that the largest complex amplitude is 1, and the bottom line shows the corresponding $v_2$ scaled up by $Re^{2/3}$.}    
\label{lam_2D_primary}
\end{figure}

Consistent with this, an entirely real  critical layer solution  $\tv_{11}(\xi)$ exists due to the observation in (\ref{real_v1}) which simplifies (\ref{2D_P2}) into real and imaginary parts as
\begin{align}
-D_\xi^2 (D_\xi^2 \tv_{11} ) & = D_\xi^2 \tV_{20}^R),               \label{2D_P2_real}\\
U'_c \xi D_\xi^2 \tv_{11}  & = D_\xi^2 \tV_{20}^I + U''_c v_{10}       \label{2D_P2_imag}
\end{align}
where $\tV_{20}^R(\xi)$ and $\tV_{20}^I(\xi)$ are real functions such that $\tV_{20}=\tV_{20}^R+i\tV_{20}^I$. Integrating (\ref{2D_P2_real}) twice
with vanishing asymptotic boundary conditions gives
\beq
D_\xi^2 \tv_{11} \, =\, -\tV_{20}^R   \label{v_{11}}
\eeq
%
%
and again
\beq
D_\xi \tv_{11} = A_{-} -\int^\xi_{-\infty} \tV_{20}^R(\bar{\xi})\, d\bar{\xi} \,=\,  A_+ +\int^\infty_\xi \tV_{20}^R(\bar{\xi})\, d\bar{\xi}
\eeq
Then for consistency
\beq
A_{+}-A_{-} \, =\, \int^\infty_{-\infty} \tV_{20}^R(\bar{\xi})\, d\bar{\xi}
               =\, \frac{C_R}{|U'_c|} \int^\infty_{-\infty} \int^\infty_0 \cos (X t)e^{-t^3/3}\, dt\, dX
                -  \frac{C_I}{|U'_c|} \int^\infty_{-\infty} \int^\infty_0 \sin (X t)e^{-t^3/3}\, dt\, dX
            \label{consistency}
\eeq
where $\lam:= (U'_c)^{1/3}$ and $X=\lam \xi$. The latter $C_I$-integral vanishes by antisymmetry in $X$ leaving an expression for $C_R$ in terms of the gradient jump across the critical layer
\beq
A_{+}-A_{-} \, =\, \frac{C_R}{2|U'_c|} \int^\infty_{-\infty} \int^\infty_{-\infty} e^{i X t-t^3/3}\, dt\, dX \,=\, \frac{\pi C_R}{|U'_c|}
\eeq
(see Appendix \ref{ScorerIntegrals}).
%
%
Substituting (\ref{v_{11}}) into (\ref{2D_P2_imag}) gives
\beq
(D_\xi^2 -U'_c\xi) \tV_{20}^R \,=\, U''_c v_{10}
\eeq
which, comparing with (\ref{2D_P3}), implies $C_I=-U''_c v_{10}$. Now to find $\mu$ we use (\ref{innerproduct_ratio})
\begin{align}
\mu:=\alpha^2 \hmu \, & = \, 
\biggl\| 
\left[ \begin{array}{c}
v_2 \\
0
\end{array}
\right]
\biggr\|_E^2 
\Biggl/
\biggl\| 
\left[ \begin{array}{c}
v_1 \\
0
\end{array}
\right]
\biggr\|_E^2 
\,=\,
\alpha^2 \biggl\| 
\left[ \begin{array}{c}
V_2 \\
0
\end{array}
\right]
\biggr\|_E^2 
\Biggl/
\biggl\| 
\left[ \begin{array}{c}
v_1 \\
0
\end{array}
\right]
\biggr\|_E^2 \Biggr.
\nonumber \\
& \sim \,
\frac{\alpha^2}{\R} \int^\infty_{-\infty}
| D_{\xi} \tV_{20} |^2 d\xi 
\Biggl/
\int^1_0 |Dv_{10}|^2+\alpha^2 |v_{10}|^2 \, dy 
\end{align}
as the critical layer solution $\tV_{20}$ is the dominant contribution to the numerator and (anti)symmetry is used about the midplane. Hence 
\begin{align}
\hmu \, & = \, \frac{|C|^2}{|U'_c|} \int^{\infty}_{-\infty}
\biggl|
\int^\infty_0 i t \,e^{iXt-t^3/3} \, dt \biggr|^2 \, dX
\Biggl/
\int^1_0 |Dv_{10}|^2+\alpha^2 |v_{10}|^2 \, dy,
\Biggr.\nonumber \\
& = \,
\frac{\pi |C|^2}{|U'_c|}
\Biggl/
\int^1_0 |Dv_{10}|^2+\alpha^2 |v_{10}|^2 \, dy
\end{align}
(again using Appendix \ref{ScorerIntegrals}) so
\beq
\sigma_1 = \frac{1}{ \sqrt{\mu} } 
\, \sim \, 
\frac{ \sqrt{ R}} { \alpha \sqrt{\hmu(\alpha)} } 
\, = \,
\frac{1}{|C|}\sqrt{ \frac{|U'_c|}{\alpha \pi}} \left[ \int^1_0 |Dv_{10}|^2+\alpha^2 |v_{10}|^2 \, dy  \right]^{1/2} \, \sqrt{Re}
\label{2D_P}
\eeq
There are symmetric and antisymmetric primary modes but only one each due to the uniqueness of the outer inviscid solution for each symmetry, or, put more simply, one primary mode per critical layer even though the modes are global: see Figure \ref{lam_2D_primary}. Table \ref{Table1} shows the convergence of the primary eigenvalues at large but finite $Re$ to the asymptotic values. The convergence is relatively slow as the next order correction is $O(Re^{-1/3})$ smaller so $Re$ needs to increase by $O(10^3)$ to get one extra digit. To corroborate this, employing Richardson extrapolation assuming an error series 
\beq
\sigma_1(Re)\,=\, \sigma_1(\infty)+A Re^{-1/3}+\ldots
\eeq
gives the correct values, $0.6789$ and $0.6757$, up to 4 d.p. for $\sigma_1(\infty)$  via 
$\sigma_1(\infty) \approx [\,10\sigma_1(10^{10})-\sigma_1(10^7)\,]/9$.

%
%

%
%
\begin{table}
\begin{center}
\begin{tabular}{@{}ccccc@{}}
$Re$   &\hspace*{0.75cm}&  $\sigma_1$ (symmetric)  &\hspace*{0.25cm}&  $\sigma_1$ (antisymmetric) \\
         &&                        & &                            \\  \hline
         &&                        & &                            \\
$10^5$   &&     0.6466            & &        0.6444             \\
$10^6$   &&     0.6646            & &        0.6614             \\
$10^7$   &&     0.6723            & &        0.6691             \\
$10^8$   &&     0.6759            & &        0.6727             \\
$10^9$   &&     0.6775            & &        0.6743             \\
$10^{10}$&&     0.6783            & &        0.6751             \\ 
         &&                       & &                            \\
$\infty$ &&     0.6789            & &        0.6757             \\
         &&                        & &                            \\ \hline
\end{tabular}
\end{center}
\caption{\label{Table1} Convergence of numerically computed primary singular values at finite $Re$ to the $Re \rightarrow \infty$ asymptotic predictions for $\alpha=1.2$ and $\omega=-1.1$ (note there is no linear instability for these wavenumbers.}
\end{table}

%
%
\begin{figure}
    \captionsetup{width=\columnwidth}
    \centering
        \includegraphics[width=0.95\linewidth]{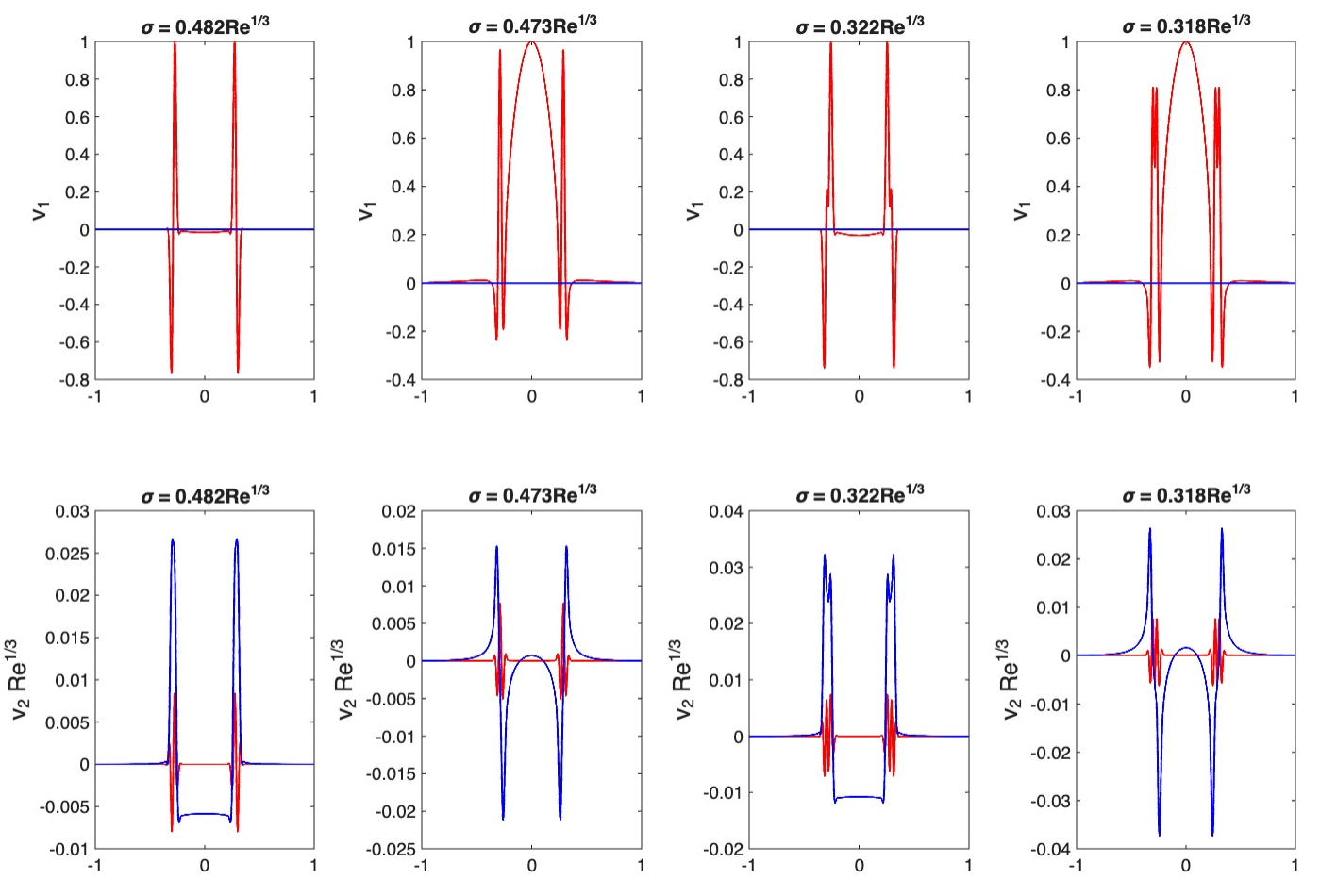}
    \caption{The first four 2D secondary symmetric velocity states for the laminar resolvent and $\alpha=1.2$, $\omega=-1.1$ (where the flow is linearly stable for all $Re$) and $Re=10^6$. Upper row is $v_1$ and lower row the corresponding $v_2$ scaled by $Re^{1/3}$. These show localised $v_1$ modes (1st and 3rd) from left and modes with internal structure (2nd and 4th from left). Real/imaginary parts in red/blue (modes are normalised so that $\max_y v_1=1$).}
\label{lam_2D_secondary_vel}
\end{figure}

%
%

\subsubsection{Laminar Streamwise 2D {\rm (}$\beta=0${\rm )}: Secondary Velocity modes}

The defining feature of the 2 primary modes is the fact that $\mu(D^2-\alpha^2)v_1$ on the right of (\ref{rescaled_eqn3}) is of higher order than the left hand side $v_2$ terms and so can be neglected at leading order. For all the other eigenfunctions - the secondary modes - this is no longer the case. This complication, however, is counterbalanced by the simplification that $v_1$ and $V_2$ are dominated by their critical layer solutions. Figure \ref{lam_2D_secondary_vel}  shows this for the first four symmetric modes with half of the $v_1$-eigenfunctions having minimal flow between the two critical layers ($\sigma/Re^{1/3}=0.482$ and $0.322$) and the other half ($\sigma/Re^{1/3}=0.473$ and $0.318$) possessing a significant outer flow (the antisymmetric states show the same phenomena). In either case, the critical layer is the dominant structure and the $Re \rightarrow \infty$ limiting values of $\mu$ can be found by just solving for this in isolation. The relevant scalings there are  
%
%
\beq
v_1      = \tv_{10}(\xi)+\ldots, \qquad V_2   = \R^{-1/3}\tV_{20}(\xi) +\ldots, \qquad  \hmu  = \R^{-2/3}\hat{\hat{\mu}}+\ldots
\eeq
giving the coupled critical layer equations 
\begin{align}
(i U'_c \xi -D^2_\xi) D^2_\xi \tv_{10}               \, & = \, D_\xi^2 \tV_{20},          \label{2D_S1}\\
(-i U'_c \xi D_\xi^2-2iU'_c D_\xi -D_\xi^4) \tV_{20} \, & = \, \hat{\hat{\mu}} D_\xi^2 \tv_{10}  \label{2D_S2}
\end{align}
(in this paper, $\hat{\mu}$ and possibly $\hat{\hat{\mu}}$, are used to represent intermediately scaled $\mu$: $\bar{\mu}$ is always the final $O(1)$ quantity  to be computed) to be solved with vanishing asymptotic ($|\xi| \rightarrow \infty$) boundary conditions. These are already stripped of $\alpha$ dependence but, given the localisation to the critical layer, can also have the shear scaled out as follows
\beq
\tV_{20}= (U'_c)^{2/3}\bar{V}_{20}, \quad \& \quad \hat{\hat{\mu}} = (U'_c)^{4/3} \bar{\mu}
\label{2D_rescaling}
\eeq
and $X=(U'_c)^{1/3} \xi$ (as before see under (\ref{consistency})). Then (\ref{2D_S1}) and (\ref{2D_S2}) become
\begin{align}
(i X -D^2_X) D^2_X \tv_{10}               \, & = \, D_X^2 \bar{V}_{20},          \label{rescaled_2D_S1}\\
(-i X D_X^2-2i D_X -D_X^4) \bar{V}_{20} \, & = \, \bar{\mu} D_X^2 \tv_{10}      \label{rescaled_2D_S2}
\end{align}
(where $D_X:=d/dX$) so 
\beq
\mu \,=\, \alpha^2 \hat{\mu} \,\sim \,\alpha^2 \frac{\hat{\hmu}}{\R^{2/3}}\,= \,
\frac{(\alpha U'_c)^{4/3}}{Re^{2/3}} \bar{\mu}  
\qquad {\rm or }\quad 
\sigma \sim \frac{ Re^{1/3}}{\sqrt{ (\alpha U_c')^{2/3}\bar{\mu}} }
\qquad \quad
{\rm as} \quad Re \rightarrow \infty. 
\label{2D_S}
\eeq

\begin{figure}
    \captionsetup{width=1\columnwidth}
    \centering
        \includegraphics[width=0.8\linewidth]{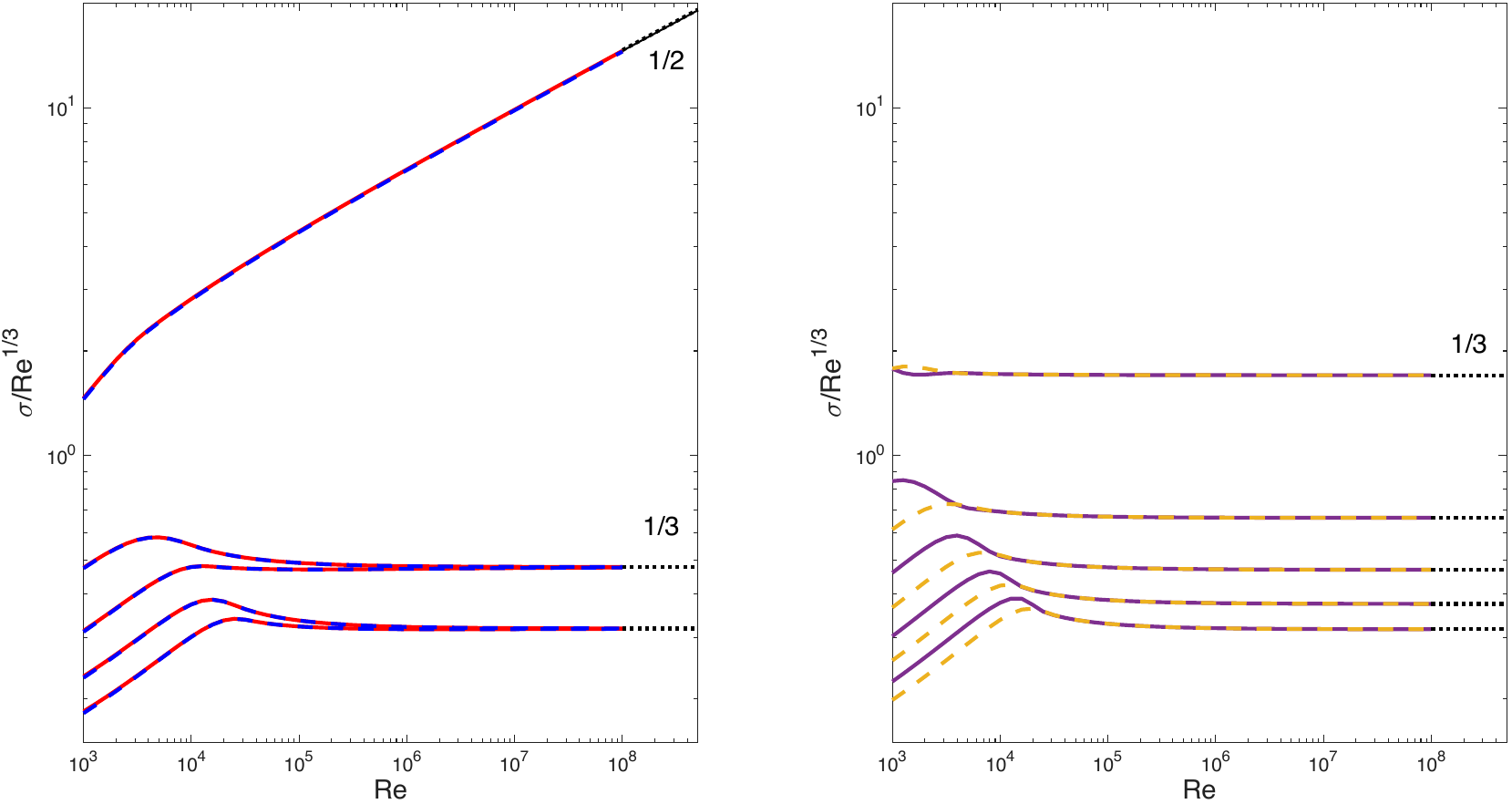}
    \caption{Laminar resolvent. Left: The first 10 singular values (compensated by $Re^{1/3}$) corresponding to velocity modes  verses $Re$  for $\alpha=1.2$, $b=0$ and $\omega=-1.1$. Symmetric solutions are plotted with solid red lines and antisymmetric solutions with dashed blue lines. The fact that they strongly overlap indicates the dominance of the localised critical layer structures in the eigenfunctions. The symmetric and antisymmetric primary modes actually asymptote to different but very similar values indicated by dashed ($0.6789Re^{1/2}$) and solid ($0.6757 Re^{1/2}$) black lines (respectively) from (\ref{2D_P}): see also Table \ref{Table1}. The dotted horizontal black lines indicate the asymptotic predictions from the critical layer problem given in (\ref{2D_S1})-(\ref{2D_S2}) for the first 8 secondary modes. Within each symmetry, pairs of eigenvalues asymptote to the same value, one eigenfunction is localised and converges quickly with increasing $Re$ while the other eigenfunction carries some interior structure and converges more slowly. Right: the first 10 singular values corresponding to vorticity modes compensated by $Re^{1/3}$. Symmetric solutions are plotted with solid purple lines and antisymmetric solutions with dashed mustard lines. Both tend to the same asymptotic limits as both are dominantly critical layer structures. }    
\label{lam_2D_sing}
\end{figure}

Practically, to find $\bar{\mu}$, it is better to split the 4th-order operators in (\ref{rescaled_2D_S1}) and (\ref{rescaled_2D_S2}) into two 2nd order operators by defining $\tPhi_{10}:=D_X^2 \tv_{10}$ and $\bar{\Phi}_{20}:= D_X^2 \bar{V}_{20}$ so that
\begin{align}
(i X -D^2_X) \tPhi_{10}               \, & = \, \bar{\Phi}_{20},          \label{2D_S1a}\\
-i X \bar{\Phi}_{20} -2i D_X \bar{V}_{20} -D_X^2 \bar{\Phi}_{20} \, & = \, \bar{\mu} \tPhi_{10}   \label{2D_S2a}
\end{align}
and imposing $\tv_{10}=\tPhi_{10}=\bar{V}_{20}=\tPhi_{20}=0$ at $|X|= L$, some large number. Mimicking the situation in the full eigenvalue problem, half of the eigenfunctions are fully localised and therefore quickly become independent of $L$ as it is increased, whereas the other half only decay linearly to the imposed boundaries (i.e. the critical layer solution wants to match onto a non-trivial outer solution). However, as $L\rightarrow \infty$, these eigenvalues converge to the corresponding localised value. 
%
%
The existence of the  localised eigenfunctions at least suggests pursuing a Fourier transform of the critical layer equations to look at the problem from a different perspective (localisation allows the domain $[-1,1]$ to be extended to the whole real line to facilitate this). The starting point is to notice that (\ref{rescaled_2D_S2}) can be rewritten as
\begin{align}
D_X^2(-i X-D_X^2) \bar{V}_{20} \, & = \, \bar{\mu}_0 D_X^2 \tv_{10}      \nonumber \\
\Rightarrow \, (-i X-D_X^2) \bar{V}_{20} \, & = \, \qquad\bar{\mu} \tv_{10}    \label{lam_lifted}  
\end{align}
since the outer $D_X^2$ operator can be lifted for localised solutions (integrating equation (\ref{real_turb_eqn1}) with vanishing asymptotic boundary conditions prevents any constant or linear functions being introduced).
Further, we know $\tv_{10}$ is purely real (recall (\ref{real_v1})\,) so defining
\beq
\bar{V}_{2R}\,:=\, \Re(\bar{V}_{20}) \quad \& \quad \bar{V}_{2I} \,:=\, \Im(\bar{V}_{20}),
\eeq
allows  (\ref{lam_lifted}) and the other relevant equation, (\ref{rescaled_2D_S1}) to be split into real and imaginary parts as follows:
\begin{align}
-D_X^4 \tv_{10} & \, =\,  D_X^{2} \bar{V}_{2R}, \label{lam_2D_eqn1}\\
X\,D_X^2 \tv_{10} & \, =\,  D_X^2 \bar{V}_{2I}, \label{lam_2D_eqn2}\\
X \,\bar{V}_{2I}-D_X^{2} \bar{V}_{2R}  & \, = \, \bar{\mu} \tv_{10} ,
\label{lam_2D_eqn3} \\
-X \,\bar{V}_{2R} - D_X^2 \bar{V}_{2I} & \, = \, 0.
\label{lam_2D_eqn4}
\end{align}
Lifting the operator $D_X^2$ again off (\ref{lam_2D_eqn1})  gives
\beq
\bar{V}_{2R} = -D_x^2 \tv_{10}
\eeq
which when substituted into (\ref{lam_2D_eqn2}) merely recovers (\ref{lam_2D_eqn4}). Hence, on eliminating $\bar{V}_{2R}$, the problem can be reduced to just the two equations
\begin{align}
X \, \! D_X^{2} \tv_{10} & \, =\,  D_X^{2} \bar{V}_{2I}, \label{reduced_lam_2D_eqn1}\\
X \, \!\bar{V}_{2I} & \, = \, \left[\,\bar{\mu}-D_X^2\,\right] \tv_{10} 
\label{reduced_lam_2D_eqn2} 
\end{align}
for $\tv_{10}$ and $\bar{V}_{2I}$. Fourier transforming these gives
\begin{align}
i\frac{d \tV_{2I}}{d \k} & = 
[\, \bar{\mu}_0 - \k^2\,] \,\ttv_{10} \nonumber \\
i \frac{d}{d\k}\left[ \,\k^2 \ttv_{10} \,\right]               & = \k^2 \tV_{2I}
\end{align}
where
\beq
\ttv_{10}(\k) := \frac{1}{\sqrt{2 \pi}} \int^\infty_{-\infty}
\, \tv_{10} (y) e^{-i\k y} \, d \k, \qquad \tV_{2I}(\k) := \frac{1}{\sqrt{2 \pi}} \int^\infty_{-\infty}
\, \bar{V}_{2I}(y) e^{-i\k y} \, d \k.
\eeq
Eliminating $\tV_{2I}$ and defining $u(\k):= \k\, \ttv_{10}$ leads to the steady Schr\"{o}dinger-type equation
\beq
\frac{d^2 u}{d \k^2}= \left[\, \V(\k)-\bar{\mu}\,
\right] u
\label{schrod_eqn}
\eeq
where the potential
\beq
\V(\k):= \k^4+\frac{2}{\k^2}
\label{potential}
\eeq
and $\bar{\mu}$ is the `energy' (c.f. $-\tfrac{\hbar^2}{2m} \Psi_{xx}+\V(x) \Psi=E\Psi$\,). 
The potential diverges as $\k \rightarrow 0$ and $\infty$ and so gives a `well' centred on $\k=1$ with a minimum of 3. An attractive interpretation is that  the eigenfunctions are `trapped' in this well with $\bar{\mu} > 3$ the corresponding energy level. A standard WKB approximation
\beq
u(\k) \,\approx\, 
\frac{1}{ \sqrt[4]{ \bar{\mu} -\k^4-\frac{2}{\k^2} }} \sin \biggl[ \int^{\k_+}_{\k_{-}} 
\sqrt{ \bar{\mu} -\k^4-\frac{2}{\k^2}}\,\,d\k \,+\frac{\pi}{4} \biggr]
\eeq
can be attempted at large $\bar{\mu}$ with the corresponding quantization condition
\beq
\int^{\k_+}_{\k_{-}} \sqrt{\bar{\mu}-\k^4-\frac{2}{\k^2}}\,\, d\k\,=\, (n+\half)\pi \qquad n=0,1,2,\ldots.
\label{lam_2D_quant}
\eeq
where $\k^{\pm}$ are the turning points defined by $\V(\k^{\pm})=\bar{\mu}$.
Table \ref{Table2} shows how the WKB quantization condition (\ref{lam_2D_quant}) performs relative to the eigenvalues of the localised eigenfunctions to the critical layer equations (\ref{2D_S1a}) and (\ref{2D_S2a}) and the numerically computed values at finite $Re$. There are two numerical values for each asymptote which corresponds to the finite $Re$ analogue of the localised mode (which converges quickly) and the finite $Re$ analogue of the mode with outer structure (which converges more slowly). The dominance of the localised critical layers for the singular values at least means that the global midplane symmetry of $v_1$ becomes irrelevant as $Re \rightarrow \infty$. As a result, the two converging symmetric secondary modes are also also joined by a corresponding pair of antisymmetric modes meaning each asymptotic prediction is approached by 4 distinct modes. To illustrate this, Figure \ref{lam_2D_sing} shows the 2 primary singular values and the next 8 secondary singular values (4 symmetric and 4 antisymmetric) converging to the asymptotic predictions (two primary asymptotes and just 2 secondary asymptotes) for $\alpha=1.2$ and $\omega=-1.1$ which is outside of the neutral curve for the laminar profile (so there is no linear instability). \\


%
%
\begin{table}
\begin{center}
\begin{tabular}{@{}rrrrrc|ccccc@{}}
\multicolumn{5}{c}{$\mu Re^{2/3}/(\alpha U_c')^{4/3}$}  & 
\hspace{1cm}   &  
\hspace{1cm}   &
$\bar{\mu}$  & 
\hspace{1cm}   &  
$\bar{\mu}$({\footnotesize  WKB})   & \hspace{0.2cm}   \\ 
       &    \hspace{2cm}    &    \hspace{2cm}    & \hspace{2cm} & \hspace{2cm}   & \hspace{1cm}     &&             &&             &  \\  \hline
       &        &        &        &        &  &&             &&             &  \\
  $Re$ & $10^4$ & $10^6$ & $10^9$ &$10^{12}$&&&             &&             &  \\    
       &        &        &        &        &  &&             &&             &  \\
       &  5.315 & 7.029  &  7.108 &  7.108 &  &&  7.108      &&  6.739      &  \\
       &  7.102 & 7.286  &  7.132 &  7.111 &  &&             &&             &  \\
       &11.653  & 15.702 & 16.029 & 16.033 &  && 16.033      &&  15.594     &  \\
       &17.887  & 16.178 & 16.073 & 16.037 &  &&             &&             &  \\
       &26.295  & 25.531 & 26.342 & 26.350 &  && 26.350      &&  25.862     &  \\
       &36.775  & 26.240 & 26.405 & 26.356 &  &&             &&             &  \\
       &49.316  & 36.167 & 37.759 & 37.774 &  && 37.774      &&  37.246     &  \\
       &63.910  & 37.123 & 37.841 & 37.782 &  &&             &&             &  \\ 
       &80.551  & 47.369 & 50.101 & 50.126 &  && 50.127      &&  49.564     &  \\
       &99.235  & 48.587 & 50.203 & 50.137 &  &&             &&             &  \\
       &   &   &  &  &  &&       &&       &  \\ \hline
       &        &        &        &        &  &&             &&             &  \\ 
\end{tabular}
\end{center}
\caption{\label{Table2} The first 10 symmetric secondary velocity modes for the laminar resolvent: A comparison of actual $\mu$ eigenvalues from solving the full equations (\ref{rescaled_eqn1}) and (\ref{rescaled_eqn3}) using $Re=10^4$, $10^6$, $10^9$ and $10^{12}$ for $\alpha=1.2$ and $\omega =-1.1$ with the eigenvalues corresponding to the localised eigenfunctions of the critical layer equations (\ref{2D_S1}) and (\ref{2D_S2}),  and the WKB quantization condition (\ref{lam_2D_quant}). Calculations for $Re=10^4,\, 10^6$ and $10^9$ were done using a standard pseudospectral code with each field represented by the first 2000 even spectral functions. The $Re=10^{12}$ results were obtained using 2 spectral elements connected at the critical layer and using up to 4000 spectral functions in each element.}
\end{table}

%
%

%
%

%
%
\subsubsection{Laminar Streamwise 2D {\rm(}$\beta=0${\rm )}: Secondary Vorticity modes \label{lam_2D_vort}}
%

%
%
\begin{figure}
    \captionsetup{width=\columnwidth}
    \centering
        \includegraphics[width=0.95\linewidth]{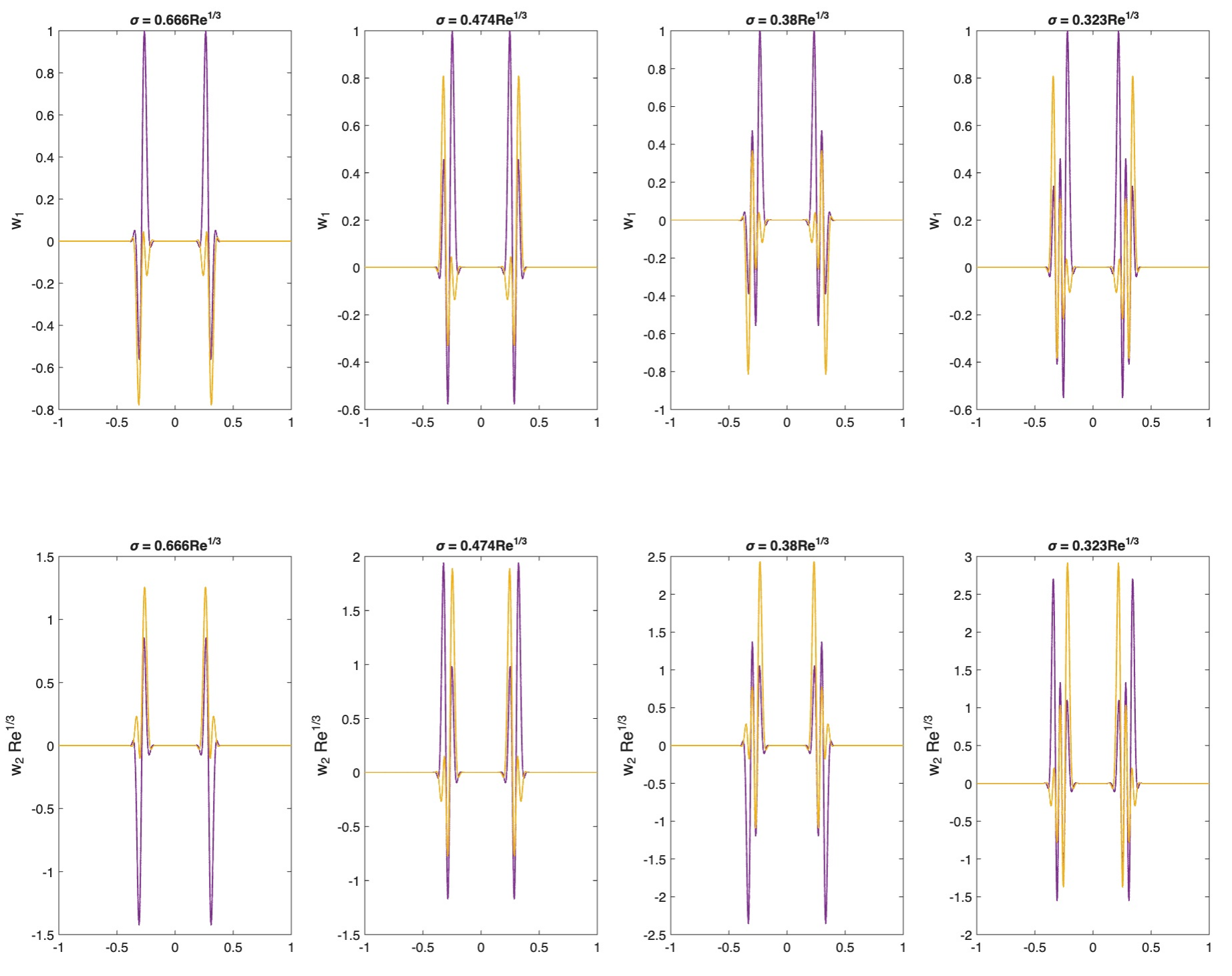}
    \caption{The first four 2D symmetric vorticity states for the laminar resolvent and $\alpha=1.2$, $\omega=-1.1$ and $Re=3 \times 10^5$. Upper row is $w_1=i\eta_1/\alpha$ and lower row the corresponding $w_2=i\Eta_2/\alpha$ scaled by $Re^{1/3}$. These show all the modes are localised. Real/imaginary parts in purple/mustard (modes are normalised so that $\max w_1=1$). Note that $w_1$ is inherently complex unlike $v_1$ for the 2D velocity modes.}
\label{lam_2D_secondary_vort}
\end{figure}

%
%
\begin{table}
\begin{center}
\begin{tabular}{@{}rc|crcrc@{}}
$\mu Re^{2/3}/(\alpha U_c')^{4/3}$  &  
\hspace{1cm}   &  
\hspace{1cm}   &
$\bar{\mu}$  & 
\hspace{1cm}   &  
$\bar{\mu}$({\footnotesize  WKB})   & 
\hspace{0.2cm}   \\ 
\hspace{2cm}    &     &        &        &&             &  \\  \hline
                &     &        &        &&             &  \\
0.562          &     &        & 0.562 &&  0.522     &  \\
3.709          &     &        & 3.709 &&  3.628     &  \\
7.372          &     &        & 7.373 &&  7.329     &  \\
11.577         &     &        &11.579 && 11.544     &  \\
16.203         &     &        &16.206 && 16.177     &  \\
21.185         &     &        &21.189 && 21.164     &  \\
26.478         &     &        &26.484 && 26.462     &  \\
32.049         &     &        &32.058 && 32.038     &  \\
37.873         &     &        &37.886 && 37.867     &  \\
43.930         &     &        &43.947 && 43.929     &  \\
               &     &        &        &&           &   \\ \hline
               &     &        &        &&           &   \\ 
\end{tabular}
\end{center}
\caption{\label{Table3}: First 10 vorticity eigenvalues for $\alpha=1.2$ and $\omega=-1.1$: left column from full problem with $Re=10^9$; middle column, eigenvalues from (\ref{vort_schrod_eqn}); Right column WKB approximation using quantization condition (\ref{vort_quant}).}
\end{table}

Having treated the Orr-Sommerfeld equation coupled to its adjoint, we now turn our attention to the Squire equation coupled to its adjoint which determines the vorticity modes.  The vorticity modes have $v_1=v_2=0$ and the eigenvalue problem  is  given by equations (\ref{rescaled_eqn2}) and (\ref{rescaled_eqn4}):
\begin{align}
i (U-c)\eta_1-\frac{1}{\aRe}(D^2-k^2) \eta_1 & \, = \,  \Eta_2, \label{vort_eqn1}\\
-i (U-c)\Eta_2-\frac{1}{\aRe}(D^2-k^2) \Eta_2 &\, = \, \hmu \, \eta_1. \label{vort_eqn2}
\end{align}
Eigenfunctions are all localised about the critical layers - see Figure \ref{lam_2D_secondary_vort}. Hence expanding about the critical layer and using the same type of rescalings as in (\ref{2D_rescaling}) (\,viz. $\tV_{20}= (U'_c)^{2/3}\bar{V}_{20}$ and $\hat{\hat{\mu}} = (U'_c)^{4/3} \bar{\mu}$\,) together with
\beq
\Eta_2 := (U'_c)^{2/3}\R^{-1/3} \bar{\Eta}_2, \quad \hmu := (U'_c)^{4/3}\R^{-2/3}\bar{\mu} \quad \& \quad X:=(U'_c)^{1/3} \R^{1/3} (y-y_c)
\label{vorticity_scalings}
\eeq
leads to 
\begin{align}
(iX-D_X^2)\eta_1 & \, = \,  \bar{\Eta}_2, \label{eta_eqn1}\\
(-iX-D_X^2)\bar{\Eta}_2 &\, = \, \bar{\mu} \, \eta_1 \label{eta_eqn2}
\end{align}
(where $D_x:=d/dX$). 
Again for a localised solution, we can extend $[-1,1]$ to the whole real line and Fourier transform, reducing the problem to a single Schrodinger equation
\beq
\frac{d^2 \tilde{\eta}_1}{d \k^2}= \left[\, \V(\k)-\bar{\mu}\,
\right] \tilde{\eta}_1 \qquad \quad {\rm with} \quad\V(\k):=\k^4+2\k
\label{vort_schrod_eqn}
\eeq
for the Fourier transform of $\eta_1$. The WKB approximation for large $\bar{\mu}$  gives the quantization condition
\beq
\int^{\k_+}_{\k_-} \sqrt{\bar{\mu}-\k^4-2\k} \, \,d\k = (n+\half)\pi 
\qquad n=0,1,2,\ldots.
\label{vort_quant}
\eeq
where the turning points $\k_{\pm}$ are the roots of $\V(\k)=\bar{\mu}$.
Table \ref{Table3} shows a comparison of how this WKB approximation performs relative to the eigenvalues from solving (\ref{vort_schrod_eqn}) and the full eigenvalues from (\ref{rescaled_eqn2}) and (\ref{rescaled_eqn4}) computed at $Re=10^9$: the WKB approximation already gives 3 significant accuracy by the 5th eigenvalue. Most importantly, it demonstrates that $\hmu$ does indeed scale like $\R^{-2/3}$ and so $\sigma$ with $\R^{1/3}$. Figure \ref{lam_2D_sing} (right) shows that the first 10 vorticity singular values (five with $\eta_1$ symmetric in $y$ and five with antisymmetry) quickly asymptote to the $Re\rightarrow \infty$ singular values computed from (\ref{vort_schrod_eqn}) ($\bar{\mu}$ from Table \ref{Table3}).

Before moving on to 3D, it is worth remarking that (\ref{eta_eqn1}) and (\ref{eta_eqn2}) can be combined to a single 4th order equation,
\beq
L^+ L \,\eta_1 \,=\, (X^2 -2iD_X+D_X^4)\eta_1 \,=\, \bar{\mu} \eta_1,  
\eeq
where $L:= iX-D_X^2$. The operator $L^+L$ is clearly self-adjoint so $\bar{\mu}$ is real but the eigenfunction $\eta_1$ needn't be as the operator is clearly complex.  This contrasts with the velocity modes where, due to (\ref{real_v1}), $v_1$ can be taken entirely real.

%
%

\subsection{Laminar 3D \label{lam_3D}}

Now with $\beta \neq 0$ (or $b \neq 0$) the wall-normal velocity and vorticity equations are coupled and must be treated as one composite 12th-order eigenvalue problem.

\subsubsection{Laminar 3D: Primary modes}

\begin{figure}
    \captionsetup{width=\columnwidth}
    \centering
        \includegraphics[width=0.54\linewidth]{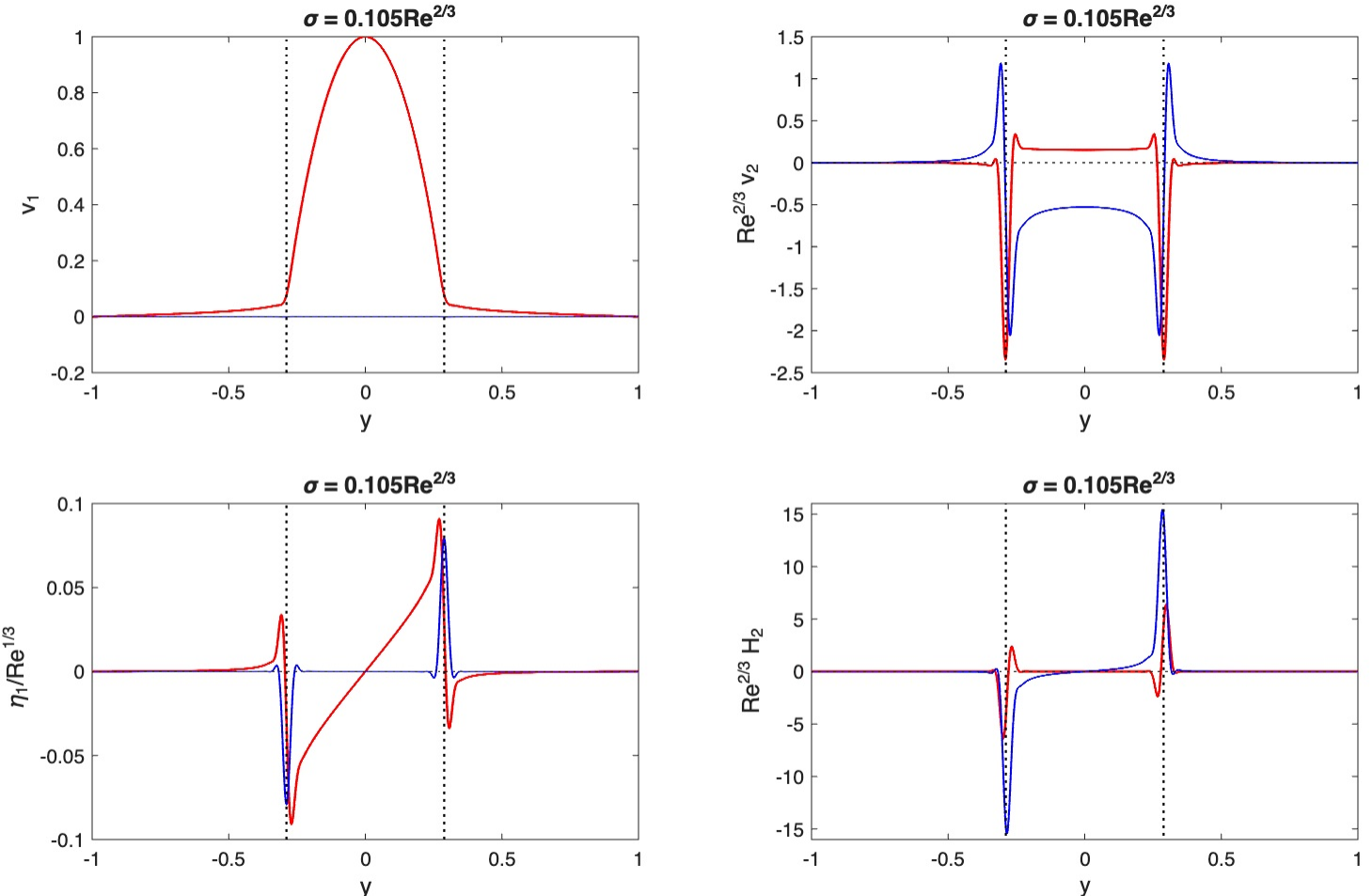}
        \includegraphics[width=0.45\linewidth]{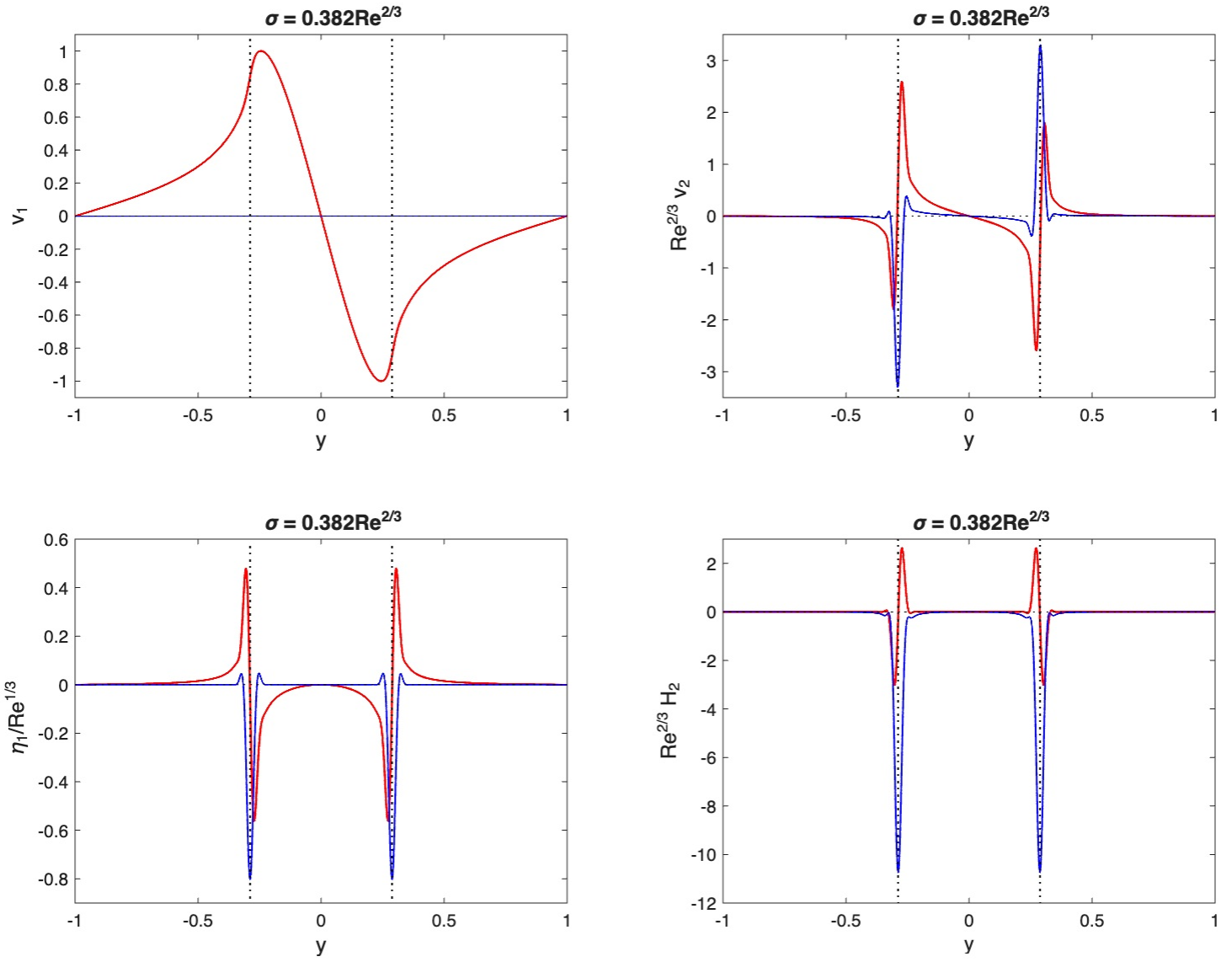}       
    \caption{3D primary velocity states for the laminar resolvent with $\alpha=1.2$, $b=1$, $\omega=-1.1$ and $Re=10^6$ (critical layers at $y=\pm 0.2887$ indicated by vertical dotted lines). The first two columns show the $y$-symmetric $v_1$ primary mode ($\sigma =0.105 Re^{2/3}$) and the third and fourth columns show the$y$-antisymmetric $v_1$ primary mode ($\sigma=0.382Re^{2/3}$). Red thicker/blue thinner lines indicate real/imaginary parts and all modes have been normalised such that $\max |v_1|$  is 1.}    
\label{lam_3D_primary}
\end{figure}

The 3D primary modes look similar to the corresponding 2D states albeit now accompanied by spanwise vorticity fields: see Figure \ref{lam_3D_primary}. 
Here the relevant scalings are
%
%
\begin{align}
v_1  \, = \, \left\{ 
\begin{array}{l}
    v_{10}(y)+\ldots \\
    \\
v_{10}(y_c)+\R^{-1/3}\tv_{11}(\xi) +\ldots \\
\end{array}
\right. 
\qquad
& \eta_1 \, = \, \left\{ 
\begin{array}{lr}
    \hspace*{1.5cm} \eta_{10}(y)+\ldots & \qquad \qquad {\rm outside \: c.l.}\\
     \\
\R^{1/3}\teta_{10}(\xi)+\ldots & \qquad  \qquad {\rm inside \: c.l.}\\
\end{array}
\right. \\
& \nonumber \\
V_2  \, = \, \left\{ 
\begin{array}{l}
   \hspace*{2.5cm} \R^{-4/3} V_{20}(y)+\ldots \\
    \\
   \R^{-2/3}\tV_{20}(\xi) +\ldots \\
\end{array}
\right.
\qquad
& \Eta_2 \, = \, \left\{ 
\begin{array}{lr}
    \hspace*{1.5cm} \R^{-4/3}\Eta_{20}(y)+\ldots & \qquad {\rm outside \: c.l.}\\
     \\
    \R^{-2/3}{\tilde \Eta}_{20}(\xi) +\ldots & \qquad {\rm inside \: c.l.}\\
\end{array}
\right.  \\
& \nonumber \\
\hmu & \, = \, \R^{-4/3}\bar{\mu}+\ldots
\end{align}

--------------
%
%

\noindent
The various leading equations are: from (\ref{rescaled_eqn1})
\begin{align}
(D^2-k^2)v_{10} & \, =\, \frac{U''}{U-c} v_{10},  \label{3D_P1}\\
(\, iU'_c \xi -D_\xi^2\, ) D_\xi^2 \tv_{11} & \, = \, D_\xi^2 \tV_{20}+iU''_c \,v_{10}(y_c); \label{3D_P2} 
\end{align}
from (\ref{rescaled_eqn2})
\begin{align}
i(U-c) \eta_{10} & \, =\, -i b U' v_{10},  \label{3D_P3}\\
(\, iU'_c \xi -D_\xi^2\, ) \teta_{10} & \, = \, -i b U'_c v_{10}(y_c); \label{3D_P4} 
\end{align}
from (\ref{rescaled_eqn3}) 
\begin{align}
-i (U-c)(D^2-k^2)V_{20}-2 i U' D V_{20}  +i b U' \Eta_{20} & \, = \, \bar{\mu} (D^2-k^2) v_{10}, \label{3D_P5}\\
(\, D^4_{\xi}   +iU'_c \xi D_{\xi}^2 +2 i U'_c D_{\xi} \,)\tV_{20}  =
\, D_\xi^2(D_\xi^2+iU'_c \xi)\tV_{20} &\,= \, 0; \label{3D_P6}
\end{align}
and finally from (\ref{rescaled_eqn4}) 
\begin{align}
i(U-c) \Eta_{20} & \, =\, \bar{\mu} \eta_{10},  \label{3D_P7}\\
(\,-iU'_c \xi -D_\xi^2\, ) {\tilde \Eta}_{20} & \, = \, \bar{\mu} \teta_{10}. \label{3D_P8} 
\end{align}
The key equations are (\ref{3D_P1})-(\ref{3D_P3}) and (\ref{3D_P6}) which mirrors the $2D$ primary mode situation albeit with the extra equation (\ref{3D_P4}) for ${\tilde \eta}_{10}$. The solution for $\tV_{20}$ from (\ref{3D_P6}) is again (\ref{V_20}) and similarly that for (\ref{3D_P4})
\beq
\teta_{10} = -i b (U'_c)^{1/3}v_{10}(y_c)
\int^\infty_0 
\exp[\,-i(U'_c)^{1/3} \xi t -\frac{t^3}{3}\,] dt.
\label{eta_10}
\eeq
Then, as before, we use (\ref{innerproduct_ratio})
\begin{align}
\mu:=\alpha^2 \hmu \, & = \, 
\biggl\| 
\left[ \begin{array}{c}
v_2 \\
\eta_2
\end{array}
\right]
\biggr\|_E^2 
\Biggl/
\biggl\| 
\left[ \begin{array}{c}
v_1 \\
\eta_1
\end{array}
\right]
\biggr\|_E^2 
\,=\,
\alpha^2 \biggl\| 
\left[ \begin{array}{c}
V_2 \\
\Eta_2
\end{array}
\right]
\biggr\|_E^2 
\Biggl/
\biggl\| 
\left[ \begin{array}{c}
v_1 \\
\eta_1
\end{array}
\right]
\biggr\|_E^2 \Biggr.
\nonumber \\
& \sim \,
\frac{\alpha^2}{\R^{4/3}} \int^\infty_{-\infty} | D_{\xi} \tV_{20} |^2 d\xi 
\Biggl/
\int^\infty_{-\infty} | \teta_{10} |^2 d\xi,  \nonumber \\
& \sim \,
\left( \frac{3}{2} \right)^{2/3}
\frac{1}{\Gamma(1/3)}
\frac{\alpha^4}{\beta^2} 
\frac{|C|^2}{|U'_c|^{4/3} v_{10}(y_c)^2} 
\R^{-4/3}
\label{3D_P}
\end{align}
so  $\sigma=1/\sqrt{\mu} \sim \R^{2/3}$.
The extra factor of $\R^{-1/3}$ for $\mu$ (or $\R^{1/6}$ for $\sigma$) compared to the 2D result comes from the dominating contribution of ${\tilde \eta}_{10}$ in the norm of the response mode $(v_1,\eta_1)$. It is also worth remarking that the amplitude of ${\tilde \eta}_{10}$ has a factor of $\beta v_{10}(y_c)/\alpha$ so as $\beta$ increases from zero, the scaling of $\mu$ will smoothly transition from looking like $\R^{-1}$ to $\R^{-4/3}$ when $\R$ is large enough to satisfy $\R^{-1/3} \ll b^2 y^2_{10}(y_c)$ (ignoring a few $O(1)$ factors like the ratio of $v_{10}$ and $\teta_{10}$ norms). Figure \ref{lam_3D_scaling} shows this nicely. For the symmetric mode shown, $v_{10}(y_c)/\max_y |v_{10}|=0.0055$ is numerically quite small and the primary singular value scales with the 2D result of $R^{1/2}$ for $Re \approx 10^4$ but beyond $10^{11}$ this changes to the predicted 3D scaling of $R^{2/3}$. In contrast, the antisymmetric mode has $v_{10}(y_c)/\max_y |v_{10}|\approx 0.85$ and the corresponding primary singular value scales like $\R^{2/3}$ already by $\R=10^4$.

In terms of the scaling on $U'_c$, $C$ implicitly depends on it via $v_{10}(y_c)$ and the derivative jump at $y_c$. Also there is explicit dependence on $v_{10}(y_c)$ so the primary modes sample the base shear globally.

\subsubsection{Laminar 3D: Secondary modes}

As in the 2D case, critical layer structure become important for the  the secondary modes.
Figure \ref{lam_3D_secondary}  shows this with some  of the $v_1$-eigenfunctions having minimal flow between the two critical layers and the others having internal structure outside the critical layer. We focus on the critical layer structure which can be expected to determine the singular values as $Re \rightarrow \infty$ given what was found in the streamwise 2D case. The relevant scalings inside the critical layers are  
%
%
\beq
v_1      = \tv_{10}(\xi)+\ldots, 
\quad 
\eta_1   = \R^{1/3} \teta_{10}+ \ldots,
\qquad 
V_2   = \R^{-1/3}\tV_{20}(\xi) +\ldots, 
\quad
\Eta_2 = \tEta_{20}+\ldots,
\qquad  
\hmu  = \R^{-2/3}\hat{\hmu}+\ldots
\eeq
and it is sufficient to just solve the coupled critical layer equations 
\begin{align}
( i U'_c \xi -D_\xi^2) D^2_\xi \tv_{10}               \, & = \, D_\xi^2 \tV_{20},                              \label{3D_S1}\\
( i U'_c \xi -D_\xi^2)\teta_{10}+i b \, U'_c \tv_{10} \, & = \, \tEta_{20},                             \label{3D_S2}\\
(-i U'_c \xi D_\xi^2-2iU'_c D_\xi -D_\xi^4) \tV_{20} +i b\, U'_c \tEta_{20} \, & = \, \hat{\hmu} \,D_\xi^2 \tv_{10},   \label{3D_S3}\\
(-i U'_c \xi -D_\xi^2) \tEta_{20} \, & = \, \hat{\hmu} \, \teta_{10}.   \label{3D_S4}
\end{align}
In contrast with the 2D situation, the appropriate asymptotic boundary conditions for $\tv_{10}$ appear to  be now only vanishing {\em gradient} conditions as $|\xi| \rightarrow \infty$ presumably to allow the critical layer solution to asymptote to a non-trivial outer solution. However this outer solution is unimportant for the computation of $\hat{\hmu}$. All the other fields can be taken as vanishing asymptotically. 

%
%
\begin{figure}
    \captionsetup{width=1\columnwidth}
    \centering
        \includegraphics[width=0.75\linewidth]{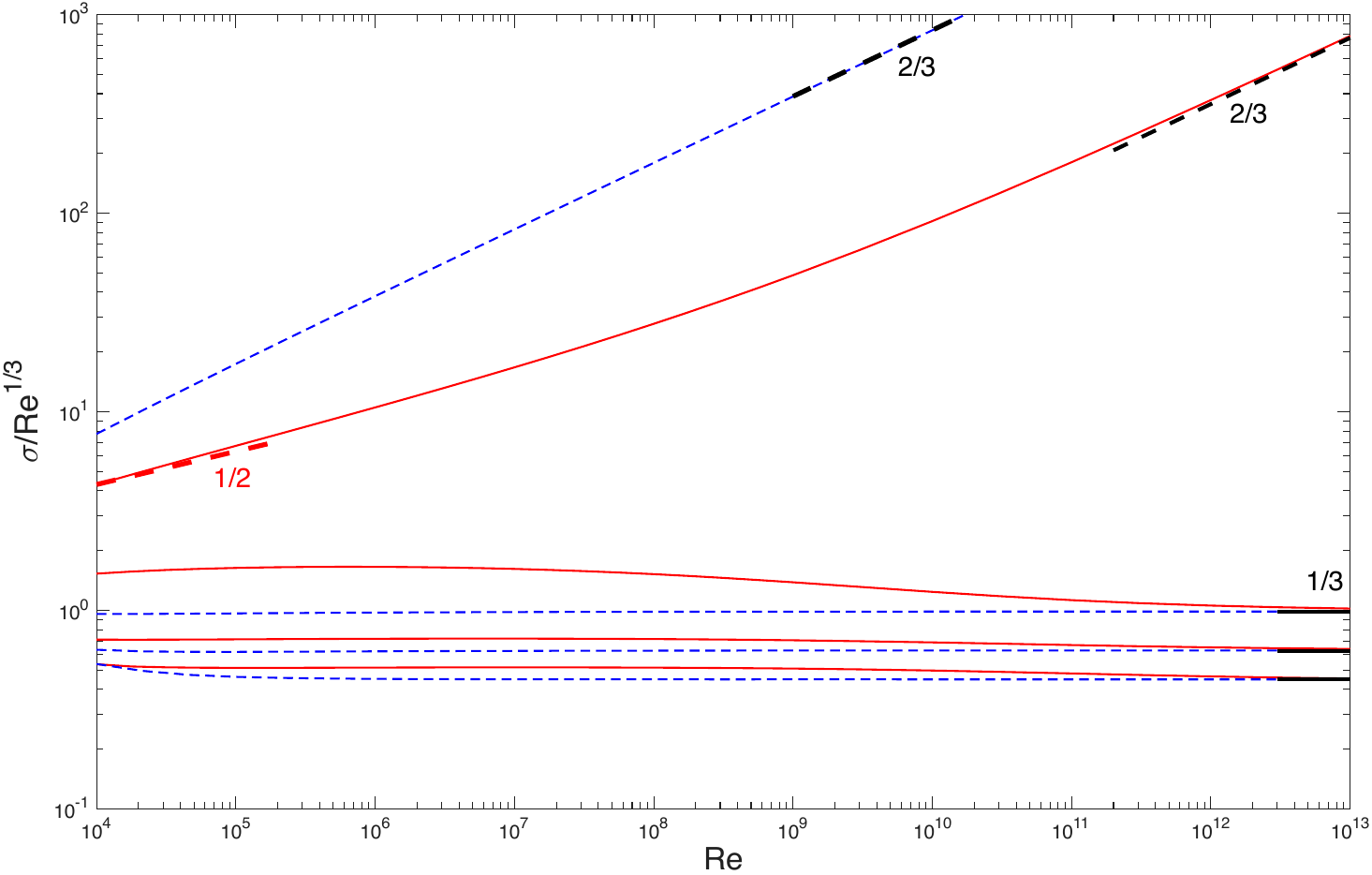}
    \caption{The first 8 singular values for the laminar resolvent compensated by $Re^{1/3}$ verses $Re$  for $\alpha=1.2$, $b=1$ and $\omega=-1.1$. Symmetric solutions are plotted with solid red lines and antisymmetric solutions with dashed blue lines. The scalings indicated on the plot represent scaling of $\sigma$ {\em not} of $\sigma/Re^{1/3}$ for clarity. The dashed black lines  indicate the asymptotic predictions from (\ref{3D_P}) and the critical layer problem given in (\ref{rescaled_3D_S1})-(\ref{rescaled_3D_S4}).}    
\label{lam_3D_scaling}
\end{figure}

%
%
\begin{figure}
    \captionsetup{width=\columnwidth}
    \centering
        \includegraphics[width=0.47\linewidth]{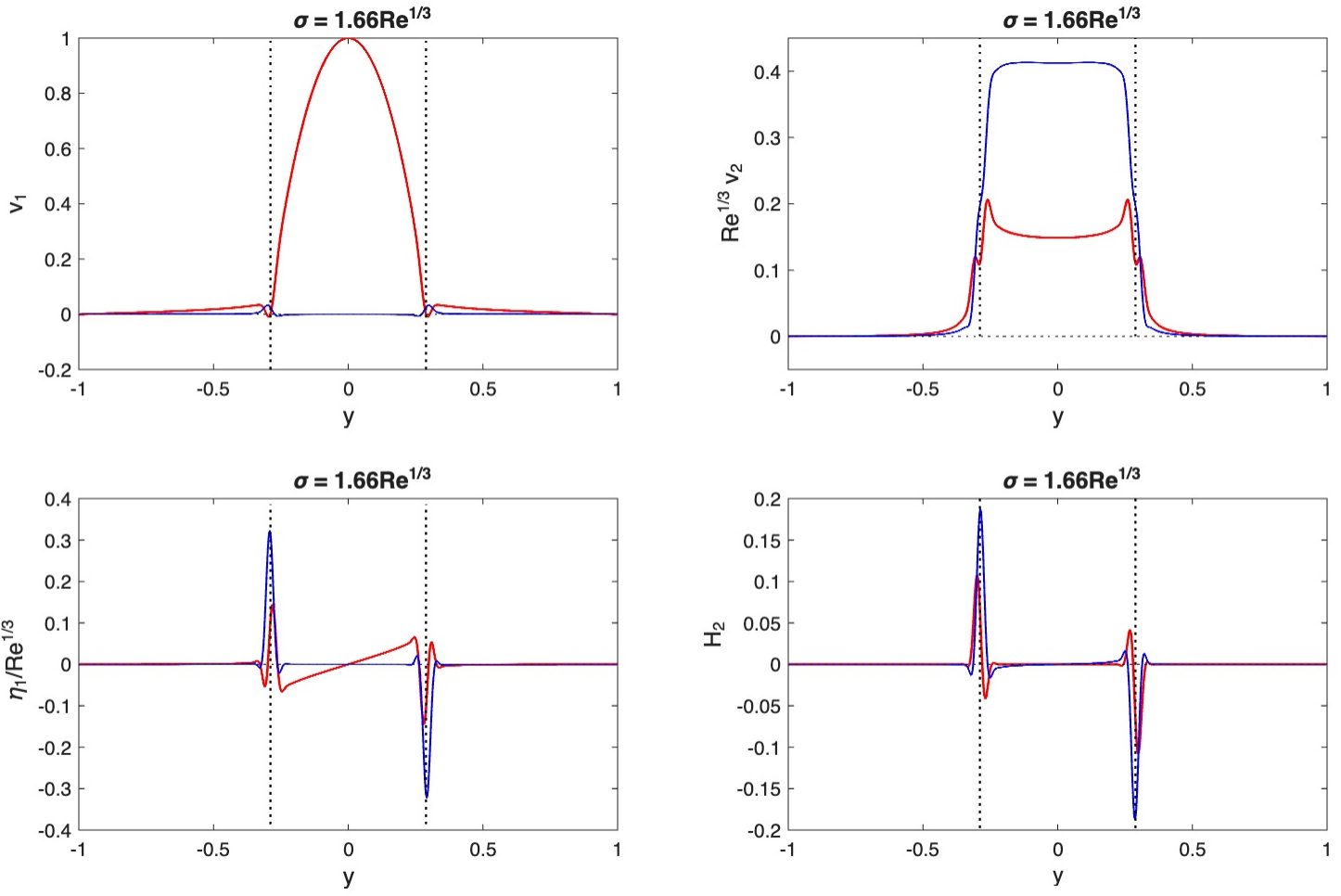}
        \includegraphics[width=0.48\linewidth]{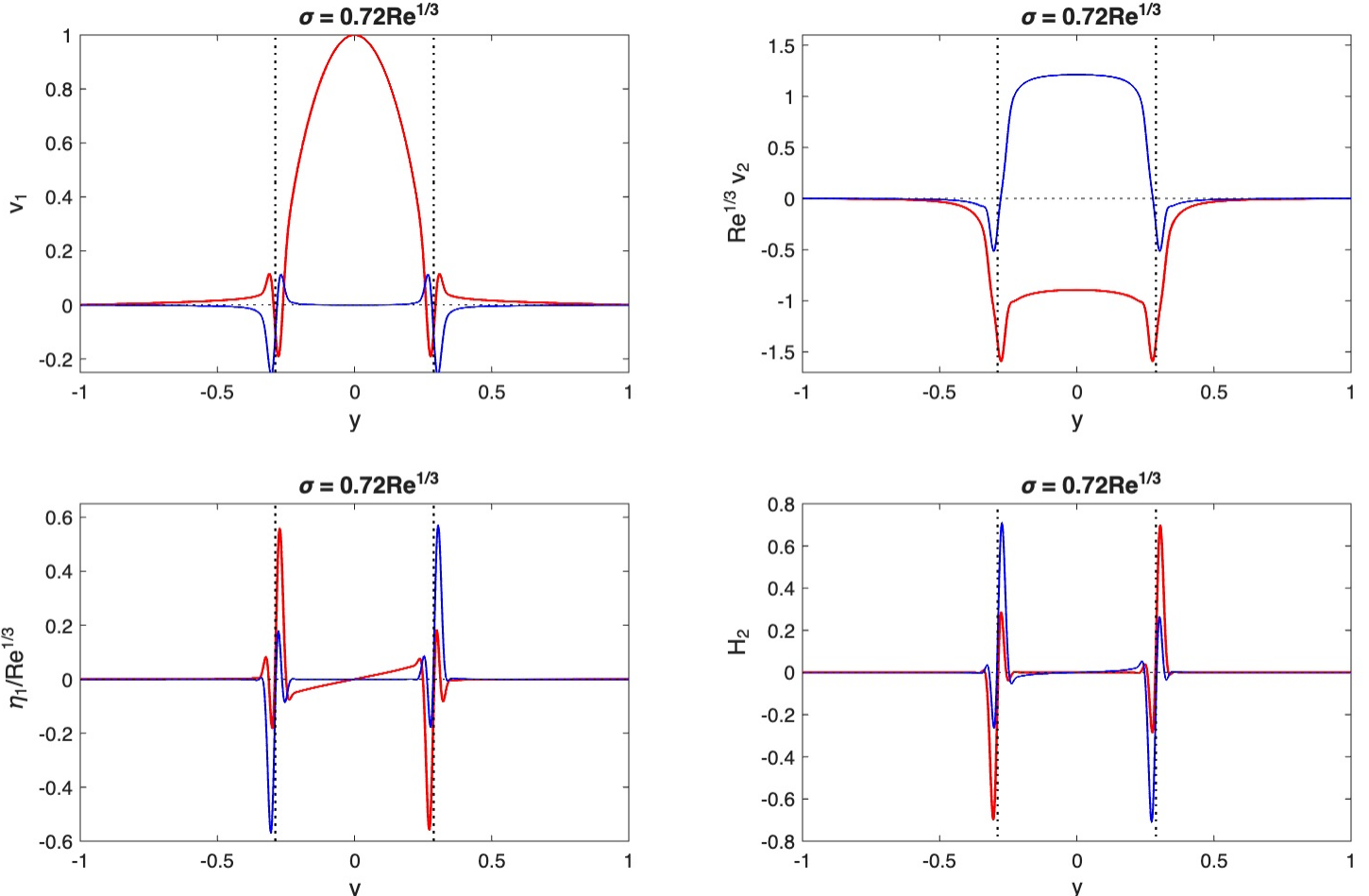}\\
        \includegraphics[width=0.48\linewidth]{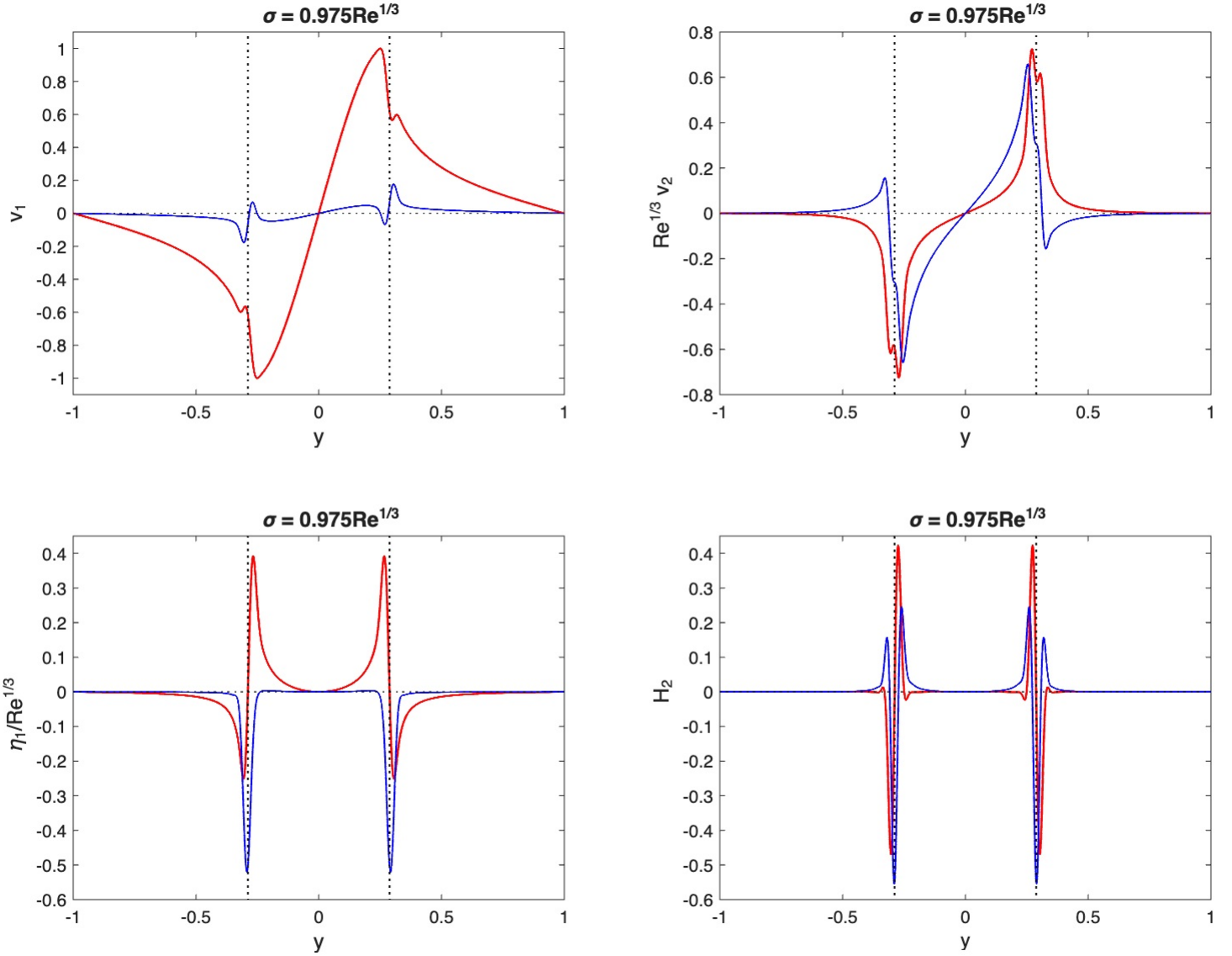}
        \includegraphics[width=0.48\linewidth]{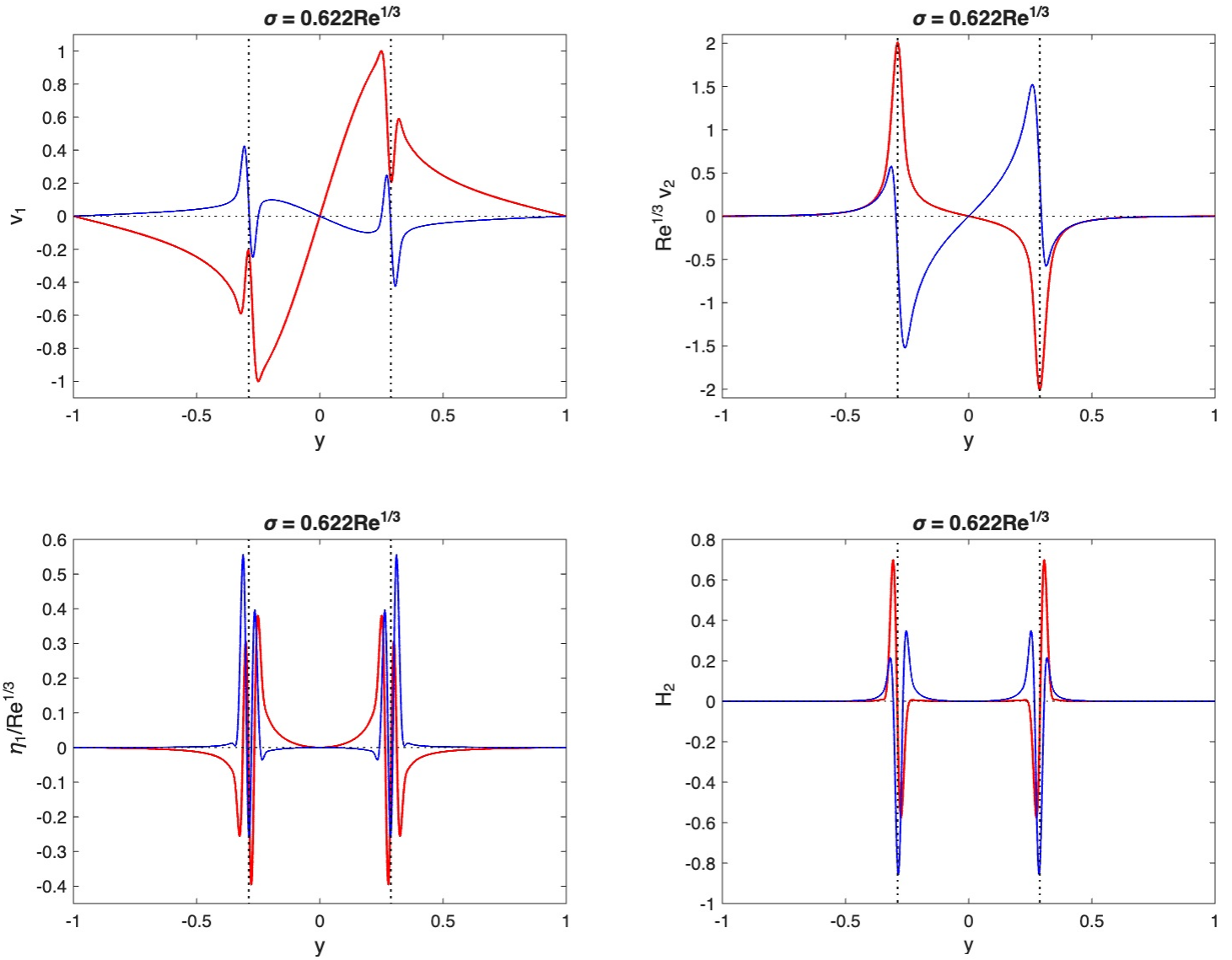}      
    \caption{For the laminar resolvent, the first two 3D secondary $y$-symmetric $v_1$ modes (top two rows: $\sigma=1.66Re^{1/3}$ and $0.72Re^{1/3}$) and $y$-antisymmetric $v_1$ modes (bottom two rows: $\sigma=0.975Re^{1/3}$ and $0.622Re^{1/3}$) for $\alpha=1.2$, $b=1$, $\omega=-1.1$ and $Re=10^6$. Red thicker/blue thinner lines indicate real/imaginary parts and all modes have been normalised such that $\max |v_1|$  is 1 ($v_1$ is now generally complex). Notice how the critical layers in $v_1$ gradually complexify as $\sigma$ decreases. }
\label{lam_3D_secondary}
\end{figure}

As before in 2D, given the localisation to the critical layer, the shear can be scaled out of the problem using  (\ref{2D_rescaling}) together with 
\beq
\teta_{10}= (U'_c)^{1/3} \bar{\eta},
\quad \& \quad 
\tEta_{20} = U'_c \,\bar{\Eta}_{20}
\label{3D_rescaling}
\eeq
Then (\ref{3D_S1}) - (\ref{3D_S4}) become
\begin{align}
(i X -D^2_X) D^2_X \tv_{10}               \, & = \, D_X^2 \bar{V}_{20},           \label{rescaled_3D_S1}\\
(i X -D^2_X) \bar{\eta}_{10} + i b \,\tv_{10} \, & = \, \bar{\Eta}_{20},  \label{rescaled_3D_S2}\\
(-i X D_X^2-2i D_X -D_X^4) \bar{V}_{20} +i b \, \bar{\Eta}_{20}\, & = \, \bar{\mu}_0 \,D_X^2 \tv_{10},      \label{rescaled_3D_S3}\\
(-i X-D^2_X) \bar{\Eta}_{20} \, & = \, \bar{\mu}_0 \, \bar{\eta}_{10} \label{rescaled_3D_S4}
\end{align}
so (again)
\beq
\mu \,=\, \alpha^2 \hat{\mu} \,\sim \,\alpha^2 \frac{\hat{\hmu}}{\R^{2/3}}\,= \,
\left[ \alpha U'_c \right]^{4/3} \frac{ \bar{\mu} }{Re^{2/3}} 
\qquad {\rm or }\quad 
\sigma \sim \left[ \frac{U'_c}{\alpha} \right]^{2/3} \frac{ Re^{1/3}}{\sqrt{\bar{\mu}} }
\qquad \quad
{\rm as} \quad Re \rightarrow \infty. 
\label{3D_S}
\eeq

The fields associated with the first two symmetric and antisymmetric modes are shown in Figure \ref{lam_3D_secondary}. These plots shown that the critical layer gradually complexifies as the index of the mode increases ($\sigma$ decreases). This suggests that the lower modes should require a larger $Re$ to approach the predicted asymptote compared to the  higher secondary modes which is borne out in Figure \ref{lam_3D_scaling}. Here, in particular, the first symmetric secondary mode, which looks to have a particularly weak critical layer structure, needs $Re \approx 10^{13}$ to approach its predicted asymptote even though the scaling of $Re^{1/3}$ is recognisable from $Re \gtrsim 10^5$. The fact that the asymptote is attained does, of course, confirm that the amplitude of the critical layer adjustment is $O(1)$ and not some decaying power of $Re$. With this, the effect of the critical layer has to eventually win over the bulk contribution due to the enhanced $O(Re^{1/3})$ gradients there.

\subsection{Interim Summary \label{interim_summary}}

 Table \ref{lam_summary} summarises the various singular value scalings derived for the resolvent operator based on the laminar profile in channel flow. In particular
\begin{itemize}
\item {\em Existence}. There are only dominant (primary) singular values for non-zero streamwise wavenumbers when critical layers exist in the flow domain. There is no primary-secondary value distinction for zero streamwise wavenumbers.
\item {\em Numeracy}. For non-zero streamwise wavenumber, there is one primary mode per critical layer so 2 here for channel flow. This manifests here as one mode with wall-normal velocity symmetric about the midplane and a corresponding antisymmetric mode. 
\item {\em Spectral gap}. For zero spanwise wavenumber, the primary singular values are $O(Re^{1/6})$ larger than the secondary singular values, whereas in the full 3D situation this gap becomes $O(Re^{1/3})$.
\end{itemize}
The primary modes are distinquished by only having a weak critical layer adjustment to a leading order outer inviscid solution whereas the critical layers are the leading order structures in the secondary modes. 

%
\begin{table}
\begin{center}
\begin{tabular}{@{}lcrcrcc@{}}
                        & &                    & &                          & &      \\ \hline
                        & &                    & &                          & &      \\       
 &\hspace*{2cm}& Primary &\hspace*{0.5cm}& Secondary  & \hspace*{2cm}     &     Reference (eqn.\#)    \\
                       & &                    & &                          & &                       \\  \hline
                       & &                    & &                          & &      \\                     
1D ($\alpha=\beta=0$)  & &  $O(1)$            & &         $O(1)$           & &  (\ref{1D_sigma})     \\
2D ($\alpha=0$)        & &  $O(1)$            & &         $O(1)$           & &  (\ref{2D_beta_eqn})  \\
2D ($\beta=0$)         & &  $O(Re^{1/2})$     & &      $O(Re^{1/3})$       & &  (\ref{2D_P}), (\ref{2D_S}) \& (\ref{vorticity_scalings})    \\ 
3D                     & &  $O(Re^{2/3})$     & &      $O(Re^{1/3})$       & &  (\ref{3D_P}) \& (\ref{3D_S}) \\                                          
                        & &                    & &                          & &      \\ \hline
\end{tabular}
\end{center}
\caption{\label{lam_summary} Results summary for singular values in the laminar case. }
\end{table}

%
%
%
%

\section{Turbulent Mean \label{turb_mean}}

We now consider the resolvent operator based on the turbulent mean profile in channel flow. The equations need to be re-non-dimensionalised by the friction velocity $u_\tau:=\sqrt{\tau_w/\rho}$ ($\tau_w$ is the wall stress and $\rho$ the density) instead of an outer velocity scale $U_m$ and the viscous lengthscale $\nu/u_\tau$ instead of $h$, to put them in wall or viscous units. Representing quantities so non-dimensionalised with a  superscript $+$ as is conventional, the linearized Navier-Stokes equations (\ref{NS}) \& (\ref{incompress}) become
\begin{align}
\left( \frac{\partial}{\partial t^+} +\Up \frac{\partial}{\partial x^+} \right) \bhu^+ 
+ \tilde{v}^+ \frac{d\Up}{dy^+} \bhx &+\bnab^+ {\tilde p}^+ -\Delta^+ \bhu^+ = \bhf^+, \label{NS_Re_tau}\\
\nabla^+ \cdot \bhu^+ & = 0.  \label{incompress_Re_tau}
\end{align}
Here  $(x^+,y^+,z^+)=(x,y+1,z)Re_\tau$ where
\beq
Re_\tau:= \frac{h u_\tau}{\nu}
\eeq
is the friction Reynolds number and $(x,y,z)$ are already in units of $h$ from \S\ref{Formulation}. With this, the lower wall at $y=-1$ becomes $y^+=0$ and the upper wall is $y^+=2Re_\tau$: i.e. $Re_\tau$ is apparently relegated from the equations to the geometry of the problem. However, $Re_\tau$ does remain in the equations through the turbulent mean, $U^+=U^+(y, Re_\tau)$: in particular at the midplane ($y^+=Re_\tau$)  $U^+ \sim 1/\kappa \ln Re_\tau$ as $Re_\tau \rightarrow \infty$. To capture this, we use the semi-empirical  turbulent velocity model \citep{Malkus56, Cess58, Reynolds67} as used in \cite{Moarref13} 
\begin{align}
\Up(y^+)   & = Re_\tau \int^{y^+/Re_\tau-1}_{-1} \frac{-\xi}{1+\nu_T(\xi)}\, d\xi \nonumber\\
{\rm with} \quad \nu_T(y) & =\frac{1}{2} \biggl\{  
1+\frac{\kappa^2 Re_\tau^2}{9}(1-y^2)^2(1+2y^2)^2 \left(1-e^{(|y|-1) Re_\tau/A} \right)^2 \biggr\}^{1/2} -\frac{1}{2}
\end{align}
with  $\kappa= 0.426$ and $A=25.4$ (as in \cite{Moarref13}). 
The singular values, $\sigma^+$, corresponding to the operator in (\ref{NS_Re_tau}) are non-dimensionalised by $\nu/u_\tau^2$  and so $\sigma^+=(Re_\tau^2/Re)\, \sigma$ as defined in (\ref{sing_value}) and non-dimensionalised by $h/U_m$.

The viscous-unit-equivalent of the equation set  (\ref{eqn1})-(\ref{eqn4}) is
%
%
%
\begin{align}
i \alpha^+ (U^+-c^+)(D^{+2}-k^{+2}) v_1^+-i \alpha \ddot{U}^{+} v_1^+-(D^{+2}-k^{+2})^2 v_1^+ & \, =\,  (D^{+2}-k^{+2}) \frac{v_2^+}{Re_\tau}, \label{turb_eqn1}\\
i \alpha^+ (U^+-c^+)\eta^+_1-(D^{+2}-k^{+2}) \eta^+_1 + i \beta^{+} \dot{U}^{+} v^+_1 & \, = \,  \frac{\eta^+_2}{Re_\tau}, \label{turb_eqn2}\\
& \nonumber  \\
-i \alpha^{+} ( U^{+}-c^+ )( D^{+2}-k^{+2} )\frac{v_2^{+}}{Re_\tau} 
-2 i \alpha^{+} \dot{U}^{+} D^{+} \frac{v_2^{+}}{Re_\tau} 
-(D^{+2}-k^{+2})^2 \frac{v_2^{+}}{Re_\tau} 
+i \beta^{+} \dot{U}^{+} \frac{\eta_2^+}{Re_\tau} & \, = \, \mu^+ (D^{+2}-k^{+2}) v_1^+, \label{turb_eqn3}\\
-i \alpha^{+} ( U^{+}-c^{+} )\frac{\eta_2^+}{Re_\tau}-(D^{+2}-k^{+2}) \frac{\eta_2^+}{Re_\tau} &\, = \, \mu^+\, \eta_1^+. \label{turb_eqn4}
\end{align}
where 
\begin{align}
(\alpha^+,\beta^+) & :=(\alpha,\beta)/Re_\tau, \quad
D^{+}:= d/dy^{+}=D/Re_\tau, \quad \dot{U}^{+}=D^{+} U^{+}=U^{+}{'}/Re_\tau, \nonumber \\
\ddot{U}^{+} & =D^{+2}U^{+}=U^{+}{''}/Re_\tau^2, \quad k^{+2}:=\alpha^{+2}+\beta^{+2}, \quad \eta^{+}=\bhy \cdot \bnab^+ \times\bu^+=\eta/Re_\tau \nonumber
\end{align}
$c^+$ is the phase speed measured in units of $u_\tau$ and $\mu^+=1/\sigma^{+2}$, the eigenvalue, is in units of $1/$time$^2=u_\tau^4/\nu^2$ so $Re_\tau^4/Re^2 \mu$ where $\mu$ defined in (\ref{defn_mu}) is in  units of $U_m^2/h^2$. Defining the new variables, 
\beq
V^+_2 :=\frac{v_2^+}{Re_\tau}, \quad
\Eta_2 :=\frac{\eta_2^+}{Re_\tau} \quad 
\eeq
re-eliminates $Re_\tau$ explicitly from the equations leaving
\begin{align}
i \alpha^+ (U^+-c^+)(D^{+2}-k^{+2}) v_1^+-i \alpha^+ \ddot{U}^{+} v_1^+-(D^{+2}-k^{+2})^2 v_1^+ & \, =\,  (D^{+2}-k^{+2}) V_2^+, \label{turb1}\\
i \alpha^+ (U^+-c^+)\eta^+_1-(D^{+2}-k^{+2}) \eta^+_1 + i \beta^{+} \dot{U}^{+} v^+_1 & \, = \,  \Eta^+_2, \label{turb2}\\
& \nonumber  \\
-i \alpha^{+} ( U^{+}-c^+ )( D^{+2}-k^{+2} )V_2^{+} -2 i \alpha^{+} \dot{U}^{+} D^{+} V_2^{+} -(D^{+2}-k^{+2})^2 V_2^{+} +i \beta^{+} \dot{U}^{+} \Eta_2^+& \, = \, \mu^+ (D^{+2}-k^{+2}) v_1^+, \label{turb3}\\
-i \alpha^{+} ( U^{+}-c^{+} )\Eta_2^+ 
-(D^{+2}-k^{+2}) \Eta_2^+ &\, = \, \mu^+ \, \eta_1^+. \label{turb4}
\end{align}
Implicitly, we stress $\dot{U}^+$ scales with $\ln Re_\tau$ of course across the log-layer and in the outer region. 
We focus on the situation in the log-layer where $U^+$ rises from $O(1)$ near the wall ($y^+ \lesssim 100$) up to $1/\kappa \ln Re_\tau$. The special case where $\alpha^+=0$ has no critical layers and will be discussed first.

%
%
\section{Turbulent Mean Asymptotics: $\alpha^+=0$ \label{turb_alpha_is_0}}

With $\alpha^+=0$, the equations reduce to 
\begin{align}
-i \omega^+ ( D^{+2}-\beta^{+2}) v_1^+-(D^{+2}-\beta^{+2})^2 v_1^+ & \, =\,  (D^{+2}-\beta^{+2}) V_2^+, \label{turb_2D_Span_1}\\
-i \omega^+ \eta^+_1-(D^{+2}-\beta^{+2}) \eta^+_1 + i \beta^{+} \dot{U}^{+} v^+_1 & \, = \,  \Eta^+_2, \label{turb_2D_Span_2}\\
& \nonumber  \\
i \omega^+( D^{+2}-\beta^{+2} )V_2^{+} -(D^{+2}-\beta^{+2})^2 V_2^{+} +i \beta^{+} \dot{U}^{+} \Eta_2^+& \, = \, \mu^+ (D^{+2}-\beta^{+2}) v_1^+, \label{turb_2D_Span_3}\\
i \omega^+\Eta_2^+ 
-(D^{+2}-\beta^{+2}) \Eta_2^+ &\, = \, \mu^+ \, \eta_1^+. \label{turb_2D_Span_4}
\end{align}
to be solved for $y^+ \in [0, 2Re_\tau]$ or $[0,Re_\tau]$ with appropriate symmetric conditions imposed across the midplane at $y=Re_\tau$. Numerical solutions indicate that the solutions are localised a distance $O(1/\beta^+)$ away from the midplane provided $\beta^+ Re_\tau \gg 1$. Therefore working with $\beta^+$ small enough, the log-layer shear, $\dot{U}^+ \approx  1/\kappa y^+$, can be assumed and then  the equations are independent of $Re_\tau$ and hence asymptotic with limiting value $\mu^+=\mu^+(\omega^+,\beta^+)$, i.e. solving the eigenvalue problem (\ref{turb_2D_Span_1})-(\ref{turb_2D_Span_4}) will give the asymptotic eigenvalues. To go further, we can consider $\beta^+ \rightarrow 0$ with the two interesting scenarios: i) $\omega^+ =0$  and ii) $\omega^+ = O(\beta^{+0}) > 0$. 

%
%
\begin{figure}
    \captionsetup{width=\columnwidth}
    \centering
        \includegraphics[width=0.32\linewidth]{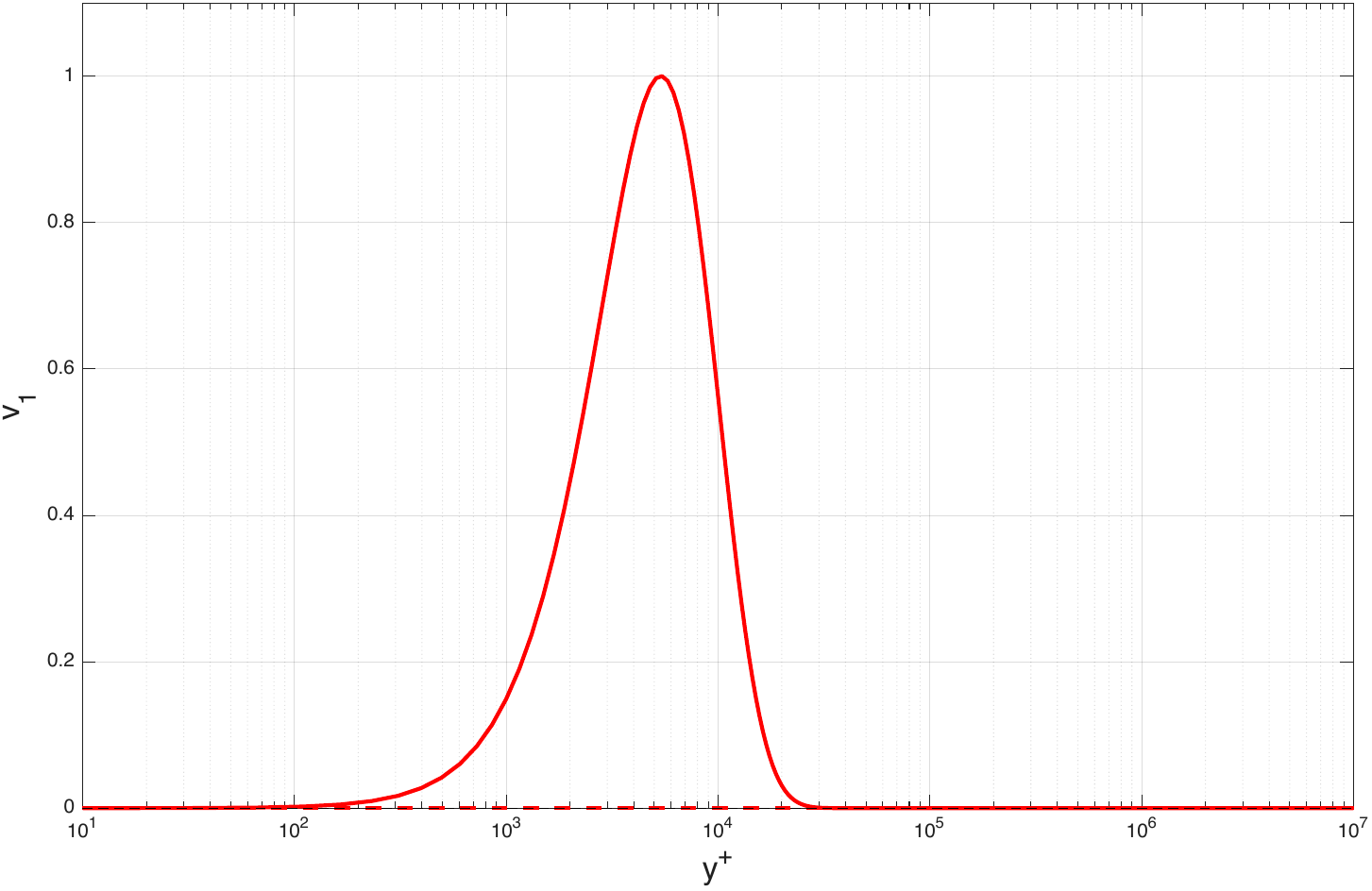}
        \includegraphics[width=0.32\linewidth]{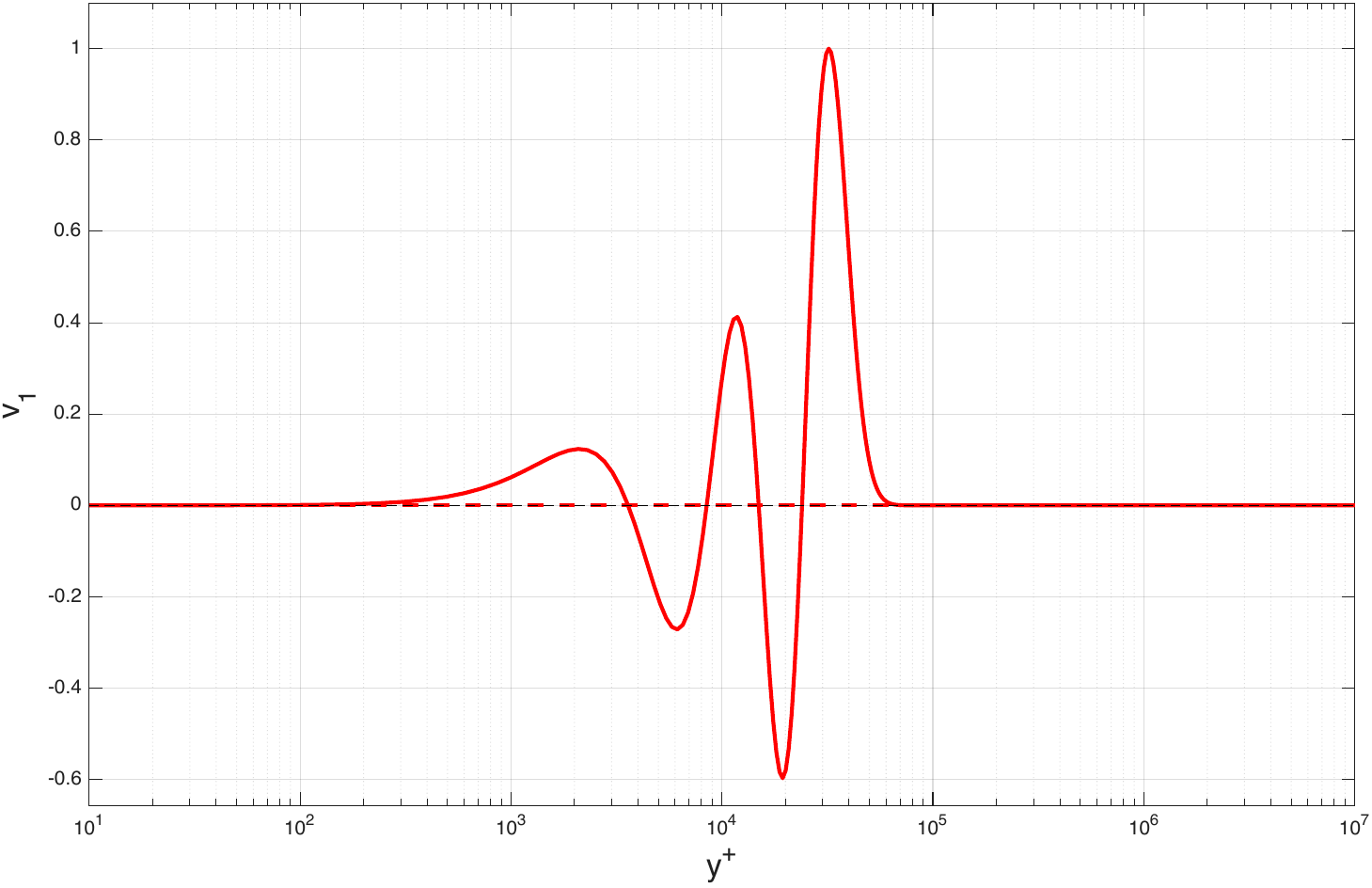}
        \includegraphics[width=0.32\linewidth]{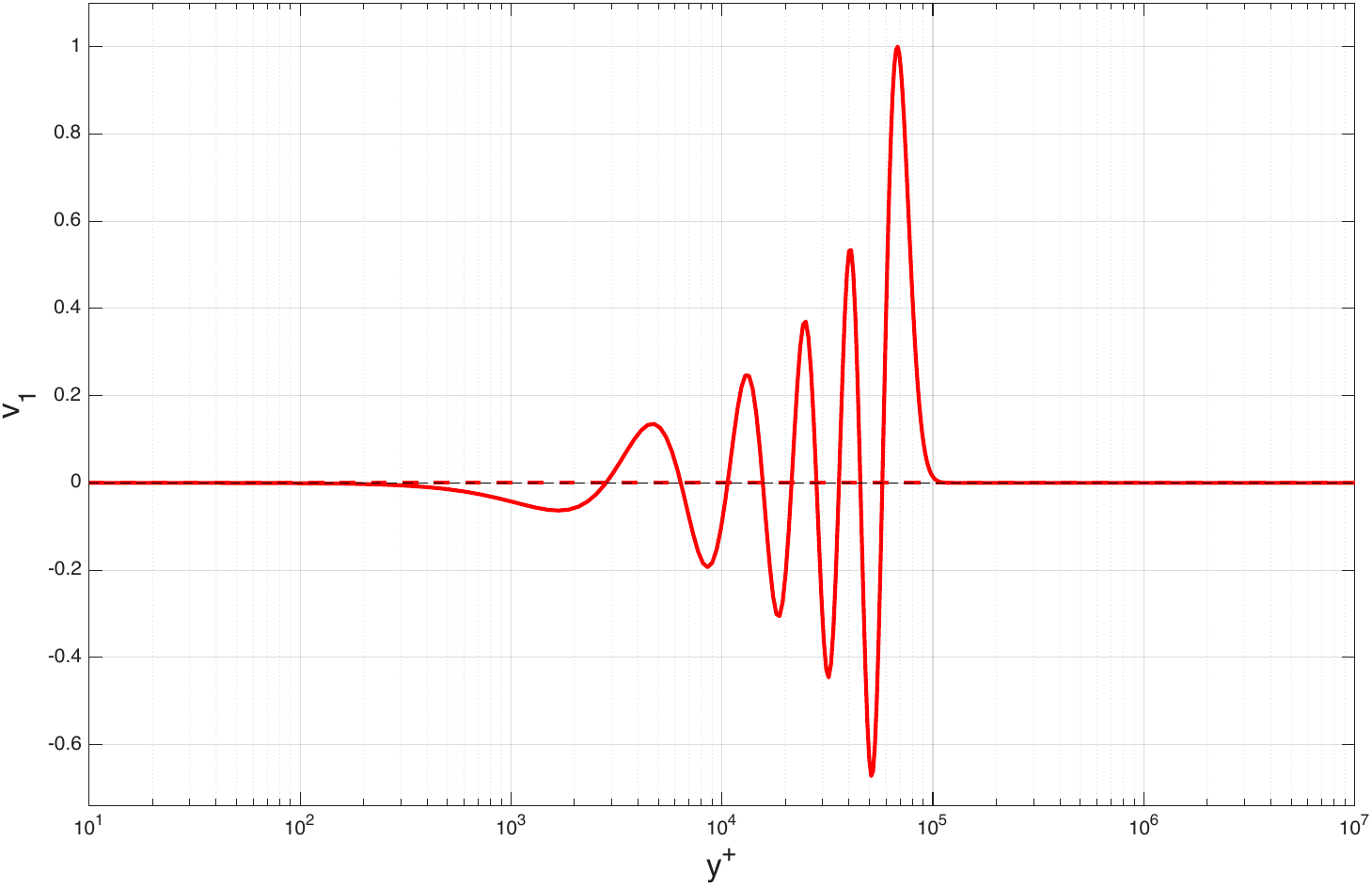}
    \caption{The turbulent mean $\alpha^+=0$ situation with $\omega^+=0$, $\beta^+=2\pi \times 10^{-4}$ and $Re_\tau=10^7$. The first (left), 5th (middle) and 10th (right) $v_1$-mode showing the localisation (real/imag parts are solid/dashed so $v_1$ is entirely real). The leading singular value $\sigma_1=1.997 \times 10^9=0.4953/\beta^{+3}$.}
\label{turb_2D_spanwise}
\end{figure}
%
%

\subsection{Vanishing Frequency, $\omega^+=0$, and $\beta^+ \rightarrow 0$ \label{omega_0}}

Rescaling as follows
\beq
x     \,=\, \beta^+ y, \quad
V_2^+ \,=\,\beta^{+2} \bar{V}^+_2,\quad
H_2^+ \,=\, \beta^{+4} \bar{H}^+_2
\eeq
with $\mu^+ \,=\, \beta^{+6} \bar{\mu}^+$ leads to the leading equations
\begin{align}
-(D_x^2-1)^2 v_1^+                                       \,&=\, (D_x^2-1) \bar{V}_2^+, \\
-(D_x^2-1) \eta_1^+    +\frac{i}{\kappa x} v_1^+         \,&=\,  0, \\
-(D_x^2-1) \bar{V}_2^+ +\frac{i}{\kappa x} \bar{H}_2^+   \,&=\,  0, \\
-(D_x^2-1) \bar{H}_2^+                                   \,&=\,    \bar{\mu}^+ \eta_1^+
\end{align}
to be solved over $x \in [0,\infty)$. Setting $\dot{U}^+=1/(\kappa y^+)$ everywhere in a numerical code treating these equations and looking at $\beta^+\rightarrow 2\pi \times 10^{-4}$ and $Re_\tau \rightarrow 10^7$, the first 3 eigenvalue asymptotes
are $\bar{\mu}^+= 4.077$, $16.38$ and $36.80$ and so the leading singular values are 
%
%
\beq
(\sigma_1,\sigma_2,\sigma_3) = (\,0.495, \,0.247, 0.165\,)\frac{1}{\beta^{+3}} +o \left( \frac{1}{\beta^{+3}} \right)
\label{turb_alpha_0}
\eeq
provided $1/\beta^+ \ll Re_\tau$ which ensures the modes stay localised in the log-layer: see Figure \ref{turb_2D_spanwise} (note as always, a global code will find 2 copies of each singular value given here due to symmetry or antisymmetry about the midplane).

\subsection{Fixed Frequency, $\omega^+ \neq 0$, and $\beta^+ \rightarrow 0$
\label{omega>0}}

In this situation, the velocity and vorticity problems are decoupled to leading order, leading to the two constant-coefficient eigenvalue problems
\begin{align}
(-i \omega^+ -D^{+2})D^{+2} v_1^+ \,&=\, D^{+2} V_2^+,  \label{velocity-1D-1}\\
(\,\,\,\,i \omega^+ -D^{+2})D^{+2} V_2^+ \,&=\, \mu^+ D^{+2} v_1^+  \label{velocity-1D-2}
\end{align}
subject to $v_1^+=D^+ v_1= V_2^+=D^+V_2^+=0$ at $y_c^+=0$ and $y_c^+=\infty$, and
\beq
(D^{+4}+\omega^{+2}-\mu^+)\eta_1^+   \,=\, 0
\label{vorticity-1D}
\eeq
with $\eta_1^+=D^{+2} \eta_1^+=0$ at $y^+=0$ and $y^+=\infty$ ($Re_\tau \gg 1/\beta^+$ so setting $\beta^+ \rightarrow 0$ forces $Re_\tau \rightarrow \infty$). This is a highly degenerate problem with $\mu=\omega^{+2}$ for a continuum of modes. This degeneracy can be broken by reinstating a  finite $Re_\tau$ so that $\mu=\omega^{+2}+O(1/Re_\tau^4)$ but here the presence of $\beta^+$ is more important and instead $\mu^+= \omega^{+2}+O(\beta^+)$ due to the $O(\beta^+)$ coupling between the velocity and vorticity equations. There is no need to delve any further into this as the leading behaviour already indicates that $\sigma \sim 1/\omega^+$ for all singular values.

\subsection{The 1D case of $\alpha^+=\beta^+=0$ \label{turb_1D_section}}

If $\beta^+$ is identically zero, the problem reduces to the same velocity and vorticity problems given in (\ref{1D_1})-(\ref{1D_2}) albeit solved over the  finite domain $y_c^+ \in [0, 2Re_\tau]$ since $Re_\tau$ can remain large but finite. Both problems have the same spectra 
\beq
\mu^+ -\omega^{+2} = \left\{ \begin{array}{rc}
(   \, n   \pi / Re_\tau \,)^4 &  \qquad {\rm odd} \\
(\, [n-\half] \pi / Re_\tau \,)^4 &  \qquad {\rm even} 
\end{array}
\right.
\qquad n=1,2,3,\dots
\label{turb_1D}
\eeq
depending on whether the eigenfunction is symmetric (even) or antisymmetric (odd) about the midplane $y_c^+=Re_\tau$. As in the laminar situation (see \S\ref{1D} noting that $Re$ is replaced by $Re_\tau^2$), the singular values  $\sim O(1/\omega^+)$.

%
%
\section{Turbulent Mean Asymptotics: $\alpha^+ \neq 0$ \label{turb_alpha}}

As soon as $\alpha^+ \neq 0$, critical layers emerge in the singular vectors for $c^+ \in (\,0,U^+(Re_\tau)\,]$. Rather than thinking in terms of  $c^+$, it is more natural to instead work with the location, $y_c^+$ defined by $U^+(y_c^+)=c^+$, of the critical layer and take this such that 
\beq
 100 \, \lesssim \, y_c^+ \,\ll Re_\tau
\label{yc_range} 
\eeq
so it is in the log-layer. 
%
%
A numerical exploration indicates that all response $(v_1^+,\eta_1^+)$ and forcing ($V_2^+,H_2^+)$ modes are  localised around the critical layers. This means a) we can dispense with discussing the symmetry of modes about the midplane as was done in the laminar case and b) we can focus on a given  critical layer at one wall. So, we expand around the critical layer (Approximation 1 or A1 for short), assume $\dot{U}^+=1/\kappa y^+$ (A2),
\beq
U^+-c^+ \approx \dot{U}_c^+ (y^+-y^+_c) \approx \frac{1}{\kappa y_c^+} (y^+-y_c^+)
\eeq
and neglect the $\ddot{U}^+$ term in (\ref{turb1}) (A3). Balancing advection with diffusion gives a lengthscale for $y^+-y_c^+$ of
\beq
\del:= \left(\frac{\kappa y_c^+}{\alpha^+} \right)^{1/3}\,=\,(\alpha^+ \dot{U}_c^+)^{-1/3}\,=\,
\left( 
\frac{\kappa \lam_x^+y_c^+}{2 \pi}
\right)^{1/3}
\label{delta}
\eeq
where
\beq
\lam_x^+ \, := \, \frac{2\pi}{\alpha^+} \quad \& \quad \lam_z^+ \, := \, \frac{2\pi}{\beta^+}.
\eeq
The approximations (A1) \& (A3) \new{(given A2)} require
\beq
\frac{\del}{y_c^+} \, =\,  \left( \frac{\kappa \lam_x^+}{2 \pi y_c^{+2}}\right)^{1/3} \, \ll \, 1 \qquad \Longrightarrow \qquad 
\eps\,:=\,\frac{\lam_x^+}{y_c^{+2}}\, \ll \,\frac{2\pi}{\kappa} 
\eeq
(which is the condition that the response and forcing modes don't `feel' the wall. This is central to what follows as, further to the simplifications afforded by (A1)-(A3), it allows us to search for localised solutions in an artificially-extended unbounded domain. Fortuitously, this condition encompasses most cases of interest. 

Approximation (A2) is currently believed asymptotically  sound for $y_c^+$ in the region defined by (\ref{yc_range}) as $Re_\tau \rightarrow \infty$. This limit is implicitly forced by $\eps \rightarrow 0$ unless $y_c^+$ is keep constant and $\lam_x^+ \rightarrow 0$. Hence this marginal scenario should be discounted, i.e. the asymptotic analysis below is based on $\eps \rightarrow 0$ with it understood that  $y_c^+ \rightarrow \infty$ as well.  In what follows, we also assume (naturally) that  $\lam_x^+/\lam_z^+ =O(\eps^0)$  as $\eps \rightarrow 0$. 

Rescaling lengthscales and fields as follows
\beq
D_x:= \del D^+, \quad x:=(y^+-y_c^+)/\del,
\quad
\bar{V}_2^+:=\del^2 V_2^+,
\quad
\bar{\eta}_1^+ := \del \eta_1^+,
\quad
\bar{H}_2^+:= \del^3 H_2^+,
\quad
\bar{\mu}^+:= \del^4 \mu^+
\label{turb_scalings}
\eeq
converts the equations (\ref{turb1})-(\ref{turb4}) to
\begin{align}
[\,i x -(D_x^2-\gam^2) \,](D_x^2-\gam^2)v_1^+
& \, =\, (D_x^2-\gam^2)\bar{V}_2^+, \label{turb_scaled_1}\\
[\,i x -(D_x^2-\gam^2) \,]\bar{\eta}_1^+ +ib v_1^+ & \,=\, \bar{H}_2^+, \label{turb_scaled_2}\\
(D_x^2-\gam^2)[\,-ix-(D_x^2-\gam^2) \,]\bar{V}_2^+
+i b \bar{H}_2^+ & \, = \, \bar{\mu}^+ (D_x^2-\gam^2) v_1^+, \label{turb_scaled_3}\\
[\,-ix-(D_x^2-\gam^2)\, ] \bar{H}_2^+ & \, =\, \bar{\mu}^+ \bar{\eta}_1^+ \label{turb_scaled_4}
\end{align}
where
\beq
\gam:= \del k^+  \,=\, \left( \frac{\kappa y_c^+ k^{+3}}{\alpha^+} \right)^{1/3} \label{gamma}
\eeq
recall $b:=\beta/\alpha=\beta^+/\alpha^+$ and we have used the fact that
\beq
[-ix(D_x^2-\gam^2)-2iD_x][\ldots] = (D_x^2-\gam^2)(\,-ix [\ldots]\,). 
\eeq
The parameter $\gamma$ is the counterpart to $\eps$ in replacing the two key parameters, $y_c^+$ and $\lam_x^+$, and can any value as opposed to $\eps$ which is assumed small. We now  go straight to the streamwise 2D case.

\subsection{Turbulent Streamwise 2D ($\beta=0$) \label{turb_streamwise2D}}

As before the velocity and cross-stream vorticity equations, respectively (\ref{turb_scaled_1}) \& (\ref{turb_scaled_3})  and (\ref{turb_scaled_2}) \& (\ref{turb_scaled_4}), decouple and the corresponding problems need to be treated separately. We again start with the velocity problem. 

\subsubsection{Turbulent Streamwise 2D Velocity modes \label{turb_streamwise_2D}}

The operator $(D_x^2-\gam^2)$ can be lifted off equation (\ref{turb_scaled_3}) since $\bar{H}_2^+=0$ here  and we are looking for localised solutions to leave just
\beq
[\,-ix-(D_x^2-\gam^2) \,]\bar{V}_2^+ \, = \, \bar{\mu}^+ v_1^+.
\label{lifted}
\eeq
Further, we know $v_1^+$ is purely real (\,see (\ref{real_v1})\,) and $\bar{\eta}_1^+=0$ also. Defining
\beq
\bar{V}_{2R}^+\,:=\, \Re(\bar{V}_2^+) \quad \& \quad \bar{V}_{2I}^+ \,:=\, \Im(\bar{V}_2^+),
\eeq
allows  (\ref{lifted}) and the other relevant equation, (\ref{turb_scaled_1}) to be split into real and imaginary parts as follows:
\begin{align}
-(D_x^2-\gam^2)^2 v_1^+ & \, =\,  (D_x^{2}-\gam^2) \bar{V}_{2R}^{+}, \label{real_turb_eqn1}\\
x\, (D_x^{2}-\gam^2) v_1^+ & \, =\,  (D_x^{2}-\gam^2) \bar{V}_{2I}^+, \label{imag_turb_eqn1}\\
x \,\bar{V}_{2I}^{+} -(D_x^{2}-\gam^2) \bar{V}_{2R}^{+}  & \, = \, \bar{\mu}^+ v_1^+ ,
\label{real_turb_eqn2} \\
-x \,\bar{V}_{2R}^{+} - (D_x^{2}-\gam^2) \bar{V}_{2I}^{+}  & \, = \, 0.
\label{imag_turb_eqn2}
\end{align}
Lifting the operator $(D_x^2-\gam^2)$ again off (\ref{real_turb_eqn1}) (i.e. integrating equation (\ref{real_turb_eqn1}) with vanishing boundary conditions at infinity) gives
\beq
\bar{V}_{2R}^+ = -(D_x^2-\gam^2) v_1^+
\eeq
which when substituted into (\ref{imag_turb_eqn1}) merely recovers (\ref{imag_turb_eqn2}). Hence, on eliminating $\bar{V}_{2R}^+$, the problem can be reduced to just the two equations
\begin{align}
x \, \! (D_x^{2}-\gam^2) v_1^+ & \, =\,  (D_x^{2}-\gam^2) \bar{V}_{2I}^+, \label{reduced_turb_eqn1}\\
x \, \!\bar{V}_{2I}^{+} & \, = \, \left[\,\bar{\mu}^+-(D_x^2-\gam^2)^2 \,\right] v_1^+ 
\label{reduced_turb_eqn2} 
\end{align}
for $v_1^+$ and $\bar{V}_{2I}^+$.\\

Numerical solutions suggest that the eigenfunctions exponentially decay away from the critical point $y_c^+$ which suggests that its Fourier transform will also be localised. Understanding this localisation proves  easier in wavenumber space, so extending the problem over the whole real line and Fourier transforming, (\ref{reduced_turb_eqn1}) and (\ref{reduced_turb_eqn2}) give
\begin{align}
i\frac{d \tV_{2I}^+}{d \k} & = 
[\, \bar{\mu}^+ - (\k^2+\gam^2)^2\,] \,\tv_1^+, \nonumber \\
i \frac{d}{d\k}\left[ \,(\k^2+\gam^2)\tv_1^+ \,\right]               & = (\k^2+\gam^2) \tV_{2I}^+
\end{align}
where
\beq
\tv_1^+(\k) := \frac{1}{\sqrt{2 \pi}} \int^\infty_{-\infty}
\, v_1^+(y^+) e^{-i\k y^+} \, d \k, \qquad \tV_{2I}^+(\k) := \frac{1}{\sqrt{2 \pi}} \int^\infty_{-\infty}
\, \bar{V}_{2I}^+(y^+) e^{-i\k y^+} \, d \k.
\eeq
Eliminating $\tV_{2I}^+$ and defining $u(\k):= \sqrt{\k^2+\gam^2} \, \tv_1^+$ leads to the steady Schr\"{o}dinger-type equation
\beq
\frac{d^2 u}{d \k^2}= \left[\, \V(\k;\gamma)-\bar{\mu}^+\,
\right] u
\label{schrod_eqn_a}
\eeq
where the potential
\beq
\V(\k;\gamma):= \frac{2\k^2-\gam^2}{(\k^2+\gam^2)^2}+(\k^2+\gam^2)^2
\label{potential_a}
\eeq
and $\bar{\mu}^+$ is the `energy'. We can now solve this Schrodinger equation over the whole wavenumber line to extract the asymptotic value of  $\bar{\mu}^+(\gamma)$ for any given $\gamma$. However two interesting limits are available: $\gamma \ll 1$  ($\lam_x^{+2} \ll y_c^+$) and $\gamma \gg 1$ ($\lam_x^{+2} \gg y_c^+$) which contains the balanced situation of $ 1 \ll \lam_x^{+} \sim y_c^+$.
These prove illuminating and allow simple WKB estimates requiring only an  integral evaluation to be derived. We turn first to the large $\gamma$ case which is straightforwardly a WKB problem.

%
%
\begin{figure}
    \captionsetup{width=\columnwidth}
    \includegraphics[width=0.5\linewidth]{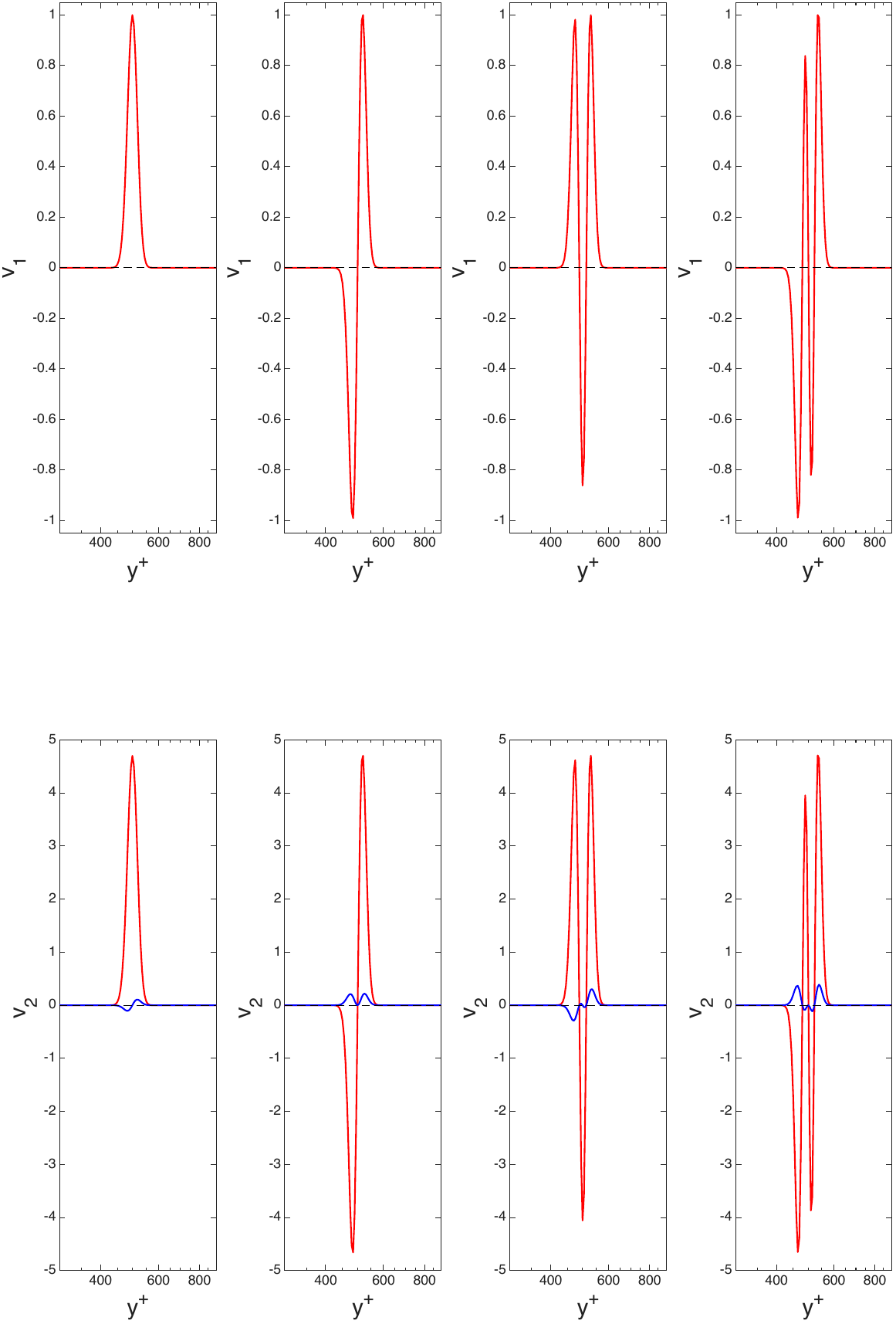}
    \caption{Turbulent mean: Large $\gamma$: the first 4  2D ($\beta^+=0$) modes with $Re_\tau=10^5$, $y_c^+=500$, $\lam_x^+=2.9$ so $\gamma=10$. All modes are strongly localised (the abscissa for all plots has been substantially magnified) and there is no primary-secondary mode distinction due to the small streamwise wavelength which corresponds with the large $\gamma$ limit.}
\label{2D_turb_large_gamma}
\end{figure}

%
%
%
\subsubsection{Turbulent Streamwise 2D Velocity modes: Large $\gamma$ \quad {\rm (}$\lam_x^{+2} \ll y_c^+${\rm )} \label{turb_2D_velocity_section}}

\begin{figure}
    \captionsetup{width=\columnwidth}
    \includegraphics[width=0.75\linewidth]{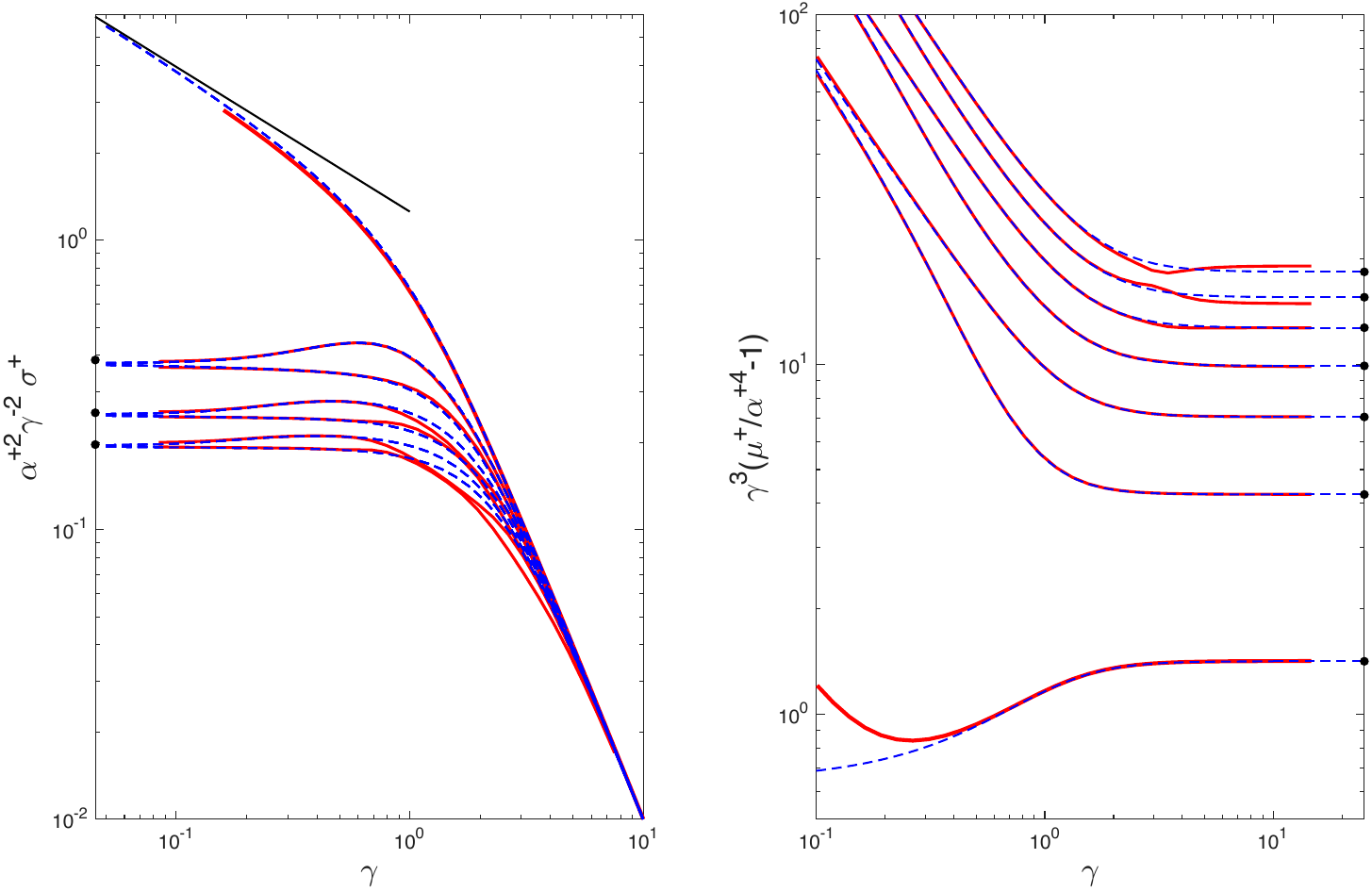}
    \caption{Turbulent resolvent: A plot of the first seven symmetric 2D ($\beta^+=0$) singular values over $\gamma$. Left: to examine small $\gamma$ behaviour, $\alpha^{+2}\sigma^+/\gamma^2$ is plotted (see (\ref{mu_over_del4})\,)  in solid red for $Re_\tau=10^5$ with $y^+_c=10^4$  used for the primary mode (which needs extra separation from the wall, e.g. see the top left plot in Figure \ref{2D_turb_small_gamma}) and $y^+_c=10^3$ for the secondary modes. The blue dashed lines are singular values computed directly from the Schrodinger equation (\ref{schrod_eqn_a}). The top black line indicates the primary mode asymptote (\ref{2D_primary_mu}) and the black dots are the WKB predictions from  the Schrodinger equation valid for large $\bar{\mu}^+$ or decreasing $\sigma^+$. Note that pairs of singular values asymptote to the same value as $\gamma \rightarrow 0$ and a further pair of antisymmetric values will do the same (the primary mode looks to be slightly drifting away from the asymptote which is due to the finite parameter values used).
    Right: to examine the large $\gamma$ behaviour, $\gamma^2(\mu^+/\alpha^{+2}-1)$ is plotted as suggested by (\ref{turb_2D_vel_evalues}) in solid red for $Re_\tau=10^5$ again but now $y_c^+=500$ as $\gamma \rightarrow \infty$ needs better clearance from the centreline at $y^+=Re_\tau$. Again the dashed blue lines are the corresponding output from the Schrodinger equation (\ref{schrod_eqn_a}) and black dots are the WKB estimates using (\ref{quantization}): the blue dashed lines asymptote to the WKB values as $\gamma \rightarrow \infty$.  }
\label{plot_turb_2D_sigma}
\end{figure}

\begin{figure}
    \captionsetup{width=\columnwidth}
    \includegraphics[width=0.4\linewidth]{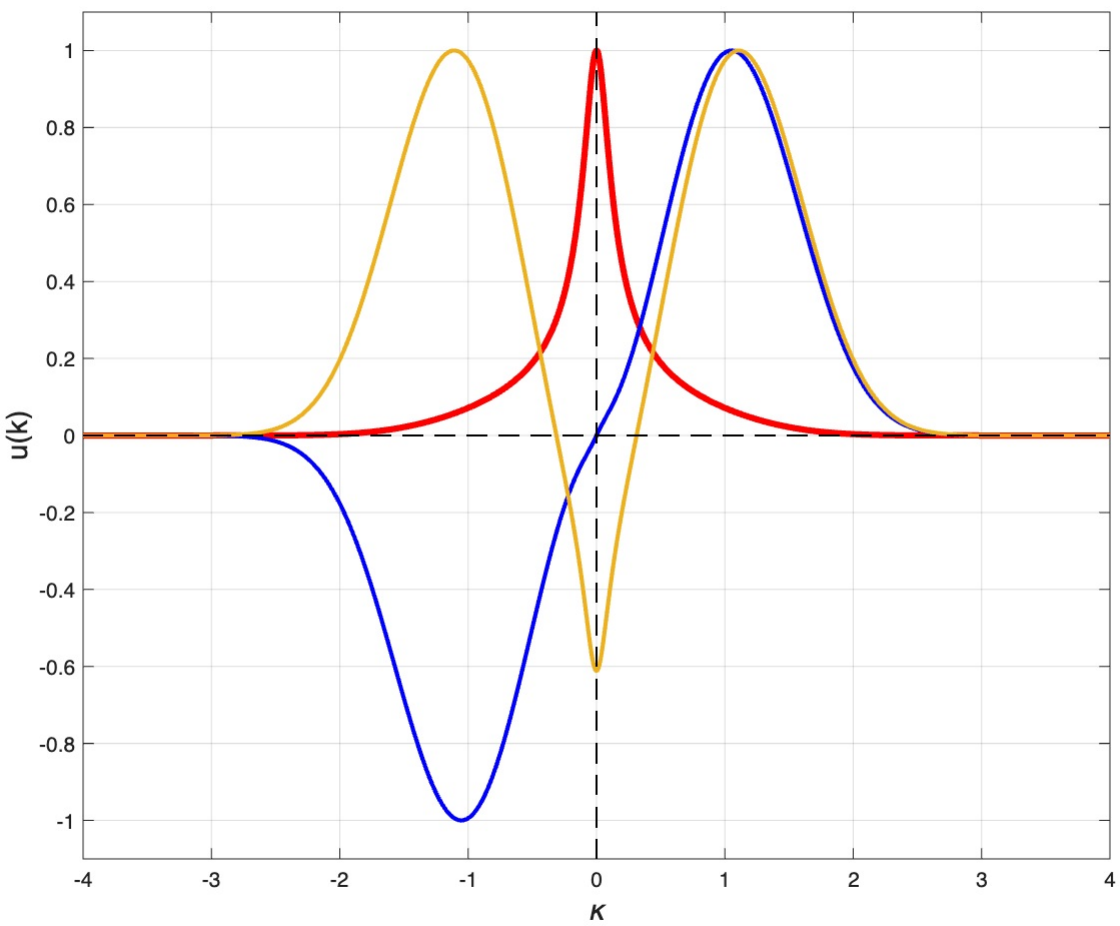}
    \includegraphics[width=0.4\linewidth]{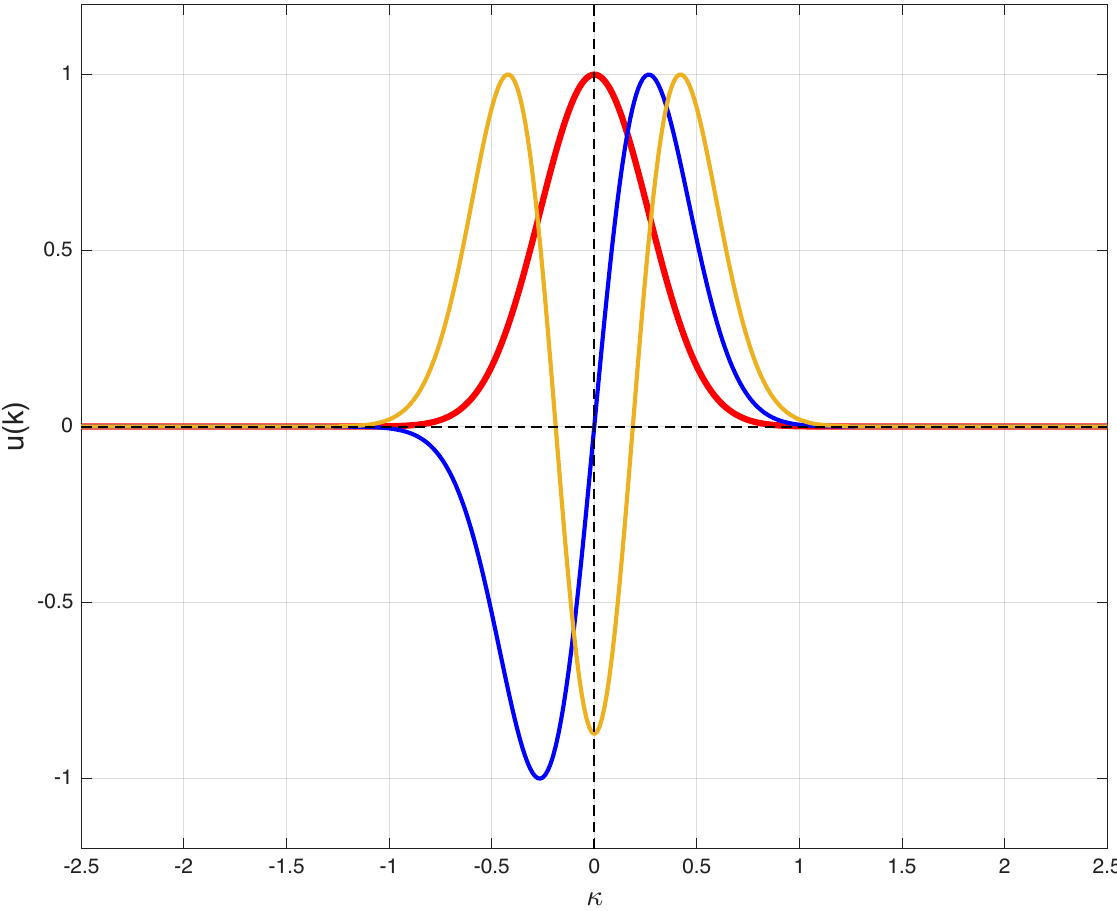}\\
    \includegraphics[width=0.4\linewidth]{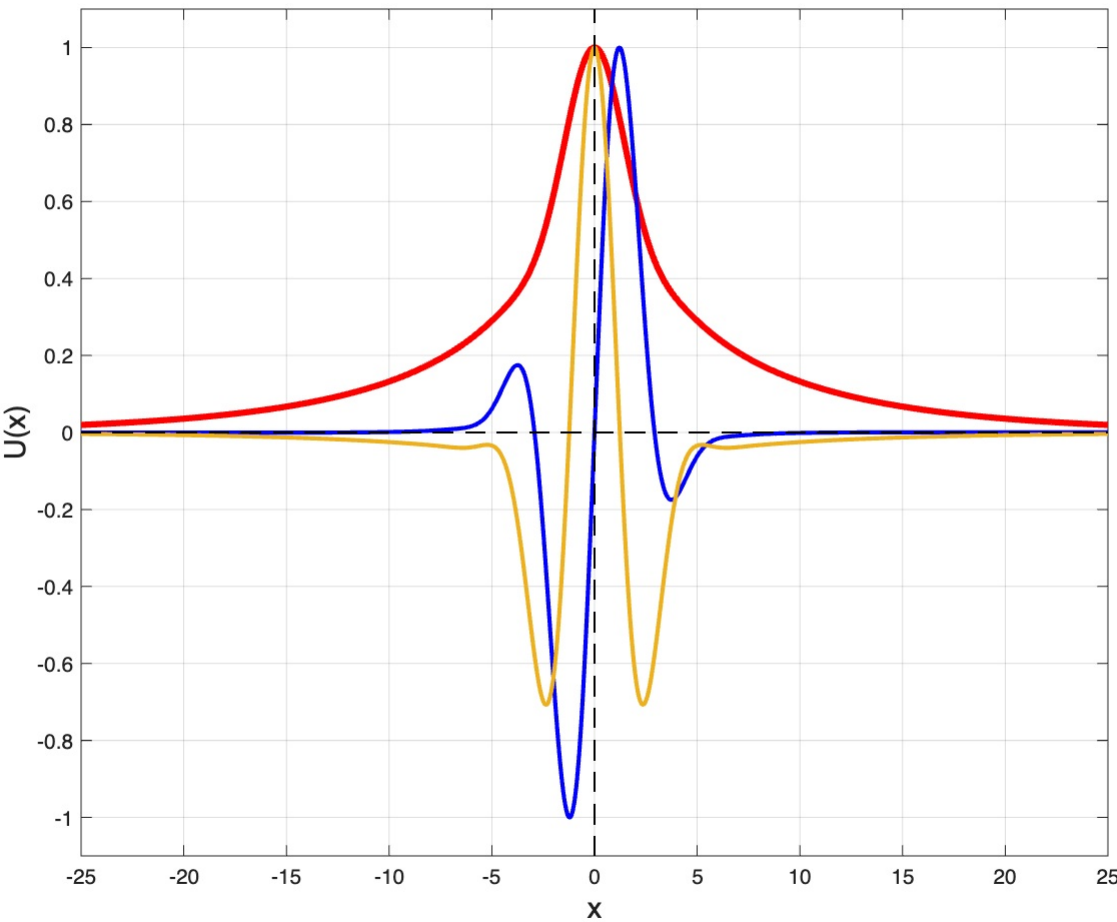}
    \includegraphics[width=0.4\linewidth]{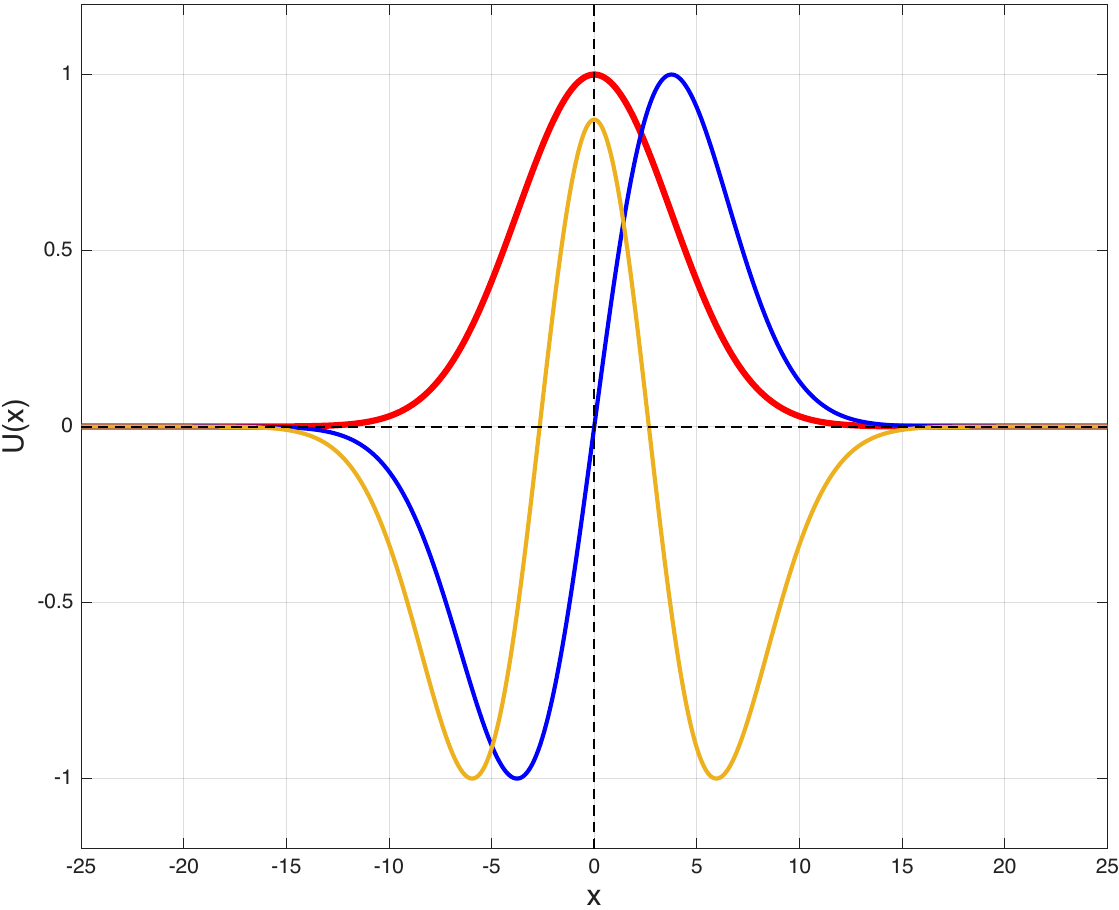}\\ 
    \caption{Eigenmodes to the Schrodinger equation (\ref{schrod_eqn_a}). Upper row: the first 3 eigenmodes (in order red, blue and mustard) of the Schrodinger equation (\ref{schrod_eqn_a}) for $\gamma=0.1$ (left) and $\gamma=10$ (right) in wavenumber space. Lower row: the corresponding inverse Fourier transform, $U(x)$ of $u(\k)$ in space. The existence of a spatially-extended (red) primary mode for small $\gamma$ (large $\lam_x^+$) is clear as is its absence at large $\gamma$ (small $\lam_x^+$). }
\label{schrod_2D}
\end{figure}

\begin{figure}
    \captionsetup{width=\columnwidth}
    \includegraphics[width=\linewidth]{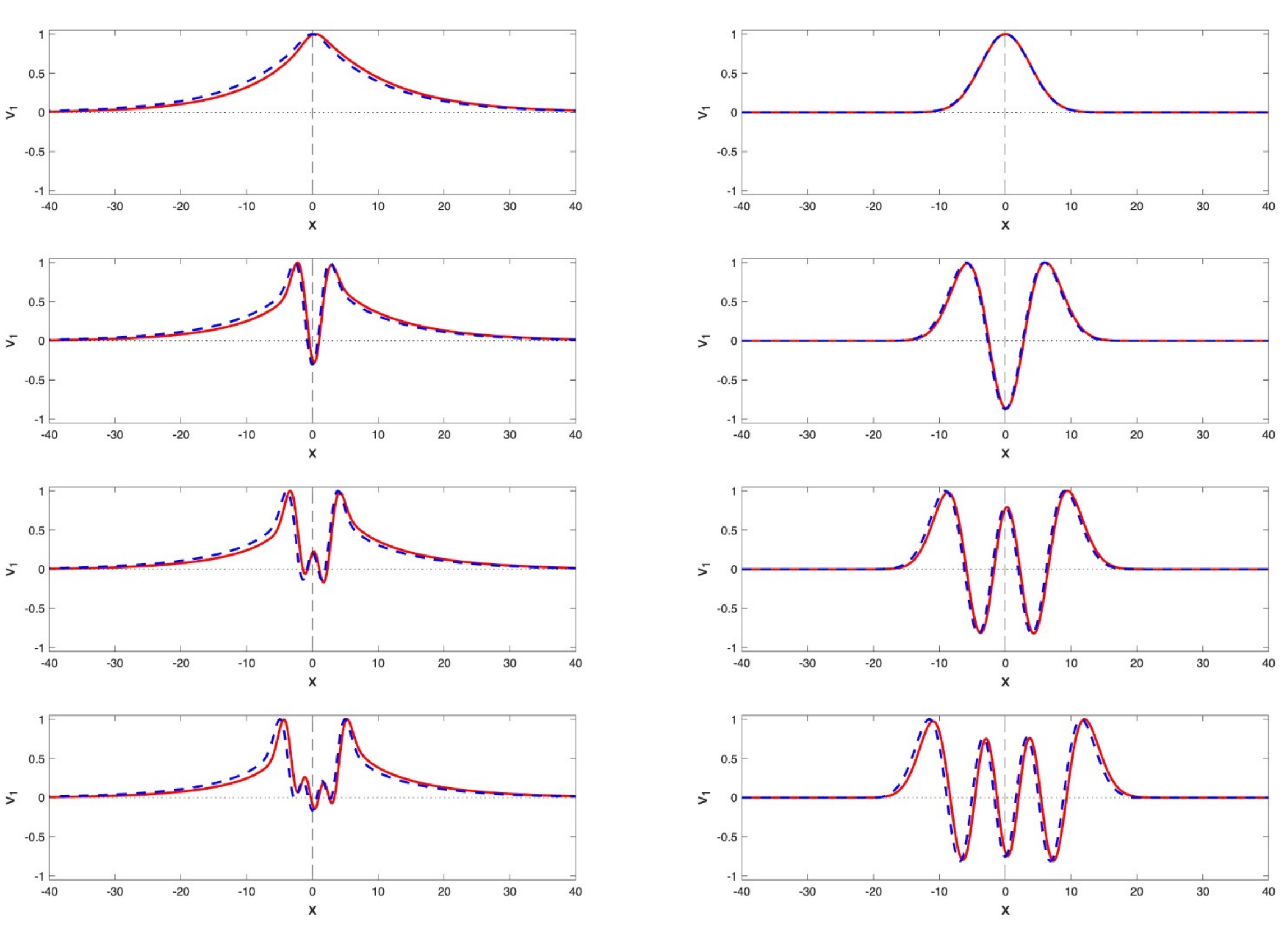}
    \caption{Turbulent mean: 2D $v_1$ eigenfunctions for small (left) and large (right) $\gamma$. A comparison of the 1st (the primary mode), 3rd, 5th and 7th (top to bottom) asymptotically-predicted  eigenmodes from the coupled Schrodinger equation (dashed blue - note this involves inverse Fourier transforming  $v_1(\k)=u(\k)/\sqrt{\k^2+\gamma^2}$) and their numerical counterparts (solid red) for 
    (left column) $\gamma=0.1$ (numerical data has $y_c^+=10^4$, $\lam_x^+=12.97$ and $Re_\tau=10^5$ so $\eps = 1.3 \times 10^{-7}$) and (right column) $\gamma=10$  (numerical data has $y_c^+=1000$, $\lam_x^+=4101$ and $Re_\tau=10^5$ so $\eps = 4.1 \times 10^{-3}$).  }
\label{2D_turb_comparison}
\end{figure}

Here the potential $\V$ is $O(\gamma^4)$ but varies over a slow $\gam^{-1}$ (wavenumber) scale which is the classical WKB regime. Rescaling $K:=\kappa/\gam$, (\ref{schrod_eqn_a}) becomes
\beq
\frac{1}{\gam^6}\frac{d^2 u}{dK^2}\,=\, \biggl[\,(1+K^2)^2-\frac{\bar{\mu}^+}{\gam^4} +O(\frac{1}{\gam^{6}})\,\biggr]u
\eeq
making this clear: see also Figure \ref{2D_turb_large_gamma}. The leading WKB  approximation is
\beq
u \, \approx \, \frac{1}{\sqrt[4]{\bar{\mu}^+/\gam^4-(1+K^2)^2}}
\sin \biggl[\, \gam^3 \int^{K_{+}}_{K_{-}} \sqrt{\bar{\mu}^+/\gam^4 - (1+K^2)^2} \, dK +\frac{\pi}{4} \, \biggr]
\label{2D_WKB_soln}
\eeq
inside the `well' where $\V= (1+K^2)^2 \, \leq \bar{\mu}^+/\gam^4$ (\, $\V(K)=\bar{\mu}^+/\gam^4$ defines the turning points $K_{\pm}$\,) with exponential decay 
\beq
u \, \sim \, \frac{1}{2|K|}\exp 
\biggl[ 
-\gamma^3
\biggl( \frac{|K|^3}{3}+|K| \biggr) \, \biggr] \qquad {\rm as} \quad |K| \rightarrow \infty
\eeq
outside. The corresponding eigenvalues are set by the quantization condition 
\beq
\int^{K_+}_{K_-} \sqrt{\bar{\mu}^+/\gam^4 - (1+K^2)^2 } \, \, dK \, = \, \frac{(n+\half)\pi}{\gamma^3} \qquad n=0,1,2,\ldots.
\label{quantization}
\eeq
Given the smallness of the RHS, $\Delta:=\bar{\mu}^+/\gam^4 -1$ has to small with $K_{\pm} \approx \pm \sqrt{\Delta/2}$ and then $(1+K^2)^2 \approx 1+2K^2$ which means  the LHS can evaluated explicitly giving  $\Delta=\sqrt{2}(2n+1)/\gam^3$ and then
\beq
\frac{\mu^+}{\alpha^{+4}}\,=\,\frac{\bar{\mu}^+}{\gam^4} \, =\, 1+ \frac{\sqrt{2}(2n+1)}{\gam^3}+\ldots  \quad
\Longrightarrow \quad \sigma^+\,=\,\frac{1}{\alpha^{+2}\sqrt{1+ \sqrt{2}(2n+1)/\gam^3+\ldots} )}\qquad {\rm for}\, \,\,n=0,1,2,\ldots
\label{turb_2D_vel_evalues}
\eeq
The performance of this prediction is shown in Figure \ref{plot_turb_2D_sigma} (right). The formula (\ref{quantization}) rationalises a) why all the eigenfunctions are localised (trapped) in $\k$-space with an increasing number of oscillations as $n$ increases, and b) that the eigenfunctions decay exponentially in wavenumber space. Formally establishing that this decay also implies exponential decay in physical space requires a saddle point analysis of the inverse transform integral. Rather than getting sidetracked, we
settle for just  demonstrating this by performing the integral numerically up to large $|y^+-y_c^+|$: see Figure \ref{schrod_2D} which looks at both large and small $\gamma$, which discussed next. Figure \ref{2D_turb_comparison} goes one step further by evaluating $v_1(y)$ via the inverse Fourier transform of $u(\k)/\sqrt{\k^2+\gamma^2}$ to compare the asymptotic prediction for the response modes with the numerical solutions: the agreement is excellent.

%
%

%
%
%

%
%

%
%
\subsubsection{Turbulent Streamwise 2D Velocity modes: Small $\gamma$  \quad {\rm (}$\lam_x^{+2} \gg y_c^+${\rm )} \label{same_soln}}

When $\gamma < 2^{-4/3} $, $\V(\k,\gam)$ has an interior maximum and minimum in $\k$ which allows the existence of eigenfunctions trapped away from $\k=0$. Specifically, $\V$ monotonically increases from $-1/\gam^2$ at $\k=0$ through 0 at $\k \approx \gam/\sqrt{2}$ to a local maximum of $1/(3\gam^2)+O(\gam^4)$ at $\k=\sqrt{2}\gam+O(\gam^7)$ then decreases down to $3(1-\gam^2)+O(\gam^4)$ at $\k=1-\gam^2+O(\gam^4)$ before finally increasing like $\k^4$ as $\k \rightarrow \infty$ (such unbounded behaviour always ensures localisation). This suggests there may be eigenfunctions trapped in the region $\k \leq \gam \sqrt{2}$ and others in the `well' centred on $\k= 1-\gam^2$ with the lower barrier at $\k=\sqrt{2}\gam$. In fact, there is precisely one - the `ground' (primary) state - in the former $\k=O(\gam)$ well and a countably infinite number - the secondary modes - in the latter $\k=O(1)$ well. The secondary modes are easier to understand so we start there first.\\

The secondary modes are trapped in the well centred on $\k \approx 1$. The Schr\"odinger equation (\ref{schrod_eqn_a}) for $\k=O(1)$ is to leading order
\beq
\frac{d^2 u}{d \k^2}\, =\, \biggl[\, \k^4 +\frac{2}{\k^2} -  \bar{\mu}^+\,\biggr] u
\label{kappa_1}
\eeq
with $\bar{\mu}^+\gtrsim 3$, the bottom of the well. This is exactly the same Schrodinger equation which arises in \S\ref{streamwise2D} when treating the streamwise 2D secondary modes for the laminar profile: specifically see (\ref{schrod_eqn}) and (\ref{potential}).  The results in Table \ref{Table2} for $\bar{\mu}$ (or $\bar{\mu}^+$ here) can then be carried across together with the rescaling  (\ref{turb_scalings})) to give
\beq
\mu^+ \, =\, \frac{\bar{\mu}^+}{\del^4} \,=\, 
\frac{\alpha^{+4}}{\gamma^4}\bar{\mu}^+ 
\quad \Longleftrightarrow \quad \sigma^+\,=\, \frac{\gamma^2}{\alpha^{+2} \sqrt{\bar{\mu}^+}}.
\label{mu_over_del4}
\eeq
In fact, since the scaling here only involves the shear in the critical layer as the mode is localised, the singular value expression for the laminar situation in \S\ref{streamwise2D} should be the same as the one here once transferred to wall units. Momentarily reinstating dimensions, this correspondence can be seen as follows
\begin{align}
\sigma\, \frac{h}{U_m} 
\,=\, 
\left[ ( \alpha U_c' )^{4/3} \bar{\mu} Re^{-2/3} \right]^{-1/2} \frac{Re_\tau^2}{Re}\, \frac{\nu}{u_\tau^2}
&\,=\, 
\left[ \left( \alpha^+ Re_\tau  \dot{U}_c^+ \frac{Re_\tau^2}{Re} \right)^{4/3} \!\!\!\! \bar{\mu}^+ Re^{-2/3} \right]^{-1/2} \frac{Re_\tau^2}{Re} \, \frac{\nu}{u_\tau^2}\\
&\,=\,\left[ ( \alpha^+ \dot{U}_c^+)^{4/3} \bar{\mu}^+ \right]^{-1/2} \,\frac{\nu}{u_\tau^2} \, =\, \frac{\gam^2}{\alpha^{+2}\sqrt{\bar{\mu}^+}}\,\frac{\nu}{u_\tau^2}\,=\, \sigma^+ \frac{\nu}{u_\tau^2}.
\end{align}
%

%

\begin{figure}
    \captionsetup{width=\columnwidth}
    \includegraphics[width=0.6\linewidth]{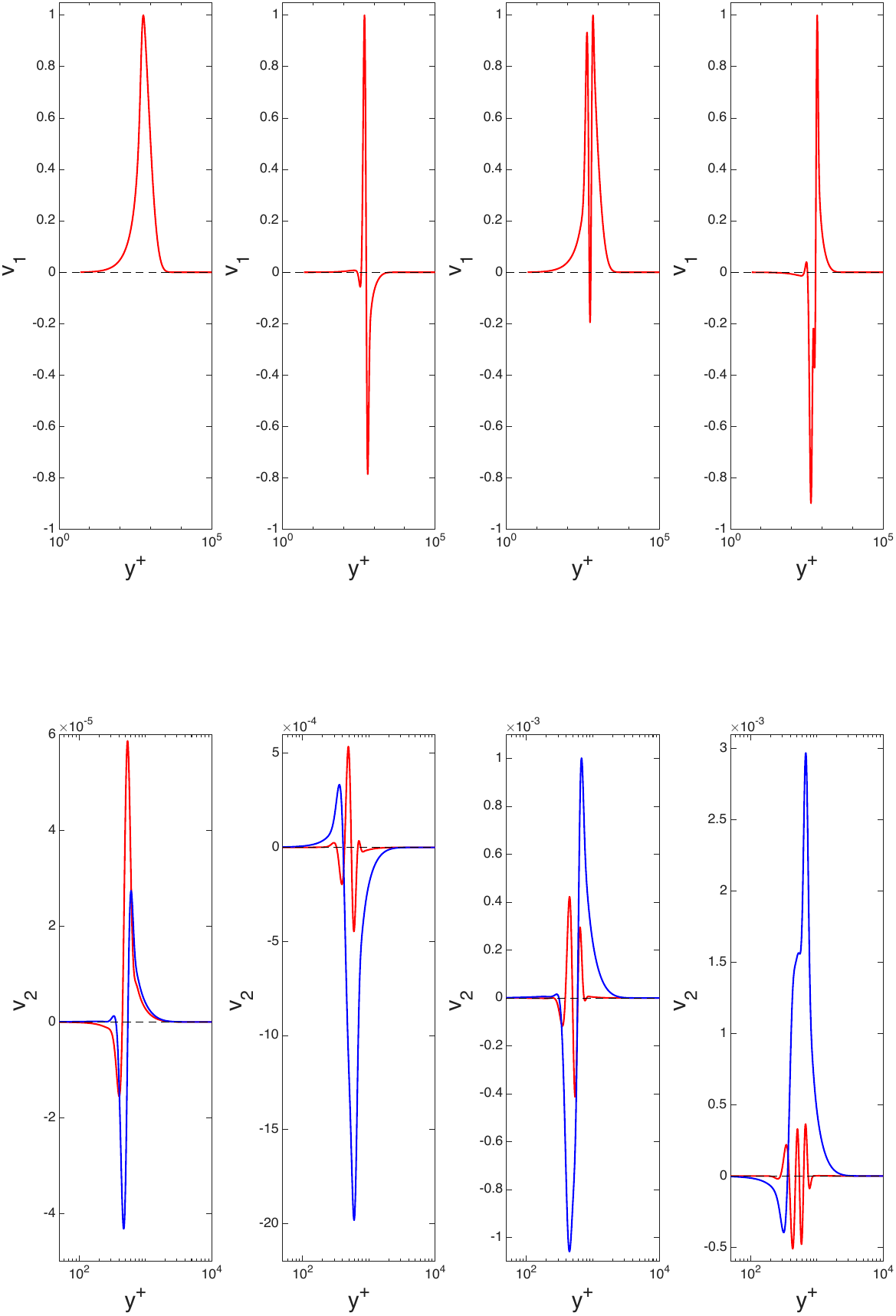}
    \caption{Turbulent mean: Small $\gamma$: the first four 2D ($\beta^+=0$) modes with $Re_\tau=10^5$, $y_c^+=500$, $\lam_x^+=2900$ so $\gamma=0.1$. The spatially-extended primary mode is the leftmost column ($v_1/v_2$ upper/lower) and the singular values decrease going rightward.
    Red/blue indicates real/imaginary parts ($v_1$ is entirely real).
    The primary mode actually reaches to the wall for this relatively small $y_c^+$ and, just like the laminar 2D situation, the secondary modes come in pairs with one having a fully localised $v_1$ (e.g. the second column) and the other sensing the wall more (the third column). Notice that the abscissa on the lower row for the $v_2$ plots is expanded for clarify (the centreline is at $10^5$). }
\label{2D_turb_small_gamma}
\end{figure}

The primary (ground) state is predominantly trapped in the `inner' well where $\k =O(\gam)$: this low-$\k$ structure leads to the large lengthscales or extended support of the primary response mode. So rewriting (\ref{schrod_eqn_a}) with the rescaled wavenumber $K:=\k/\gam$, produces the leading order balance
\beq
\frac{d^2 u}{d K^2}= \frac{2K^2-1}{(1+K^2)^2}u
\label{GS_1}
\eeq
assuming that $\bar{\mu}^+=o(1/\gam^2)$. The leading solution is
\beq
u =\frac{A+B(K+\tfrac{1}{3}K^3)}{\sqrt{1+K^2}}
\eeq
where $A$ and $B$ are constants. Outside the inner well, $\k=O(1)$ and the Schr\"{o}dinger equation to leading order is
\beq
\frac{d^2 u}{d \k^2}= \biggl[ \frac{2}{\k^2}+\k^4 \biggr]u
\eeq
assuming now the more stringent $\bar{\mu}^+ =o(1)$.
This has the general solution
\beq
u =\frac{1}{\k}( Ce^{-\k^3/3} +D e^{+\k^3/3} )
\eeq
where again $C$ and $D$ are constants. Matching these solutions across the overlap region ($K \rightarrow \infty \cap \k \rightarrow 0$) requires $B=0$ and $C=D=\gam A$ so that (now setting $C=1$ for clarity) the composite solution is simply and uniquely up to an amplitude
\beq
u_0 = \frac{1}{\sqrt{\k^2+\gam^2}}e^{-|\k|^3/3}.
\label{u0}
\eeq
The eigenvalue $\bar{\mu}^+$ for this unique ground state can then be found by a solvability-type approach. Specifically, premultiplying the full Schr\"{o}dinger equation (\ref{schrod_eqn_a}) by $1/\sqrt{\k^2+\gam^2}$ (as it is annihilated by the self-adjoint operator $-d^2/d\k^2 +(2\k^2-\gam^2)/(\k^2+\gam^2)^2$) and integrating across the real $\k$ line gives the condition
\beq
\int^{\infty}_{-\infty}
\frac{1}{\sqrt{\k^2+\gam^2}} \biggl[
-\frac{d^2}{d \k^2}+
\frac{2\k^2-\gam^2}{(\k^2+\gam^2)^2}+(\k^2+\gam^2)^2
\biggr]u_0 \, d\k
\,=\,\bar{\mu}^+\int^{\infty}_{-\infty} \frac{u_0}{\sqrt{\k^2+\gam^2}}\, d\k.
\label{2D_solvability}
\eeq
This simplifies to 
\beq
\bar{\mu}^+\,=\, \frac{\int^{\infty}_0 (\k^2+\gam^2) e^{-\k^3/3}\,d\k }
                      {\int^{\infty}_0 e^{-k^3/3}/(\k^2+\gam^2)\, d\k}\quad \sim\, \frac{2 \gam}{\pi} \qquad {\rm as}\quad \gamma \rightarrow 0
\eeq
which is consistent with the initial assumption above  that $\bar{\mu}^+=o(1)$.
So the primary (ground state) singular value is
\beq
\mu^+ \,= \,\frac{2 \gam}{\pi \del^4} \,=\, \frac{2\alpha^{+4}}{\pi \gam^3} 
\quad \Longleftrightarrow \quad\sigma^+\,=\,\sqrt{\frac{\pi}{2}}\frac{\gamma^{3/2}}{\alpha^{+2}}.
\label{2D_primary_mu}
\eeq
which is $O(1/\sqrt{\gam})$ larger than that for the secondary modes.  The performance of this prediction and that for the secondary modes is shown in Figure \ref{plot_turb_2D_sigma} (left). The first 4 singular modes (primary and 3 secondary modes) for small $\gamma$ are shown in Figure \ref{2D_turb_small_gamma}.

%

%
%


%
%
\subsubsection{Turbulent Streamwise 2D Vorticity modes}

The vorticity modes have $v_1=v_2=0$ and the eigenvalue problem  is then given by the critical layer vorticity equations (\ref{turb_scaled_2}) and (\ref{turb_scaled_4})
\begin{align}
[\,\,\, \,\,i x -(D_x^2-\gam^2) \,]\bar{\eta}_1^+\,\, & \,=\, \bar{H}_2^+, \\
[-ix-(D_x^2-\gam^2)\, ] \bar{H}_2^+          & \, =\, \bar{\mu}^+ \bar{\eta}_1^+.  
\end{align}
Taking a Fourier transform and reducing the two equations down to one leaves
\beq
\frac{d^2 \teta_1^+}{d \k^2}\, =\,[\,\V(\k,\gamma)-\bar{\mu}^+\,] \teta_1^+
\label{turb_2D_vorticity}
\eeq
where $\tilde{\eta}_1^+$ is the Fourier transform of $\eta_1^+$ and
\beq 
\V(\k,\gamma):= (\k^2+\gamma^2)^2+2\k.
\eeq

\subsubsection{Turbulent Streamwise 2D Vorticity modes: Large $\gamma$ \quad {\rm (}$\lam_x^{+2} \ll y_c^+${\rm)}}

The potential $\V$ is $O(\gamma^4)$ but varies over a slow $\gamma^{-1}$ scale which is the classical WKB regime. Setting $K:=\k/\gamma$, (\ref{turb_2D_vorticity}) becomes
\beq
\frac{1}{\gam^6}\frac{d^2 \teta_1^+}{dK^2}\,=\, \biggl[\,(1+K^2)^2-\frac{\bar{\mu}^+}{\gam^4} +O(\frac{1}{\gam^{3}})\,\biggr] \teta_1^+
\label{turb_2D_vorticity_large_gamma}
\eeq
which  is the same leading order Schrodinger equation as in \S\ref{turb_2D_velocity_section}.
and thus the vorticity modes repeat the eigenvalues given in (\ref{turb_2D_vel_evalues}).

\subsubsection{Turbulent Streamwise 2D Vorticity modes: Small $\gamma$ \quad {\rm (}$\lam_x^{+2} \gg y_c^+${\rm )}}

For small $\gamma$, the leading problem is
\beq
\frac{d^2 \teta_1^+}{d\k^2}\,=\, \biggl[\,\k^4+2\k-\bar{\mu}^+ \,\biggr] \teta_1^+
\label{vort_schrod}
\eeq
with vanishing conditions at $|\k| \rightarrow \infty$. This is the same at leading order as the laminar 2D vorticity case \S\ref{lam_2D_vort} and thus the vorticity modes repeat the eigenvalues given in Table \ref{Table3}.

%
%
%
%
\subsection{Turbulent 3D \label{turb_3D}}

In 3D, the Fourier transform of (\ref{turb_scaled_1})-(\ref{turb_scaled_4}) leads to
\begin{align}
-\frac{d}{d\k} \biggl[\,(\k^2+\gam^2)v_1^+\,\biggr]+(\k^2+\gam^2)^2 v_1^+ & \, =\, (\k^2+\gam^2)\bar{V}_2^+, \label{3D_1}\\
\biggl[\,-\frac{d}{d \k} +(\k^2+\gam^2) \,\biggr]\bar{\eta}_1^+ +ib v_1^+ & \,=\, \bar{H}_2^+, \label{3D_2}\\
(\k^2+\gam^2)
\biggl[\,\frac{d}{d\k}+(\k^2+\gam^2) \,
\biggr]\bar{V}_2^+
-i b \bar{H}_2^+ & \, = \, \bar{\mu}^+ (\k^2+\gam^2) v_1^+, \label{3D_3}\\
\biggl[\,\frac{d}{d\k}+(\k^2+\gam^2)\, \biggr] \bar{H}_2^+ & \, =\, \bar{\mu}^+ \bar{\eta}_1^+.   \label{3D_4}
\end{align}
Eliminating $\bar{V}_2^+$ and $\eta_1^+$ from the equations (\ref{3D_1})-(\ref{3D_4}) leaves the two 2nd order equations
\begin{align}
-\frac{d^2 u}{d\k^2}+\biggl[ \frac{2\k^2-\gam^2}{(\k^2+\gam^2)^2}+(\k^2+\gam^2)^2 \biggr] u - \frac{i b \bar{H}_2^+}{\sqrt{\k^2+\gam^2}} \, &=\bar{\mu}^+ u, \label{reduction_1}\\
-\frac{d^2 \bar{H}_2^+}{d \k^2}\hspace{3cm} + [\, (\k^2+\gam^2)^2-2 \k \,] \bar{H}_2^+ \, &=\, 
\bar{\mu}^+ \biggl[ \bar{H}_2^+ -\frac{ib}{\sqrt{\k^2+\gamma^2}}u \biggr] \label{reduction_2}
\end{align}
which again use  the adjusted variable  $u:=\tv_1^+ \sqrt{\k^2+\gam^2}$. Setting $b=0$ decouples these two Schrodinger equations which have been discussed separately as velocity and vorticity modes in 2D. 

%
%
\begin{figure}
    \captionsetup{width=\columnwidth}
    \includegraphics[width=0.7\linewidth]{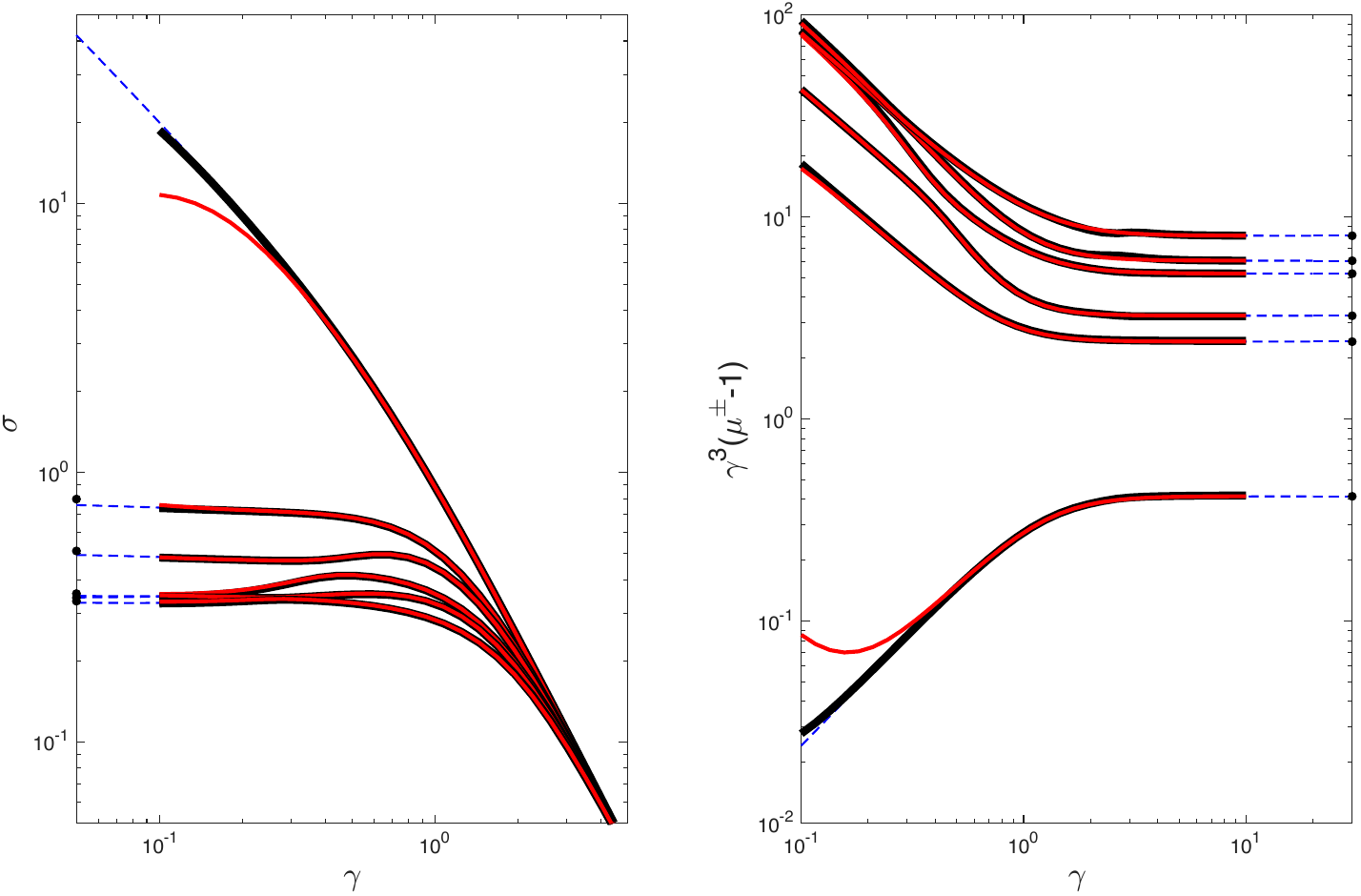}
    \caption{A plot over $\gamma$ of the first 6 singular values for the 3D turbulent mean case with $b=1$. The asymptotic predictions at finite $\gamma$ from the coupled Schrodinger equations, (\ref{reduction_1}) and (\ref{reduction_2}) are shown in blue dashed lines  with two finite $Re_\tau$ datasets: $y_c^+=500$ with $Re_\tau=10^5$ (solid red) and  $y_c^+=10^4$ with $Re_\tau=10^6$ (thick black). For most of the plots the red lines are sitting on top of the thick black line with the notable exception for the primary one at small $\gamma$.
    Left: $\sigma:=1/\sqrt{\bar{\mu}^+}$ showing the small $\gamma$ behaviour. The upper line is the primary mode which asymptotes to $b/(\gamma \sqrt{0.19824})$ from (\ref{3D_turb_small_gamma_primary}) and the 5 lower lines are the secondary modes which asymptote to values listed in Table \ref{Table_turb_3D} and shown as black dots albeit at $\gamma=0.05$ (the blue dashed lines precisely asymptote to these of course). Both data sets overlay the Schrodinger equation predictions (the red lines largely run through the thick black line which covers the thin dashed blue line) except when $\gamma$ gets too small. Then the  larger $y_c^+$ data copes better as the critical layer is further from the wall.
    Right: $\gamma^3(\bar{\mu}^+/\gamma^4-1)$ is plotted to show the convergence to the large $\gamma$ asymptotes given in (\ref{3D_turb_large_gamma}) and shown as black dots at $\gamma=30$: specifically, these are $\sqrt{2}-b$ (the lowest approached by the  primary mode from below), $\sqrt{2}+b$, $3\sqrt{2}\pm b$ and $5\sqrt{2}\pm b$ for the 5  secondary modes. Here both  finite $Re_\tau$ datasets follow the Schrodinger equation predictions very well (note the deviation of the $y_c^+=500$ red line at $\gamma=0.1$ is the same deviation as shown in the left plot).}
\label{plot_3D_turb_sigma}
\end{figure}

%
%
%
\subsubsection{Turbulent 3D: Large $\gamma$ \quad $\lam_x^{+2} \ll y_c^+$}

As in the 2D situation, large $\gamma$ is a classic WKB situation and we proceed by assuming
\beq
[\,u(\k),\bar{H}_2^+(\k)\,]\,=\, [\,\hat{u}(K),\hat{H}(K)\,]e^{\,i\gam^3\int^K S(\tau) \, d\tau}
\eeq
where $K:=\k/\gam$. Then, to leading order, (\ref{reduction_1}) \& (\ref{reduction_2}) require
\beq
(S^{\pm})^2 \, = \,
\bar{\mu}^+/\gamma^4-\left(1+K^2\right)^2\pm \frac{b}{\gam^3} \sqrt{\frac{\bar{\mu}^+/\gam^4}{1+K^2}}
\eeq
so $\bar{\mu}^+=O(\gam^4)$. This makes it clear that the two identical families of eigenvalues - the velocity spectrum given in (\ref{turb_2D_vel_evalues}) and the vorticity spectrum (\ref{turb_2D_vorticity_large_gamma}) - are split into two distinct families by 3-dimensionality. 
There are now   two quantization conditions 
\beq
\int^{K^{\pm}_+}_{K^{\pm}_-} \, S^{\pm} \, dK \, = \, \frac{\pi(n+\half)}{\gam^3} \qquad n=0,1,2,\ldots.
\label{3D_quantization}
\eeq
where $(K^{-}_{-}, K^{-}_{+})$ and $(K^{+}_{-}, K^{+}_{+})$ are the two sets  of turning points for $S^{-}$ and $S^{+}$ respectively providing these remain separated as $\gam \rightarrow \infty$.

As in the 2D situation, given the smallness of the RHS in (\ref{3D_quantization}) for the leading modes with $n=O(1)$, $\Delta:=\bar{\mu}^+/\gam^4-1$ has to be again small and it follows similarly that the turning points are all $O(\sqrt{\Delta})$. With this the quantization conditions become
\beq
\int^{+O(\sqrt{\Delta})}_{-O(\sqrt{\Delta})} \, \sqrt{\Delta-2K^2 \pm \frac{b}{\gam^3} }\, \,\, dK \, = \, O\left( \frac{1}{\gam^3} \right)
\eeq
so $\Delta=O(\gam^{-3})$ as before {\em and} 3-dimensionality contributes to leading order (this importantly keeps the two families separate as $\gam \rightarrow \infty$). These can  evaluated explicitly to
%
%
\beq
\frac{\mu^+}{k^{+4}}\,=\,\frac{\bar{\mu}^+}{\gam^4}\, =\, 1+ \frac{[\,\sqrt{2}(2n+1)\pm b\,] }{\gamma^3}+\ldots 
\Longrightarrow \quad
\sigma^+\,=\,\frac{1}{k^{+2}\sqrt{1+ [\,\sqrt{2}(2n+1)\pm b\,]/\gamma^3+\ldots} )}\qquad {\rm for}\, \,\,n=0,1,2,\ldots
\label{3D_turb_large_gamma}
\eeq
so $\mu^+$ is the union of these two intermeshing sets of $O(k^{+4})$ eigenvalues and $\sigma^+=O(1/k^{+2})$. A comparison of these predictions with the numerical solutions is presented in Figure \ref{plot_3D_turb_sigma} (right): the agreement is excellent.

%
\begin{figure}
    \captionsetup{width=\columnwidth}
    \includegraphics[width=0.7\linewidth]{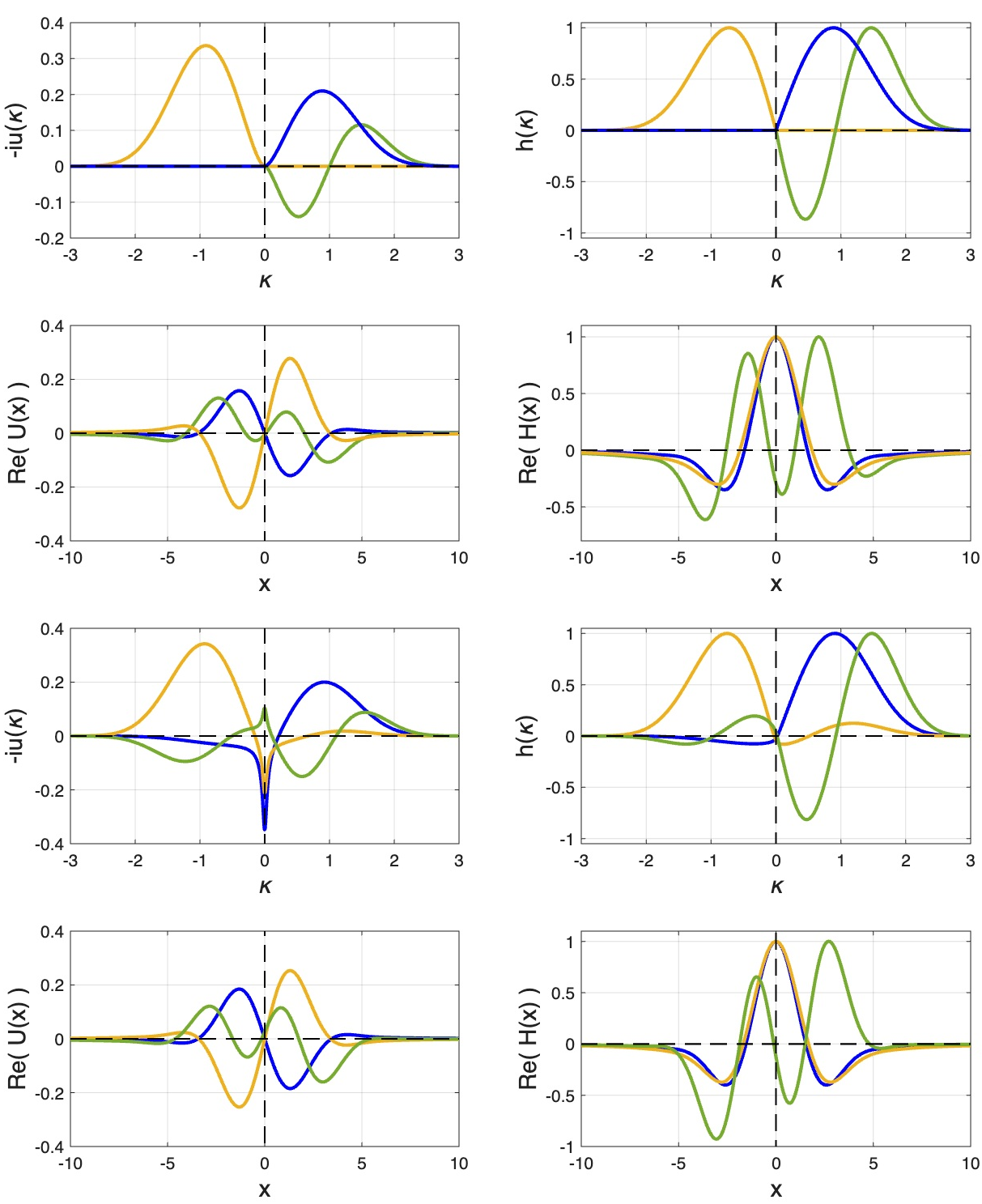} 
    \caption{Top row: the first 3 secondary modes (in order blue for $\bar{\mu}^+=1.572$ with support over $\k \geq 0$, mustard for $\bar{\mu}^+=3.8175$ with support over $\k \leq 0$ and green for $\bar{\mu}^+=7.915$ with support over $\k \geq 0$) for $\gamma=0$  \new{and $b=1$} of the coupled Schrodinger equations (\ref{reduction_1}) and (\ref{reduction_2}). $h(\k):=\bar{H}_2^+$ and only the real parts of their inverse Fourier transforms, $U(x)$ and $H(x)$, in real space (second row) are shown for clarity (computations have $\k$ and $x \in [-L,L]$ with $L=20$ large enough).
    Third and bottom rows show the same fields with $\gamma=0.03$. Now blue corresponds to the mode with \new{$\bar{\mu}^+=1.694$}, mustard to \new{$\bar{\mu}^+=4.007$} and green to \new{$\bar{\mu}^+=8.171$} - all $\gamma=0$ fields extend across the whole wavenumber line.
    These plots show: i) the $O(1)$ inner velocity field over an inner layer of width $O(\gamma)$ (third row left column); ii) how the $\gamma=0$ fields are connected across $\k=0$ for small finite $\gamma$ - e.g. the mustard vorticity is large for $\k <0$ but small for $\k >0$  (third row, right column); iii)  that the dominance of the Fourier in one half plane does not obviously transfer to the spatial fields - second row. (note the second and bottom rows are very similar but different!) }
\label{schrod_3D_gamma}
\end{figure}

%
%
\subsubsection{Turbulent 3D: Small $\gamma$ \quad $\lam_x^{+2} \gg y_c^+$ \label{Moarref_contact}}

Here we start  with the ground state and  work with (\ref{reduction_1}) and the two 1st order vorticity equations, (\ref{3D_2}) and (\ref{3D_4}), which combine to give (\ref{reduction_2}).
The 3-dimensionalisation of the 2D solvability condition (\ref{2D_solvability}) is then
\beq
\int^{\infty}_{-\infty}
\frac{1}{\sqrt{\k^2+\gam^2}} \biggl[
-\frac{d^2}{d \k^2}+
\frac{2\k^2-\gam^2}{(\k^2+\gam^2)^2}+(\k^2+\gam^2)^2
\biggr]u \, d\k
\,=\,\bar{\mu}^+ \int^{\infty}_{-\infty} \frac{u}{\sqrt{\k^2+\gam^2}}\, d\k + \int^\infty_{-\infty} \frac{i b\, \bar{H}_2^+}{\k^2+\gam^2}\, d\k.
\label{3D_solvability}
\eeq
It will turn out that $u$ is unchanged to leading order from the 2D solution and so the 3D modification is encapsulated in the last term.
A matched asymptotic solution across regions where $\k=O(\gam)$ and $\k=O(1)$ allows us to compute this. Assuming $\bar{\mu}^+=o(1)$, then in the inner region where $K:=\k/\gam=O(1)$, the leading order balances are
\begin{align}
-\frac{d^2 u_0}{dK^2}+\frac{2K^2-1}{(K^2+1)^2}u_0 \,&=\,0,              \label{inner_1} \\
-\frac{d \eta}{dK} \,&=\, -\frac{ib \, u_0}{\sqrt{K^2+1}},  \label{inner_2} \\
\frac{d H}{dK} \,&=\, 0                                   \label{inner_3} 
\end{align}
where $u=u_0/\gam$, $\bar{\eta}_1^+=\eta/\gam$ and $\bar{H}_2^+=\gam H$
and in the outer region where $\k=O(1)$,
\begin{align}
-\frac{d^2 u_0}{d\k^2}+\biggl[ \k^4+\frac{2}{\k^2}\biggr]u_0 \,&=\,0,               \label{outer_1} \\
-\frac{d \eta}{d\k} +\k^2 \eta\,&=\, 0,                      \label{outer_2} \\
\frac{d H}{d\k} +\k^2 H \,&=\, (\bar{\mu}^+/\gam^2) \eta    \label{outer_3} 
\end{align}
acknowledging that $\bar{\mu}^+=O(\gam^2)$ (and resisting introducing more notation). As in the 2D case, the composite solution of equations (\ref{inner_1}) and (\ref{outer_1}) for $u_0$ is given in (\ref{u0}) (which explains the $O(1/\gam)$ scaling in the inner region). With this it follows that
\beq
\eta = -i b \times \left\{ \begin{array}{lcl}
 \pi e^{\k^3/3}              &        &  \k \,=O(1) <\,0,\\
\pi/2-\tan^{-1} (\k/\gam)     & \qquad & \k\, = \, O(\gam), \\
0                                           &        &  \k\,=O(1) \, >0
\end{array}
\right.
\eeq
to leading order, and then subsequently,
\beq
H = -i \pi b (\bar{\mu}^+/\gam^2) \times \left\{ \begin{array}{lcl}
e^{-\k^3/3} \int^\k_{-\infty} e^{2\tau^3/3}\, d\tau              &        &  \k \,=O(1) <\,0,\\
I             & \qquad & \k\, = \, O(\gam), \\
I e^{-\k^3/3} &        &  \k\,=O(1)\, >0
\end{array}
\right.
\eeq
where 
\beq
I:=\int^0_{-\infty} e^{2\tau^3/3}\, d\tau = \int^{\infty}_0 e^{-2\tau^3/3}\, d\tau=\tfrac{1}{3} \left( \tfrac{3}{2} \right)^{1/3} 
\Gamma \left( \tfrac{1}{3} \right) 
\eeq
(\,$\Gamma(z):=\int^\infty_0 t^{z-1} e^{-t}\, dt$\,). The fact that $H$ doesn't vary over the inner scale means that the last integral in (\ref{3D_solvability}) is delta-fn-like with the value  $i\pi b \,H(0) =\pi^2 b^2 (\bar{\mu}^+/\gam^2) I$. With this (\ref{3D_solvability}) on evaluating each term becomes
\beq
2\,= \, \biggl( \frac{\pi}{\gam} + \frac{\pi^2 b^2 I}{\gam^2} \biggr) \bar{\mu}^+ 
\eeq
 keeping the terms in order. The 2D result is recovered for $b=0$ but if $b \gg \sqrt{\gam}$, then the 3D contribution on the RHS dominates and
\beq
\bar{\mu}^+ \,= \, \frac{2 \gam^2}{\pi^2 b^2 I} \, \approx \, \frac{0.19824}{b^2} \gam^2
\quad \Longrightarrow \,\,\sigma^+ \,\approx\, \frac{b}{\sqrt{0.19824}} \,\frac{\gam}{k^{+2}} 
\label{3D_turb_small_gamma_primary}
\eeq
which is a power of $1/\sqrt{\gam}$ larger than the corresponding 2D result (with $k^+:=\alpha^+\sqrt{1+b^2}$ also replacing $\alpha^+$). \\

%
%
\begin{table}
\begin{center}
\begin{tabular}{@{}ccc@{}}
 $\bar{\mu}^+ \,(\k<0)$  &\hspace*{0.75cm}&  $\bar{\mu}^+ \, (\k>0)$  \\
                       & &                        \\  \hline
                       & &                        \\
         3.8175        & &      1.5721            \\
         9.0009        & &      7.9150            \\
        11.8197        & &      8.4915            \\
        17.9076        & &     16.2901             \\
        21.9094        & &     18.4068             \\
        28.0559        & &     26.1226             \\                              & &                         \\ \hline
\end{tabular}
\end{center}
\caption{\label{Table_turb_3D} The first 12 secondary eigenvalues for $\gamma \rightarrow 0$ and $b=1$.}
\end{table}

%
%
\begin{figure}
    \captionsetup{width=\columnwidth}
    \includegraphics[width=\linewidth]{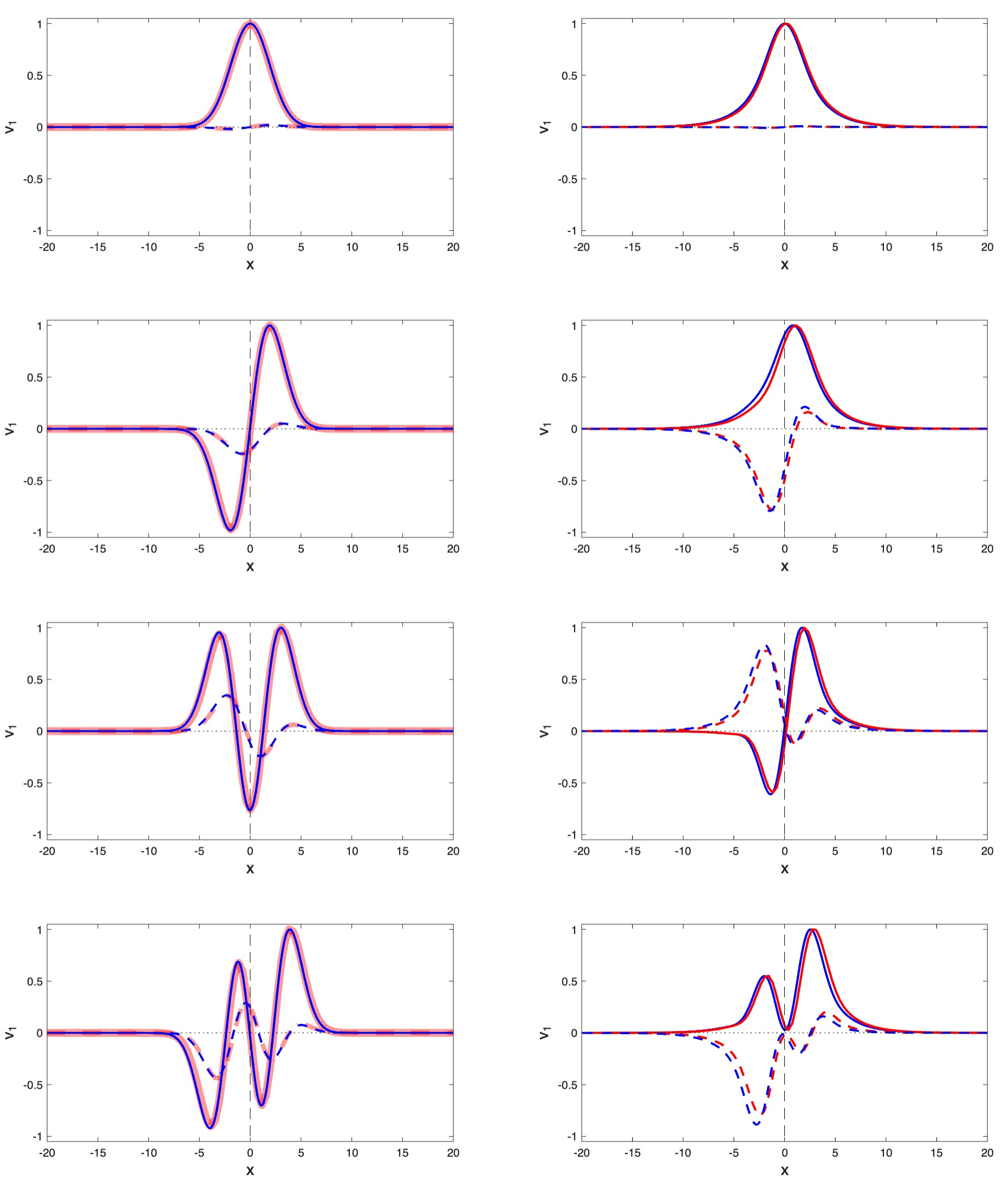}
    \caption{3D $v_1$ eigenfunctions for $b=1$. A comparison of the 1st (the primary mode), 3rd, 5th and 7th (top to bottom) asymptotically-predicted  eigenmodes from the coupled Schrodinger equation (blue) and their numerical counterparts (red) for 
     (left column) $y_c^+=2600$, $\lam_x^+=100$ and $Re_\tau=10^5$  (so $\gamma=2.312$, $\del/y_c^+=0.01$ and $\eps = 1.5 \times 10^{-5}$) and (right column) $y_c^+=500$, $\lam_x^+=500$ and $Re_\tau=10^5$ (so $\gamma=0.4565$, $\del/y_c^+=0.051$ and $\eps = 2 \times 10^{-3}$). Solid/dashed  lines for real/imaginary parts. 
    The comparison is so good on the left where $\eps$ is much smaller than the right that the real part of the numerical solution is shown as a thick transparent line to reveal the asymptotic prediction threading it. }
\label{3D_turb_comparison}
\end{figure}

For the secondary modes, it is easiest to return to the two coupled Schrodinger equations (\ref{reduction_1}) and (\ref{reduction_2}). Contrary to the ground state situation, here $\bar{\mu}^+$ is $O(1)$ and  so in the outer region where $\k=O(1)$, $u$ and $H$ are both $O(1)$. The rescaled inner equation with $K:=\k/\gamma=O(1)$ for $u$,
\beq
\biggl[ -\frac{d^2}{dK^2} +\frac{2K^2-1}{(K^2+1)^2} \biggr]u+\biggl[ \gamma^6(K^2+1) -\gamma^2 \bar{\mu}^+\biggr] u \,=\, \frac{ib \gamma}{\sqrt{K^2+1}}\bar{H}_2^+ \label{turb_3D_secondary}
\eeq
means 
\beq
u = \frac{A}{\sqrt{K^2+1}}+ B \,\frac{(K +\tfrac{1}{3}K^3)}{\sqrt{K^2+1}} 
\eeq
for an $O(1)$ inner $u$ as before in \S\ref{same_soln}. $B$ must vanish otherwise there has to be a match to an $O(1/\gamma^2)$ outer flow leaving $A=O(1)$ which connects to a sub-dominant $O(\gamma)$ outer flow. Crucially, this implies that the outer $O(1)$ velocity field has to vanish as $\k \rightarrow 0$ (the only way around this is to have  $A=O(1/\gamma)$ which defines the ground state). This $O(1)$ inner velocity field, however, plays an important role in the inner vorticity equation
\beq
-\frac{d^2 \bar{H}_2^+}{d K^2}+\biggl[ \gamma^6(K^2+1)^2-2\gamma^3 K-\gamma^2 \bar{\mu}^+\biggr] \bar{H}_2^+ \,=\, 
-\frac{ib \gamma}{\sqrt{K^2+1}} \bar{\mu}^+ u.  \label{H}
\eeq
The apparently unbalanced first term on the left immediately implies $\bar{H}_2^+=O(\gamma)$ as an $O(1)$  solution linear in $K$ would have to match to an $O(1/\gamma)$ outer vorticity field and an $O(1)$ constant would create a problematic $O(1/\gamma)$ contribution in the solvability equation (\ref{3D_solvability}). So, $\bar{H}_2^+=\gamma H$ and the $O(1)$ outer vorticity solution satisfies a vanishing condition at $\k=0$. The presence of the inner velocity field, however,  allows $\bar{H}_2^+$ to have a jump in its  derivative across the inner layer since
\beq
\biggl[\frac{d \bar{H}_2^+}{d\k}\biggr]^{+}_{-}=
\biggl[\frac{d H}{dK} \biggr]^{+\infty}_{-\infty} = i b A\bar{\mu}^+ \int^{+\infty}_{-\infty}\frac{1}{K^2+1}\, dK =  i\pi b A \bar{\mu}^+.
\eeq
(any jump in the outer velocity gradients at $\k=0$ is easily accommodated by an $O(\gamma)$ inner velocity).

The upshot of all this is that as $\gamma \rightarrow 0$, the outer solutions on either side of the inner layer around $\k=0$ become more and more uncoupled from each other: see Figure \ref{schrod_3D_gamma}.
As a result, the leading eigenvalues for $\gamma=0$ are given by solving the outer problems separately either for $\k>0$ or for $\k <0$ and imposing vanishing boundary conditions for $u$ and $\bar{H}_2^+$ at $\k=0$ and $\pm \infty$. The spectra are different because the vorticity equation (\ref{reduction_2}) is sensitive to the sign of $\k$: see Table \ref{Table_turb_3D}.

A comparison of these small-$\gamma$ asymptotic predictions with numerically computed singular values is presented in Figure \ref{plot_3D_turb_sigma} (left). The asymptotic predictions for the wall-normal velocity for two different values of $\gamma$ - 0.4565 and  2.312 - are also shown in Figure \ref{3D_turb_comparison}. Agreement is excellent for $\gamma=2.312$ where $\eps=1.5 \times 10^{-5}$ is very small and merely very good for $\gamma=0.4565$ where $\eps=2 \times 10^{-3}$ is  much larger albeit still small.

%
\begin{table}
\begin{center}
\begin{tabular}{@{}lcrcrcc@{}}
                        & &                    & &                          & &      \\ \hline
                        & &                    & &                          & &      \\       
 &\hspace*{2cm}& Primary &\hspace*{0.5cm}& Secondary  & \hspace*{2cm}     &     Reference (eqn.\#)    \\
                       & &                    & &                          & &                       \\  \hline
                       & &                    & &                          & &      \\                     
{\bf Laminar} \mbox{\boldmath$\sigma$}    & &                    & &                          & &                       \\     
                       & &                    & &                          & &    \\
1D ($\alpha=\beta=0$)  & &  $O(1)$            & &         $O(1)$           & &  (\ref{1D_sigma})     \\
2D ($\alpha=0$)        & &  $O(1)$            & &         $O(1)$           & &  (\ref{2D_beta_eqn})  \\
2D ($\beta=0$)         & &  $O(Re^{1/2})$     & &      $O(Re^{1/3})$       & &  (\ref{2D_P}), (\ref{2D_S}) \& (\ref{vorticity_scalings})    \\ 
3D                     & &  $O(Re^{2/3})$     & &      $O(Re^{1/3})$       & &  (\ref{3D_P}) \& (\ref{3D_S}) \\
                       & &                    & &                          & &      \\                      
{\bf Turbulent} \mbox{\boldmath$\sigma^+$} &&                 & &                          & &      \\                      
                       & &                    & &                          & &      \\
1D ($\alpha^+=\beta^+=0$)&& $1/\omega^+$   & &  $1/\omega^+$         & &    (\ref{turb_1D})  \\
2D ($\alpha^+=0$, $\omega^+=0$) \,$\beta^+ \rightarrow 0$ &&   $O(1/\beta^{+3})$ &&      $O(1/\beta^{+3})$ &&  (\ref{turb_alpha_0})      \\
2D ($\alpha^+=0$, $\omega^+>0$) \,$\beta^+ \rightarrow 0$ &&   $1/\omega^+$   &&       $1/\omega^+$  &&  (\ref{vorticity-1D})    \\     
2D ($\beta^+=0$) \,$\gamma \rightarrow \infty$  
&& $O(\eps^{-2/3} \gamma^{-4})$        
&& $O(\eps^{-2/3} \gamma^{-4})$     &&  (\ref{turb_2D_vel_evalues}) \& (\ref{turb_2D_vorticity_large_gamma})    \\ 
2D ($\beta^+=0$) \, $\gamma \rightarrow 0$       
&& $O(\eps^{-2/3}\gamma^{-5/2})$        
&& $O(\eps^{-2/3}\gamma^{-2})$     &&  (\ref{mu_over_del4}), (\ref{2D_primary_mu}) \& (\ref{vort_schrod})\\
3D $\gamma \rightarrow \infty$ 
&& $O(\eps^{-2/3}\gamma^{-4})$       
&&  $O(\eps^{-2/3} \gamma^{-4})$          &&  (\ref{3D_turb_large_gamma})    \\
3D $\gamma \rightarrow 0$      
&& $O(\eps^{-2/3}\gamma^{-3})$ 
&& $O(\eps^{-2/3}\gamma^{-2})$   &&  (\ref{3D_turb_small_gamma_primary})    \\
                        & &                    & &                          & &      \\                                             
                        & &                    & &                          & &      \\ \hline
\end{tabular}
\end{center}
\caption{\label{Results_summary} Results summary. 
Recall $k^{+2}:= \alpha^{+2} + \beta^{+2}= \alpha^{+2}(1+b^2)$ which is assumed $\sim \alpha^{+2}$ here, $\gamma \sim (y^+_c/\lam_x^{+2})^{1/3}$ and $\eps:=\lam_x^+/y_c^{+2}$. Hence $y_c^+ \sim \eps^{-2/3} \gamma^{-1}$ and $\lam_x^+=\eps^{-1/3}\gamma^{-2}$ and the turbulent profile scalings can be rewritten in  terms of $\eps$ and $\gamma$.}
\end{table}

In terms of connecting these results  to the previous work of \cite{Moarref13}, their Table 3 lists a self-similar family of modes having $\alpha \sim (y_c^+ y_c)^{-1}= Re_\tau/y_c^{+2}$, $\beta \sim y_c^{-1}= Re_\tau/y_c^+$ and $\sigma_1 \sim y_c^{+3}/\Re_\tau$ in units of $h/u_\tau$ with the family parameterised by $ 100 \lesssim y_c^+ \ll Re_\tau$. This translates into $\lam_x^+ \sim y_c^{+2}$ (so $\eps=O(1)$ as observed previously) and $\lam_z^+\sim y_c^+$ (so $b=y_c^+$) which implies $\gamma \sim (y_c^+/\lam_x^2)^{1/3} \sim1/y_c^+ \ll 1 $. Our 3D small-$\gamma$ primary mode prediction (\ref{3D_turb_small_gamma_primary}) is  $\sigma^+_1 \sim \gamma/k^{+2} \sim (y_c^+)^{-1} y_c^{+4}=y_c^{+3}$ in units of $\nu/u_\tau^2$. Converting this to the $h/u_\tau$ time units used in \cite{Moarref13} recovers  their result of $\sigma_1\sim y_c^{+3}/Re_\tau$. Hence, the leading singular value scaling doesn't change as $\eps$ decreases from $O(1)$ values down to $0$.

%
%

\section{Discussion \label{discussion}}

In this paper, the high-Reynolds-number asymptotics of the resolvent operator based upon either the laminar or turbulent mean profile in channel flow has been constructed by examining the 12th-order eigenvalue problem built by coupling the Orr-Sommerfeld and Squires operators with their adjoints. From this, the following results emerge:
\begin{itemize}
\item Just as in the solution of the Orr-Sommerfeld equation, the $Re^{-1/3}$-wide critical layer structure which results from balancing advection with diffusion plays a central role for the singular modes. In contrast, the viscous layers at the wall are never important for singular modes with critical layers in the interior.
\item Dominant (primary) singular values only exist for non-zero streamwise wavenumbers where there is  critical layer in the flow domain.

\item There is always one primary mode per critical layer so two here in channel flow. These are characterised by having a global inviscid `response' flow across the domain for the laminar profile or a spatially-extended `response' footprint in the log-layer. 

\item The spectral gap between the dominant and secondary modes is always asymptotically significant for the laminar profile i.e. the primary and secondary singular values scale differently with $Re$: see the summary Table \ref{Results_summary}. However, for the turbulent profile in both 2D and 3D situations, the gap can be merely a numerical factor (when $\gamma$ is large) - see the right plots in Figures \ref{plot_turb_2D_sigma} and \ref{plot_3D_turb_sigma} - or significant for small $\gamma$ where the secondary singular values are $O(\sqrt{\gamma})$ smaller than the primary values: again see the summary Table  \ref{Results_summary} but now the left plots in Figures \ref{plot_turb_2D_sigma} and \ref{plot_3D_turb_sigma}.

\end{itemize}
%
%

%

Hopefully, these theoretical results will both increase understanding of the resolvent operator and open up new possibilities for asymptotic analysis involving it. We hope to report on an example of such in the near future.

%
%
\vspace{2cm}
\noindent
All the Matlab codes used in this work were written and checked by the author except for the  code that evaluates the WKB quantization integrals which was written by ChatGPT.

%
%
%
%

\appendix

\section{Scorer Integrals \label{ScorerIntegrals}}

Starting with the Scorer equation,
\beq
\frac{d^2y}{dX^2}+iXy =1
\eeq
which has the localised solution
\beq
y(X) = -\int^\infty_0 e^{iXt-t^3/3} dt     
\eeq
then
\beq
\int^\infty_{-\infty} y(X)\, dX \, = \, -\int^\infty_{-\infty} \int^\infty_{-\infty} e^{i X t-t^3/3}\, dt\, dX 
                                    =\, -2\pi \int^\infty_{-\infty} e^{-t^3/3} \, \delta(t) \,dt \, =\, -2 \pi 
\eeq
since $\delta(t) = \tfrac{1}{2\pi}\int^\infty_{-\infty} e^{iXt} \,dX$ is the Dirac delta function. Also
\begin{align}
\int^\infty_{-\infty} |y(x)|^2 dX 
& = \int^\infty_{-\infty} \int^\infty_0 e^{-iXt-t^3/3} \,dt 
\int^\infty_0 e^{iX\tau-\tau^3/3} \, d\tau \, dX\nonumber\\
&=\int^\infty_0 \int^\infty_0  \, e^{-(t^3+\tau^3)/3} \int^\infty_{-\infty} e^{iX(\tau-t)} \,dt \, d\tau \, dX\nonumber \\
& = 2 \pi \int^\infty_0 \int^\infty_0 \, e^{-(t^3+\tau^3)/3} \,\delta(\tau-t) \,dt\, d\tau \nonumber \\
& = 2\pi \int^\infty_0 e^{-2t^3/3} \,dt \quad = \quad \frac{2\pi}{3}\left(\frac{3}{2}\right)^{1/3} \int^\infty_0 u^{-2/3}e^{-u} \, du \nonumber \\
& = \pi\left(\frac{2}{3}\right)^{2/3} \Gamma \left(\frac{1}{3}\right) \qquad \approx 6.422712
\end{align}
and
\begin{align}
\int^\infty_{-\infty} |y'(x)|^2 dX 
& = \int^\infty_{-\infty} \int^\infty_0 -it\,e^{-i X t-t^3/3} \,dt 
\int^\infty_0 i\tau \, e^{i X \tau-\tau^3/3} \, d\tau dX \nonumber\\
&=\int^\infty_0 \int^\infty_0  \, t \tau\, e^{-(t^3+\tau^3)/3} \int^\infty_{-\infty} e^{iX(\tau-t)} dX \, \, dt \, d\tau\nonumber \\
&=2\pi \int^\infty_0 \int^\infty_0  \, t \tau\, e^{-(t^3+\tau^3)/3} \delta(\tau-t)\, dt \, d\tau\nonumber \\
& = 2\pi \int^\infty_0 t^2\,e^{-2t^3/3} \,dt \quad =\pi.
\end{align}

%

\bibliography{references}
\bibliographystyle{plainnat}

\end{document}